\documentclass[pdflatex,sn-nature]{sn-jnl}%
\usepackage{graphicx}%
\usepackage{array}
\usepackage{multirow}%
\usepackage{booktabs}
\usepackage{amsmath,amssymb,amsfonts}%
\usepackage{amsthm}%
\usepackage{mathrsfs}%
\usepackage[title]{appendix}%
\usepackage{xcolor}%
\usepackage{textcomp}%
\usepackage{manyfoot}%
\usepackage{booktabs}%
\usepackage{algorithm}%
\usepackage{algorithmicx}%
\usepackage{algpseudocode}%
\usepackage{listings}%
\usepackage{textcomp}
\usepackage[T1]{fontenc}
\usepackage{helvet}
\usepackage{caption}
\usepackage{booktabs,longtable,siunitx}
\usepackage{placeins}
\usepackage{tabularx}
\begin{document}

\title[]{~~~~An amodal code for occluded objects emerges \\in primate visual cortex
}

\author*[1]{\fnm{Wenxuan} \sur{Guo}}\email{w.guo@columbia.edu}

\author[2,7]{\fnm{Matthew} \sur{Ainsworth}}\email{matthew.ainsworth@psy.ox.ac.uk}

\author[3]{\fnm{Tim C.} \sur{Kietzmann}}\email{tim.kietzmann@uni-osnabrueck.de}

\author[4]{\fnm{Marieke} \sur{Mur}}\email{mmur@uwo.ca}

\author[5]{\fnm{Heiko H.} \sur{Schütt}}\email{heiko.schutt@uni.lu}

\author[6]{\fnm{Fan L.} \sur{Cheng}}\email{fc2803@columbia.edu}

\author[2]{\fnm{Mark J.} \sur{Buckley}}\email{buckley@psy.ox.ac.uk}

\author[7]{\fnm{John} \sur{Duncan}}\email{john.duncan@mrc-cbu.cam.ac.uk}

\author[8]{\fnm{Andrew H.} \sur{Bell}}\email{Andrew.Bell1@anu.edu.au}

\author*[1,6,9]{\fnm{Nikolaus} \sur{Kriegeskorte}}\email{n.kriegeskorte@columbia.edu}

\affil[1]{\orgdiv{Department of Psychology}, \orgname{Columbia University},  \orgaddress{\city{New York}, 
\state{NY}, \country{USA}}}

\affil[2]{\orgdiv{Department of Experimental Psychology}, \orgname{University of Oxford}, \orgaddress{\city{Oxford}, \country{England}}}

\affil[3]{\orgdiv{Neuro-inspired Machine Learning Institute of Cognitive Science}, \orgname{University of Osnabrück}, \orgaddress{\city{Osnabrück}, \country{Germany}}}

\affil[4]{\orgdiv{Departments of Psychology and Computer Science}, \orgname{Western University}, \orgaddress{\city{London}, \country{Canada}}}

\affil[5]{\orgdiv{Department of Behavioural and Cognitive Sciences}, \orgname{Université du Luxembourg}, \orgaddress{\city{Esch-sur-Alzette}, \country{Luxembourg}}}

\affil[6]{\orgdiv{Zuckerman Institute}, \orgname{Columbia University}, \orgaddress{\city{New York}, \state{NY}, \country{USA}}}

\affil[7]{\orgdiv{MRC Cognition and Brain Sciences Unit}, \orgname{University of Cambridge}, \orgaddress{\city{Cambridge}, \country{England}}}

\affil[8]{\orgdiv{School of Medicine and Psychology}, \orgname{Australian National University}, \orgaddress{\city{Canberra}, \state{ACT}, \country{Australia}}}

\affil[9]{\orgdiv{Department of Neuroscience}, \orgname{Columbia University}, \orgaddress{\city{New York}, \state{NY}, \country{USA}}}

\abstract{Objects in natural scenes are often partially occluded by other objects, yet primates recognize them readily and perceive them as complete. How the neural population codes for occluded objects evolve across processing stages and over time remains unclear. Here we recorded neural populations in macaque V4 and two posterior inferotemporal populations (TEO1 and TEO2) while monkeys viewed pairs of objects with one partially occluding the other. Front-object decoding was more accurate and generally more temporally stable than back-object decoding. Moreover, back objects were decoded less accurately than their visible fragment controls (occluder cut out). Nevertheless, back-object representations became increasingly amodal: V4 and TEO1 primarily encoded the back object's visible part, whereas TEO2 encoded the back object in an occlusion stimulus more similarly to the same isolated object presented without occlusion. In TEO2, this amodal code coexisted with information about the visible fragments rather than replacing it. Encoding models favored a compositional code in which object identity and front--back position jointly specified neural population patterns, and position (front versus back) determined their temporal profiles. Among the recurrent neural networks tested, those with lateral recurrence best captured the representational dynamics across V4 and TEO. Through successive transformations and recurrent computation, the ventral visual pathway comes to represent which objects are present, their depth order, and which parts are visible.}


\maketitle

\newpage
\section{Introduction}\label{sec1}
Vision gives us an instant sense of even remote parts of our environment. However, objects closer to us often occlude objects that are further away. A full sense of the scene requires the ability to recognize things even when they are partially occluded. Primates perceive partially occluded objects as coherent wholes with little apparent effort, resolving which object is in front and which lies behind. The occluded object is perceived as continuing behind the occluder -- a phenomenon called amodal completion \citep{michotte_complements_1964, kanizsa_organization_1979, kanizsa_amodal_1982, kellman_theory_1991, thielen_neuroimaging_2019, gerbino_amodal_2020}. The term "amodal" describes the absence of a direct visual sensation of the hidden parts: observers do not see them, yet they experience them as "invisibly present" \citep{metzger_gesetze_1936, metzger_laws_2006}. Although we know that the primate visual system does these things, the underlying computations and their neurophysiological implementation are not well understood. Recovering the identity and spatial arrangement of overlapping objects from a single retinal image is a non-trivial computational problem, requiring the visual system to go beyond a simple description of local image features and construct an internal representation of the objects present in the scene and their spatial relationships \citep{van_lier_integrating_1994}.

Object recognition in primates depends critically on the ventral visual pathway \citep{cowey_effects_1970, gross_visual_1969, gross_visual_1972, desimone_stimulus-selective_1984, kobatake_neuronal_1994, tanaka_inferotemporal_1996, lerner_hierarchical_2001, dicarlo_how_2012, ponce_posterior_2017}. Since occlusion involves at least two objects whose retinal projections overlap, understanding how the ventral pathway encodes multiple fully visible objects provides a starting point. Response patterns in macaque inferotemporal cortex (IT) and human object-selective cortex to two objects presented without overlap are well approximated by the average of the response patterns to each object alone \citep{zoccolan_multiple_2005, macevoy_decoding_2009, macevoy_constructing_2011, baeck_distributed_2013}. This averaging principle has been explained by divisive normalization\citep{zoccolan_multiple_2005, macevoy_decoding_2009}. Attention shifts the weighting of this average toward the attended object \citep{reddy_attention_2009}.

Occlusion introduces challenges that go beyond the simultaneous presence of multiple objects. When one object physically hides part of another, the visual system must form a percept of the hidden object from partial information \citep{kanizsa_seeing_1985, kellman_theory_1991, kellman_object_2005}. Psychophysical studies and formal models have characterized how the geometry of visible contours constrains the perceived shape of occluded contours \citep{singh_visual_2005, singh_bayesian_2007}. Beyond removing information, the occluder also introduces contours that may be inconsistent with the object that lies behind. Interpreting the image therefore requires assigning borders to the correct object \citep{zhou_coding_2000} and representing the scene as composed of distinct objects at different depths \citep{nakayama_experiencing_1992}. An ideal observer would explain the missing evidence and the additional contours by accounting veridically for the way the objects interact to form the visual image \citep{kang_recurrent_2026}. Behavioral studies suggest that the human visual system does account for the absence of occluded evidence this way: recognition is better when the missing regions are covered by an occluder than when those regions are simply deleted \citep{nakayama_stereoscopic_1989, johnson_recognition_2005}. The perceptual interpretation also evolves over time: behavioral priming and fMRI adaptation suggest that longer exposures to a partially occluded shape favor its completed interpretation \citep{sekuler_perception_1992, rauschenberger_temporally_2006}, although completion effects in higher visual areas have been observed with presentation durations as short as 60 ms \citep{lerner_rapid_2004}.

Neural recordings and fMRI have revealed responses to partially occluded objects at several stages of the ventral pathway. Neural correlates of amodal completion have been reported as early as macaque V1 and V2, where some neurons respond to a contour interrupted by an occluder as if it were continuous \citep{sugita_grouping_1999, bakin_visual_2000}. In macaque V4, increasing occlusion levels weakens and delays shape selectivity, though curvature-tuned neurons are relatively robust \citep{kosai_role_2014}. Responses to preferred contours are also suppressed when surrounding context renders them accidental junctions rather than object boundaries \citep{bushnell_partial_2011}. Moreover, V4 neurons whose receptive-field focus lies on an illusory (modally completed) Kanizsa surface respond more strongly to it than to matched controls \citep{cox_receptive_2013}. IT neurons remain selective for partially occluded shapes, albeit with reduced response strength and longer latencies \citep{kovacs_selectivity_1995}, and responses to occluding and occluded objects can be read out in a largely linearly separable format \citep{namima_encoding_2021}. In humans, completion effects on representations of object shape and identity are found mainly in lateral occipital complex (LOC) and higher areas \citep{lerner_object-completion_2002, kourtzi_representation_2001, lerner_rapid_2004, weigelt_separate_2007, erlikhman_decoding_2017, smith_neural_2025}. In an fMRI adaptation experiment, early visual cortex adapted to the visible, notched shape, whereas IT regions adapted to the amodally completed shape \citep{weigelt_separate_2007}.

However, important questions remain about how neural populations represent scenes in which natural objects occlude one another. Most studies either used geometric shapes or other simplified stimuli \citep{kovacs_selectivity_1995, missal_responses_1997, missal_shape_1999, bushnell_partial_2011, fyall_dynamic_2017, kosai_role_2014, weigelt_separate_2007, hazenberg_differential_2014, chen_object_2018}, or failed to dissociate the effect of missing visual evidence---where part of an object is simply absent or occluded by meaningless random dots, stripes, or other geometric shapes \citep{kovacs_selectivity_1995, tang_recurrent_2018, hazenberg_disentangling_2016, fyall_dynamic_2017, kosai_role_2014, lerner_object-completion_2002, namima_encoding_2021, ban_topographic_2013, chen_cortical_2010, hegde_comparative_2007, li_representational_2023, thielen_amodal_2024, bognar_effects_2025, ramirez-haro_neural_2026}---from the effect of a meaningful, naturalistic occluding object that not only obscures part of the other object but also demands high-level representation in its own right. The type of occluder matters: neural networks trained with artificial occluders remain vulnerable to natural occlusion \citep{coggan_exposure_2026}. More recent studies have addressed the limitation by using natural occluders for occluded faces in macaques \citep{arcaro_neurons_2020, noroozi_frontotemporal_2024} and occluded objects in humans \citep{smith_neural_2025}. Prior work has largely focused on early-versus-late comparisons \citep{tang_spatiotemporal_2014, tang_recurrent_2018, weigelt_separate_2007, smith_neural_2025} or comparisons that extend beyond visual cortex \citep{fyall_dynamic_2017, noroozi_frontotemporal_2024}. It remains unclear how representations of occluding and occluded objects are transformed across cortical stages of the visual system and over time as recurrent computations progress.

Computational models provide explicit hypotheses about how such transformations might unfold. Feedforward hierarchical models, including convolutional neural networks (CNNs), predict a progression from local, retinotopic feature representations toward larger receptive fields (RFs) and greater invariance \citep{dicarlo_how_2012, khaligh-razavi_deep_2014, yamins_performance-optimized_2014}. Under occlusion, this hierarchy could shift responses from the visible fragments of the occluded object toward the corresponding whole object, as later units pool the remaining visible features over large receptive fields. Thus, feedforward processing alone might yield representations of occluded objects that resemble those of the corresponding unoccluded objects.

Alternatively, holistic representations of partially occluded objects may be formed through iterative, recurrent computations. The primate ventral pathway contains extensive lateral and feedback connections \citep{felleman_distributed_1991, van_bergen_going_2020}. In human ventral cortex, selective responses to partially visible objects emerge roughly 100 ms later than responses to isolated whole objects, with larger delays in higher visual areas \citep{tang_spatiotemporal_2014}, and backward masking disproportionately disrupts recognition under partial visibility \citep{tang_recurrent_2018}. In macaques, vlPFC responses are stronger for occluded than unoccluded shapes and may drive, through feedback, a later enhancement of V4 shape selectivity \citep{fyall_dynamic_2017}. In neural network models, recurrence is especially advantageous when inputs are degraded, ambiguous, or occluded \citep{wyatte_limits_2012, oreilly_recurrent_2013, wyatte_early_2014, thorat_category-orthogonal_2022}. Recurrent models also outperform feedforward models on occluded-object recognition \citep{spoerer_recurrent_2017, spoerer_recurrent_2020, ernst_recurrent_2021}, better capture the temporal dynamics of multiple stages of the human ventral stream \citep{kietzmann_recurrence_2019}, and account for the additional processing delays associated with partial occlusion \citep{tang_recurrent_2018, rajaei_beyond_2019}.

Together, these considerations raise several questions about how the ventral visual pathway represents natural object-object occlusion. How strongly and how stably over time are the front and occluded objects represented when two objects overlap? Does the occluding object merely reduce the visual evidence available for the object behind it, or does it also compete with the representation of the occluded object? Do responses to the occluded object reflect only its visible parts, or do they represent the object amodally as a whole that continues behind the occluder? How does this representation change across successive ventral-stream stages? What representational structure best explains the population dynamics of object-object occlusion? Finally, are these dynamics better explained by feedforward hierarchical transformations or by recurrent computations?

\begin{figure}[h]
\centering
\makebox[\linewidth][c]{\includegraphics[]{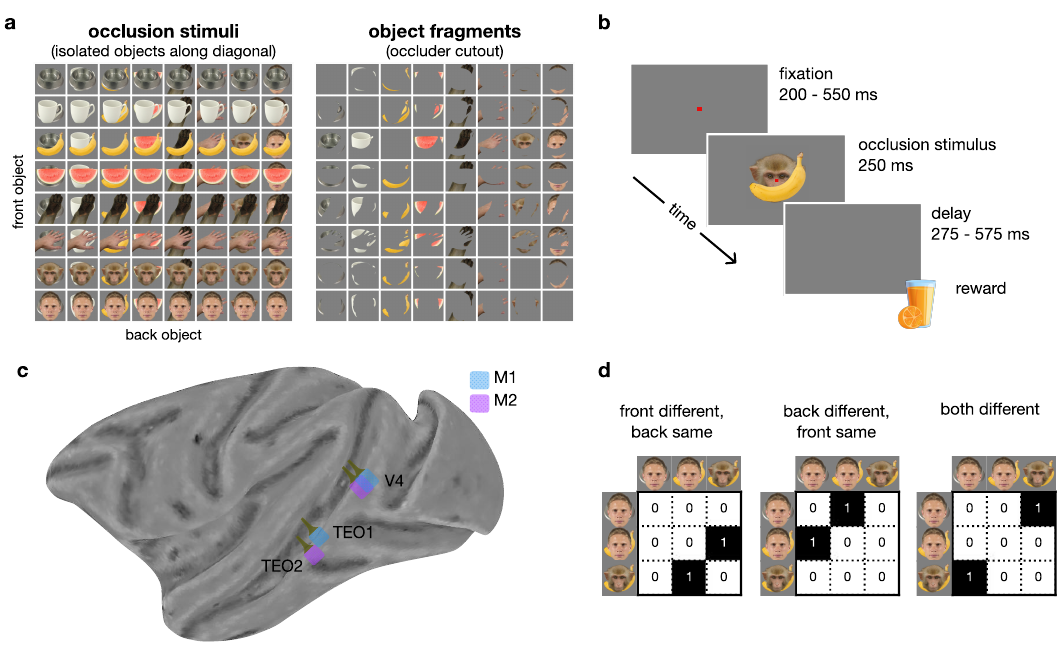}}
\caption{\textbf{Experimental design and recording sites.} \textbf{a,} Stimulus set. Monkeys viewed a factorial set of object--object occlusion stimuli constructed from eight objects, such that each object could appear as either the visible front object or the partially occluded back object. The stimulus set also included matched control images containing only the visible fragments of the back object.
\textbf{b,} Rapid serial visual presentation (RSVP) paradigm. Monkeys passively viewed the stimuli while maintaining fixation. Each trial began with a fixation period, followed by a 250-ms occlusion stimulus during which fixation was required. At stimulus offset, the fixation point disappeared, and successful trials were rewarded with juice after a variable delay.
\textbf{c,} Electrode implant locations in two macaque monkeys. Arrays were implanted in foveal V4 in both monkeys. The posterior inferotemporal implants differed across animals and were therefore analyzed separately: TEO1 denotes the more posterior region sampled in monkey M1, whereas TEO2 denotes the more anterior region sampled in monkey M2 (Supplementary Fig.~\ref{fig:mri_slices}).
\textbf{d,} Indicator matrices used to define stimulus-pair relationships for decoding and representational analyses. Stimulus pairs could differ in front-object identity while sharing the same back object, differ in back-object identity while sharing the same front object, or differ in both object identities.
}
\label{fig:exp_desc}
\end{figure}

To address these questions, we recorded multi-unit neural activity from macaque V4 and posterior inferotemporal cortex (area TEO), while monkeys passively viewed natural object--object occlusion stimuli in a rapid serial visual presentation task (\figurename~\ref{fig:exp_desc}a--c). The stimulus set was constructed from eight isolated images of natural objects: bowl, mug, banana, watermelon, monkey hand, human hand, monkey face, human face. We generated all ordered combinations of these objects as front and back objects, yielding a set of $8 \times 8 = 64$ occlusion stimuli in which one fully visible front object partially occludes one back object. Along the diagonal, we placed isolated objects. For each occlusion stimulus, we also generated a matched fragment-control image by deleting the front object and leaving only the image regions of the back object that were visible in the corresponding occlusion stimulus (\figurename~\ref{fig:exp_desc}a). These controls preserved the visual evidence available for the back object while removing the meaningful occluding object. During recording, monkeys maintained fixation throughout stimulus presentation, followed by a variable pre-reward delay, reward delivery, and inter-trial interval (\figurename~\ref{fig:exp_desc}b).

We analyzed the spatiotemporal dynamics of the population responses to occlusion stimuli at several complementary levels. We first used temporal generalization to measure how strongly and stably V4 and TEO represent the front and back objects. We then used cross-decoding between occlusion stimuli, fragment controls, and isolated objects to ask whether responses to the occluded object resemble its visible fragments or the whole object. Space--time factorized encoding models (stFEMs) let us test how object identity and front--back positional slots are organized across neurons and time. Finally, we compared these dynamics with CNNs that differ in recurrent architecture (ramping self-connections, lateral, top-down, or combined lateral and top-down recurrence) to identify which computations best account for them.

\section{Results}\label{sec2}
We recorded concurrently from Utah arrays implanted into foveal V4 and posterior inferotemporal cortex of two adult macaques (M1 and M2). The V4 arrays were placed at closely corresponding locations in both animals. Because of differences in local vasculature, the two inferotemporal arrays were placed at different locations along the posterior middle temporal sulcus (PMTS), near the classical TEO--TE boundary. The array in M1 (TEO1) was more posterior than that in M2 (TEO2; \figurename~\ref{fig:exp_desc}c; Supplementary Fig. ~\ref{fig:mri_slices}). These populations also differed in face selectivity and response variability (Supplementary Fig.~\ref{fig:latency_and_functional_characterization}). We therefore analyzed TEO1 and TEO2 separately, while combining V4 sessions across monkeys for region-level analyses and visualizations. All statistical comparisons between V4 and TEO were performed within monkey and paired by recording session, using simultaneously recorded V4 and TEO1 in M1 or V4 and TEO2 in M2.

Time-resolved analyses used spike trains smoothed with a Gaussian kernel ($\sigma=25$ ms; \textit{Methods}~\ref{method:preprocessing}). Because the kernel is symmetric, each smoothed time point incorporates spikes from both earlier and later times, which can make stimulus-driven information appear before its actual onset. We therefore interpret timing as differences between conditions within a region or between simultaneously recorded regions, and report windows of significant effects as descriptive cluster extents \citep{sassenhagen_cluster-based_2019}.

\subsection{Front-object information is stronger and more temporally stable than back-object information}
\label{sec:result_front_vs_back}
We first asked how information about the fully visible front object and the partially occluded back object evolved over time in V4, TEO1, and TEO2. For each recording session, we trained and tested Fisher linear discriminant classifiers to decode object information at each time point (\figurename~\ref{fig:temporal_generalization}, row 1), separately for stimulus pairs differing only in the front object or only in the back object (\figurename~\ref{fig:exp_desc}d; \textit{Methods}~\ref{method:cross_temporal_decoding}). For front-object decoding, a separate Fisher linear discriminant was trained for each combination of (1) a pair of front objects, (2) a shared back object, and (3) a time point. For back-object decoding, similarly, a separate classifier was trained for each combination of (1) a pair of back objects, (2) a shared front object, and (3) a time point. Significant linearly decodable object information emerged rapidly after stimulus onset in all three regions, but its temporal profile differed between regions. In V4, front- and back-object information emerged nearly simultaneously (19 and 23~ms after stimulus onset), whereas in TEO1 (20 and 46~ms) and TEO2 (48 and 62~ms) back-object information emerged after front-object information. Decoding accuracy was also higher for front than back objects from shortly after onset (21, 27 and 44~ms in V4, TEO1 and TEO2), with significant front--back differences persisting beyond stimulus offset in all regions. Statistical significance was assessed across latencies with temporal-cluster-based correction for multiple testing (\citep{maris_nonparametric_2007}; $p_{\mathrm{corrected}} < .05$; Supplementary Table~\ref{tab:supp_cluster_stats}).

These results used latency-specific decoders, which capture the instantaneous linear decodability of object identity (training and test data from the same time window), but do not measure how well the underlying code generalizes across time. We therefore performed temporal cross-decoding, in which each decoder trained at one time point was tested on data from every time point (\textit{Methods}~\ref{method:cross_temporal_decoding}). This yielded generalization-across-time (GAT) matrices \citep{meyers_dynamic_2008, carlson_representational_2013, king_characterizing_2014} for each region and each object position (\figurename~\ref{fig:temporal_generalization}; rows 2--3). To quantify temporal generalization, we developed a semi-parametric model that factorized each GAT matrix into two components: a one-dimensional nonparametric temporal profile describing the strength of decodable information over time, and a Gaussian temporal-similarity kernel characterizing how broadly representations generalize as a function of train--test time separation (\textit{Methods}~\ref{method:ctg_model_formulation}). The model captured the broad off-diagonal generalization structure of the empirical GAT matrices and fit most sessions well (Supplementary Fig.~\ref{fig:ctg_model_fits}a,b). The fitted Gaussian kernel width, $\sigma$, provides a model-based measure of temporal generalization, with larger values indicating that object information generalizes over a broader range of train--test temporal separations. For both V4 and TEO2, $\sigma$ was significantly larger for front-object than back-object decoding (one-sided Wilcoxon signed-rank tests, $p_{\mathrm{Holm}} = 7.32\times10^{-4}$; Supplementary Fig.~\ref{fig:ctg_model_fits}c; Supplementary Table~\ref{tab:supp_session_wilcoxon}), indicating that front-object representations were not only stronger but also more temporally stable in these two regions.

\subsection{TEO2 codes generalize more broadly across time than V4 codes}
\begin{figure}[h]
\centering
\makebox[\linewidth][c]{\includegraphics[]{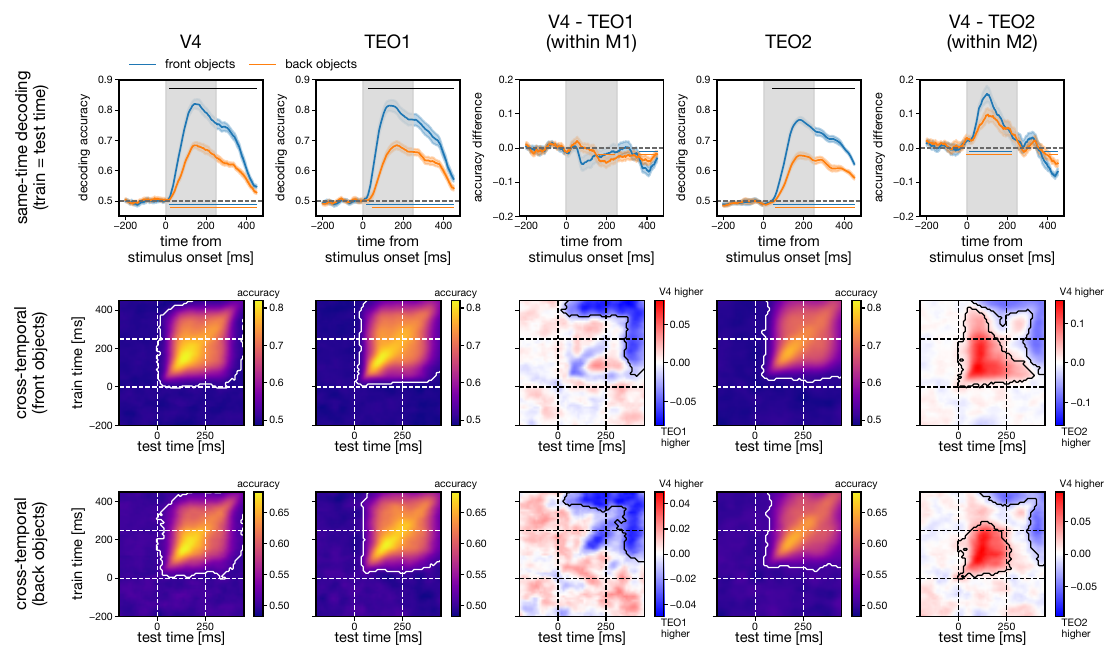}}
\caption{\textbf{Cross-temporal decoding of front and back objects across ventral visual areas.}
Columns show decoding results for V4, TEO1, and TEO2, together with paired between-area difference maps for V4 minus TEO1 in monkey M1 and V4 minus TEO2 in monkey M2. Within each recording session, we repeatedly subsampled the region with the larger number of spike-sorted neurons to match the neuron count of the simultaneously recorded region; all region accuracies and between-area accuracy difference maps were computed from these neuron-count-matched populations and averaged across subsamples.
Row 1 shows same-time decoding accuracy, using Fisher’s linear discriminant classifiers trained and tested at the same time point. Blue and orange traces indicate front- and back-object decoding, respectively; shaded error bands indicate standard error across sessions. Gray shading marks the stimulus-presentation epoch. For single-region columns (columns 1, 2, and 4), the dotted gray line indicates chance accuracy. Colored horizontal bars below the chance line indicate time points at which decoding exceeded chance statistically for the corresponding object condition, and the black horizontal bar above the traces indicates significant front–back differences.
For between-area columns (columns 3 and 5), traces show V4--TEO accuracy differences within each monkey; the dotted gray line at zero marks no difference between areas. Colored horizontal bars below it indicate time points at which this difference was statistically significant.
Rows 2 and 3 show generalization-across-time (GAT) matrices for stimulus pairs differing only in the front object (row 2) or only in the back object (row 3), decoded using Fisher's linear discriminant analysis trained and tested at all time points. Dashed lines indicate stimulus onset and offset. Contours indicate clusters with decoding significantly above chance in single-region maps or significantly different from zero in between-area difference maps. 
All statistical significance was tested using nonparametric cluster-based permutation tests correcting for multiple comparisons \citep{maris_nonparametric_2007}, with a threshold of $p < .05$ (Supplementary Table~\ref{tab:supp_cluster_stats}).
}
\label{fig:temporal_generalization}
\end{figure}

We then examined whether the temporal stability of object codes differed across regions. The between-region difference maps revealed differences in the magnitude and timing of decodable information (\figurename~\ref{fig:temporal_generalization}; columns 3 and 5). TEO1 showed higher decoding accuracy than V4 after stimulus offset for both front- and back-object decoding. The V4--TEO2 difference map revealed an early period of higher decoding accuracy in V4, followed by a period in which TEO2 exceeded V4. These accuracy-difference maps indicate when decoding performance differed between regions, but they do not isolate the extent of temporal generalization, because they are also affected by differences in response amplitude, latency, and duration.

We therefore compared the fitted Gaussian kernel width, $\sigma$, across regions using the temporal-generalization model described above (\textit{Results}~\ref{sec:result_front_vs_back}; \textit{Methods}~\ref{method:ctg_model}). In M2, TEO2 showed broader generalization than V4 for both front- and back-object decoding with significantly larger $\sigma$ (one-sided Wilcoxon signed-rank tests, $p_{\mathrm{Holm}} \leq .0103$; Supplementary Fig.~\ref{fig:ctg_model_fits}c; Supplementary Table~\ref{tab:supp_session_wilcoxon}), suggesting that object information in TEO2 is carried by a more stable representational format, whereas V4 representations generalize over a shorter time window. The fitted kernel width did not differ significantly between TEO1 and V4 for either object position (front or back, $p_{\mathrm{Holm}} = 1.0$).

\subsection{V4 and TEO1 represent locally visible features, whereas TEO2 represents isolated objects amodally}
\label{sec:binary_cross_decode}

We next asked what representational format supports back-object decoding under occlusion. One possibility is that back-object identity is decoded primarily from the visible fragments that remain after occlusion, with a population code dominated by the available image evidence. A second possibility is that the visual system amodally completes the representation of the occluded object, yielding a population code more aligned with the corresponding isolated whole object. To distinguish these alternatives, we trained two types of binary object decoders, isolated-object decoders and object-fragment decoders, using Fisher linear discriminants to cross-decode back-object identity (\figurename~\ref{fig:cross_decode}a, schematic; \textit{Methods}~\ref{method:binary_cross_decode}). 

One binary \textit{isolated-object decoder} was trained for each pair of objects, using responses to the two objects in their isolated, unoccluded form (\figurename~\ref{fig:cross_decode}a, left, decoder~(1)). We then applied each isolated-object binary decoder to all occlusion stimuli containing either of the two objects as the back object (behind some other shared front object). The decoder trained to discriminate isolated-object responses to $A$ versus $B$, thus, was used to cross-decode each occlusion stimulus with back object $A$ or $B$ behind any front object $C$ (where $A$, $B$, and $C$ are three distinct objects). One binary \textit{object-fragment decoder} was trained for each pair of back objects $A$ and $B$ appearing behind the same front object $C$. The training stimuli were object fragments that exactly matched the visible portions of objects $A$ and $B$ as partially occluded by $C$, with the region occupied by $C$ cut out (\figurename~\ref{fig:cross_decode}a, left, decoder~(2)). Each fragment-trained decoder was then tested on responses to the two corresponding occlusion stimuli. Isolated-object-trained decoders measured the extent to which occluded back-object representations aligned with isolated-back-object responses, whereas fragment-trained decoders measured alignment with locally visible image evidence. Cross-decoding accuracy (0 or 1 for each image) was averaged across images and recording sessions.

In V4 and TEO1, fragment-trained decoders generalized more strongly to occluded back objects than isolated-object-trained decoders did. This difference was brief in V4 (cluster-based permutation test; 110--210~ms, $p_{\mathrm{corrected}}=.002$; Supplementary Table~\ref{tab:supp_cluster_stats}) but especially pronounced in TEO1, where it persisted beyond stimulus offset (70--320~ms, $p_{\mathrm{corrected}}=.001$). Thus, although isolated-object-trained classifiers could decode back-object identity above chance for an extended period in these regions (\figurename~\ref{fig:cross_decode}a, colored horizontal bars below the chance line), the representations in V4 and TEO1 more closely reflected the visible object fragments. In these areas, occluded-object identity therefore appears to be encoded predominantly through the local image features that remain visible under occlusion.

TEO2 showed the opposite pattern. Isolated-object-trained decoders generalized more strongly to occluded back objects than did fragment-trained decoders (100--170ms and 200--450ms, $p_{\mathrm{corrected}}\le .022$), indicating that TEO2 represents the occluded object in a format more closely aligned with its isolated-object representation. Because the fragment-trained decoders were trained on exactly the visible portion of the back object at the same retinal position, this reversal suggests that TEO2 represents the same visible input differently depending on whether the absence of a portion of the object is explained by an occluder, as in amodal completion \citep{michotte_complements_1964, kanizsa_organization_1979}. This does not imply that TEO2 is insensitive to the visible fragments; rather, the population code for the occluded back object is no longer dominated by those fragments, but appears to reflect a more abstract, object-level code.

\subsection{The occluder competitively suppresses back-object representations below the level of visually matched fragments}
\label{sec:one-vs-rest_cross_decode}

\begin{figure}[H]
\centering
\makebox[\linewidth][c]{\includegraphics[width=\linewidth]{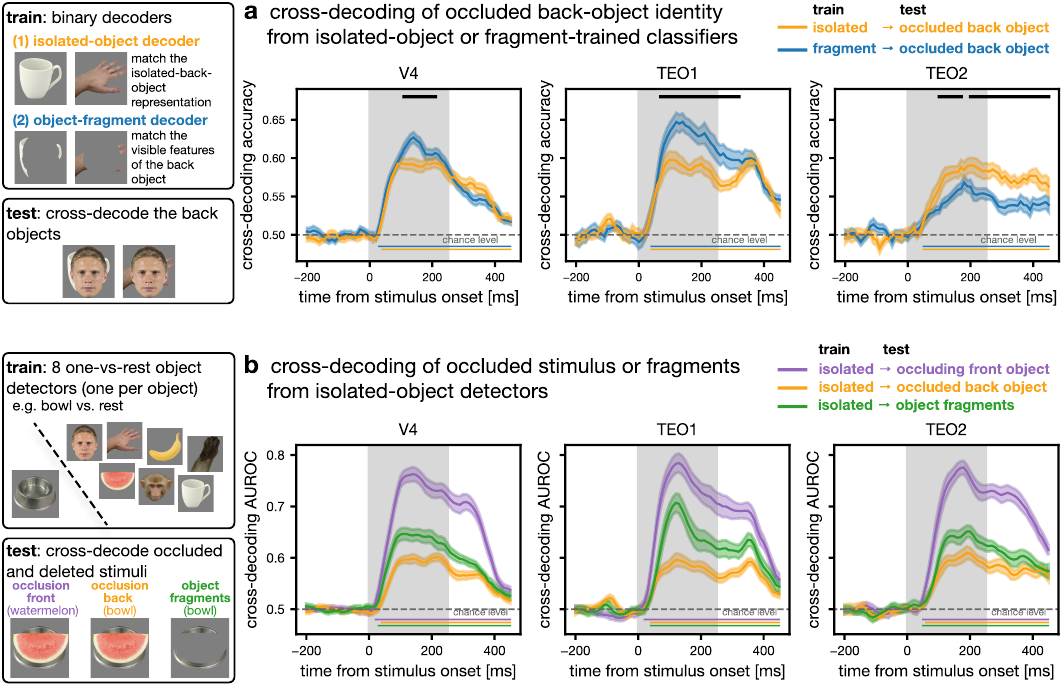}}
\caption{\footnotesize\textbf{Cross-decoding identifies a shift from fragment-based to isolated-object-like coding of occluded objects and reveals suppression of the occluded object by the occluder.}
\textbf{a,} Cross-decoding accuracy for occluded back-object identity. For each stimulus pair sharing the same front object and differing only in back-object identity, Fisher's linear discriminant was trained on responses to the corresponding isolated objects (orange) or to the matched visible back-object fragments (blue), then tested on the occlusion stimulus pair. Schematic (left) illustrates training and test conditions for each decoder type.
Shaded error bands denote standard error across sessions. The gray vertical region indicates the stimulus presentation epoch. Colored horizontal bars indicate time points at which decoding was significantly above chance (one-sided, $p_{\mathrm{corrected}}<0.05$); black horizontal bars indicate time points at which isolated-object- and fragment-trained decoders differed significantly (two-sided, $p_{\mathrm{corrected}}<0.05$).
\textbf{b,} Cross-decoding AUROC from eight one-vs-rest isolated-object detectors trained on isolated-object responses and tested on responses to the occluding front object (purple), occluded back object (orange), or object fragments (green). Schematic (left) illustrates training and test conditions. Plotting conventions are as in \textbf{a}.
}
\label{fig:cross_decode}
\end{figure}

Placing an object in front of another object could cause competition between both objects' representations, in addition to partial occlusion of the back object. We therefore wanted to further characterize how occlusion modulates representations of objects that are only partially visible. For each of the eight object identities, we trained a binary detector that discriminated responses to that object from responses to all other seven objects, using responses to isolated (unoccluded) objects (\figurename~\ref{fig:cross_decode}b, schematic; \textit{Methods}~\ref{method:one_vs_rest_cross_decode}). We then tested all eight detectors on responses elicited by each occlusion and object-fragment stimulus. For each stimulus, every detector independently judged whether its preferred object was present. 

Note that while the previous section reported results of binary decoders trained to discriminate isolated-object or object-fragment pairs, the isolated-object decoders reported here are one-versus-rest detectors: each detects the presence of one of the eight objects against the absence of that object (i.e., any of the other seven objects presented in isolation). Because one detector is trained per object, all eight detectors can be applied simultaneously and independently to an occlusion stimulus, enabling us to separately assess how strongly the front object (e.g., watermelon) and the back object (e.g., bowl) are each represented. This is not possible with a binary pair decoder, which yields only a single discriminant readout (watermelon versus bowl) rather than independent evidence for each object.

We used the isolated-object detectors to assess the representational strength of the occluding front object, the partially occluded back object, and the fragments remaining when the portions of an object that would be occluded by another object are cut out. Because the object-fragment and occluded back-object conditions contain identical visible image content from the occluded back object, any difference in isolated-object detector generalization reflects modulation by the co-present front object.

We quantified performance as an area under the receiver operating characteristic curve (AUROC), scoring the target object against the six competing objects outside the front--back object pair defining each stimulus. Because each fragment stimulus was constructed from the same pair as its matched occlusion stimulus, the same six competing objects applied in all three conditions (\textit{Methods}~\ref{method:one_vs_rest_cross_decode}). We evaluated isolated-object detector generalization to occluding front object (isolated-to-front AUROC), the occluded back object (isolated-to-back AUROC), and the matched visible object fragment (isolated-to-fragment AUROC). We averaged AUROC across object identities and recording sessions for each condition (\figurename~\ref{fig:cross_decode}b).

Across all three regions, isolated-object detector AUROC was significantly above chance for all three conditions from shortly after stimulus onset, persisting beyond stimulus offset (one-sided, cluster-corrected $p < .05$; \figurename~\ref{fig:cross_decode}b, colored horizontal bars below the chance line). Isolated-object detector generalization performance followed a consistent ordering in all regions: AUROC was the highest for the occluding front object, followed by object fragments, and lowest for the occluded back object, with differences between each pair of conditions significant in each region over a sustained period (two-sided, $p_{\mathrm{corrected}}<.05$; Supplementary Table~\ref{tab:supp_cluster_stats}). Notably, isolated-to-fragment AUROC was significantly higher than isolated-to-back AUROC, indicating that the presence of the front object actively suppressed the neural representation of the back object beyond what would be expected from occlusion-induced visibility loss alone. This suppressive effect was observed in all three regions.

Cross-regional differences in isolated-to-fragment AUROC were assessed using neuron-count-matched analyses (Supplementary Figure~\ref{fig:fig3b_supplement}). Isolated-to-fragment AUROC in TEO1 exceeded AUROC in V4 over a late post-stimulus window (350--420 ms; two-sided, cluster-corrected $p=.005$; Supplementary Table~\ref{tab:supp_cluster_stats}), suggesting that visible object fragments become increasingly aligned with isolated-object representations at later post-stimulus intervals in TEO1. Isolated-to-fragment AUROC in TEO2 was instead significantly lower than in V4 early after stimulus onset (40--120 ms, $p_{\mathrm{corrected}}=.001$), suggesting that fragment representations in TEO2 are less aligned with isolated-object representations than those in V4 at short latencies. TEO1, thus, appears to support generalization from isolated objects to object fragments better than V4 does, whereas at earlier latencies TEO2 represents fragments more distinctly from isolated objects.

\begin{figure}[tbp]
\centering
\makebox[\linewidth][c]{\includegraphics[width=0.98\linewidth]{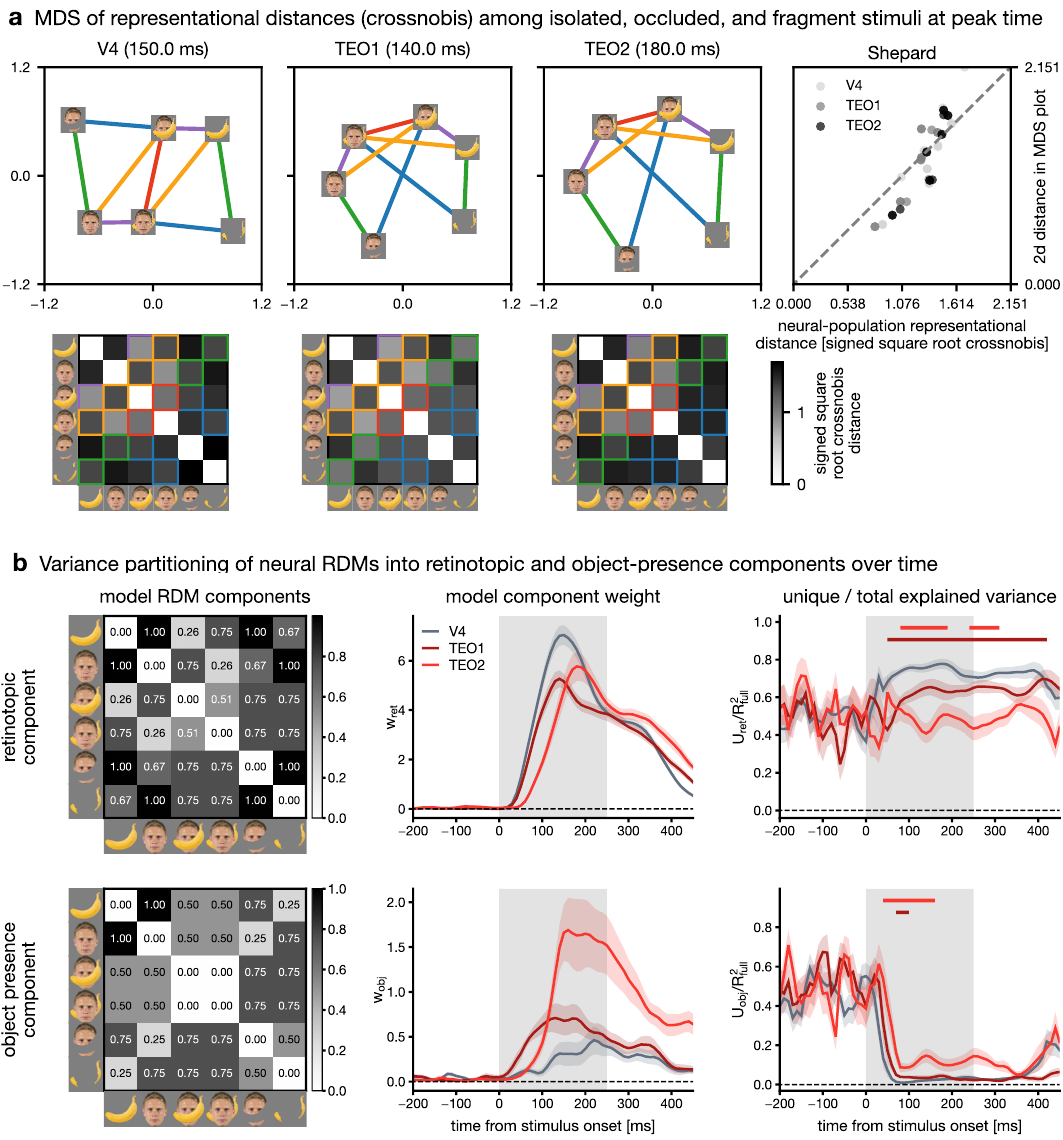}}
\caption{\footnotesize\textbf{The representational geometry progressively deemphasizes visual features and reveals the objects present.}
\textbf{a,} Representational geometry of isolated objects, occluded objects, and object fragments. For each object pair \{A, B\}, representational distances were estimated (crossnobis estimator) among neural responses to the six stimulus conditions: isolated object A, isolated object B, A occluding B, B occluding A, and the two object-fragment controls. The $6\times6$ crossnobis RDMs were averaged across all object pairs and recording sessions for each region, and the averaged distances were then transformed using the signed square root to express them on a Euclidean-distance scale (bottom row). Stimulus icons are shown for one example object pair; because RDMs were averaged across all ordered object pairs, the matrices are symmetric. Top row shows the two-dimensional MDS embeddings of the averaged RDM at the time of maximum mean representational distance for each region. Colored edges highlight five pairwise distances: between the occlusion stimuli containing the same objects in opposite depth orders (red); occlusion stimulus to the corresponding isolated front object (purple), occlusion stimulus to the corresponding isolated back object (orange); occlusion stimulus to the matched visible back-object fragment (blue); and back-object fragments to the isolated back object (green). Colors match the corresponding cross-decoding comparisons in
\figurename~\ref{fig:cross_decode}; colored outlines in the RDMs mark the matrix entries for the edges of the same color.
The Shepard plot (right) reveals that the 2D MDS distances are approximately proportional to the high-dimensional representational distances (Pearson correlation: 0.898; cosine similarity: 0.986). By 180 ms, the TEO2 representation co-localizes the two depth orders, emphasizing which objects are present rather than their visual appearance (fully visible in front, partially occluded in the back).
\textbf{b,} Model-based variance partitioning of the neural RDMs over time. \textit{Left,} model RDMs defined over the same six conditions as in \textbf{a}. The retinotopic model is the proportion of foreground pixels that differ between two stimuli. The object-presence model (bottom) is the city-block distance between two-dimensional object-evidence vectors, in which isolated objects provide full evidence for one identity, occlusion stimuli provide full evidence for both identities, and object fragments partial evidence for the corresponding identity (\textit{Methods}~\ref{method:variance_partitioning}); for display, these distances are divided by 2 so that both models predict values in $[0, 1]$. Before fitting, each model RDM was scaled to unit Euclidean norm.
\textit{Middle,} non-negative least-squares weights obtained by jointly fitting the two model RDMs to the vectorized neural RDM at each session and time point. The untransformed crossnobis estimates were used so that the models were fit to the original squared-distance estimates. The fitted weights inherit the scale of the neural crossnobis distances and therefore depend on region-specific factors such as neuron count and signal-to-noise ratio; they are interpretable within regions but not directly comparable across regions.
\textit{Right,} the unique contribution of each model RDM component expressed as a fraction of the variance explained by the full two-component fit. Unique variance was estimated using nested ordinary least-squares fits as the reduction in residual sum of squares from a model containing only the other component to a model containing both components. This normalization removes the arbitrary scale of the neural dissimilarities and enables cross-region comparison; under the null hypothesis that the neural RDM is unrelated to either component, each fraction is expected to be 0.5, as reflected in the pre-stimulus baseline. Lines and shading show mean and standard error across sessions; gray shading indicates stimulus presentation. Horizontal bars indicate significant TEO--V4 differences (two-sided cluster-based permutation test, cluster-level $p<0.05$).
}
\label{fig:mds}
\end{figure}

\subsection{Representational geometry progressively reorganizes from visual-feature toward amodal whole-object representations}
\label{sec:mds}

The cross-decoding results revealed how well the neural population in each area supports object decoding across stimulus types, but they do not directly reveal the geometry of the representations in the neural population-response space. We therefore used representational similarity analysis (RSA; \citep{kriegeskorte_representational_2008, nili_toolbox_2014, diedrichsen_comparing_2021, schutt_statistical_2023}) to examine how isolated-object, occlusion, and object-fragment stimuli were arranged in each region's representational space. For each ordered pair of objects $(A, B)$, we computed a $6\times6$ representational dissimilarity matrix (RDM) using the cross-validated Mahalanobis (crossnobis) distance estimator \citep{nili_toolbox_2014, walther_reliability_2016, diedrichsen_comparing_2021} (\textit{Methods}~\ref{method:mds}). The RDM contains the unbiased distance estimates among response patterns to six conditions: isolated object $A$, isolated object $B$, $A$ occluding $B$, $B$ occluding $A$, and the two corresponding visible object-fragment controls. Because the crossnobis distance estimator uses the same multivariate noise normalization as Fisher's linear discriminant, with the noise covariance estimated from trial residuals using a shrinkage-regularized estimator \citep{ledoit_improved_2003, kriegeskorte_information-based_2006, walther_reliability_2016}, it provides a geometric measure that is consistent with our cross-decoding analyses. All hypothesis tests of stimulus distances used the unbiased, untransformed crossnobis estimates. We averaged these $6 \times 6$ RDMs across all ordered object pairs and recording sessions and, for visualization only, applied the signed-square-root transform to the averaged crossnobis estimates to convert the squared dissimilarities to a Euclidean-distance scale. We visualized the resulting population-level geometry using multidimensional scaling (MDS; \figurename~\ref{fig:mds}a). For each region, we show the MDS embedding at the time point of maximum mean representational distance among the six conditions (MDS embeddings across the full time course are shown in Supplementary Fig.~\ref{fig:mds_timecourse}). Distances of interest are drawn as colored edges, using colors matching the corresponding cross-decoding comparisons in \figurename~\ref{fig:cross_decode}. In all three regions, each of the nine unique pairwise distances among the six conditions (of 15 total distances) was significantly greater than zero (one-sided Wilcoxon signed-rank tests across sessions at held-out peak time points; all $p_{\mathrm{Holm}}<.005$), indicating that all six conditions elicited reliably distinct population responses.

When $A$ is placed in front of $B$, two things happen at once: A is added, and a part of $B$ is hidden. 
The distance from the isolated object to object fragments measures the effect of \textit{deleting} the occluded portion (green); the distance from object fragments to the occlusion stimulus measures the effect of \textit{adding} the occluder, with the visible portion of $B$ held identical (blue); and the distance from the isolated object to the occlusion stimulus measures the two changes combined (orange). The cross-decoding analyses probed some of these relationships individually; placing all six conditions in a common representational space allowed us to ask how they are jointly organized, and in particular whether object identity structures the geometry beyond local visible features. 

If visible object fragments were integrated into a whole-object representation, they would lie closer to the isolated object than to the occlusion stimulus (green $<$ blue). If the occluded back object were represented in a whole-object format, the occlusion stimulus would lie closer to the isolated object than to the visually matched fragment (orange $<$ blue). In V4, neither of these predictions of the whole-object-representation hypothesis was supported (one-sided Wilcoxon signed-rank tests; both $p_{\mathrm{Holm}}>.11$; Supplementary Table~\ref{tab:supp_session_wilcoxon}), consistent with a geometry dominated by local visible features. In TEO1, the first prediction was supported: fragments were closer to the isolated object than to the occlusion stimulus ($p_{\mathrm{Holm}}=.00049$), indicating greater whole-object alignment of fragment representations. In TEO2, both predictions were supported (both $p_{\mathrm{Holm}}=.027$), showing that both fragment and occluded-object representations were organized according to object identity. Together, these results reveal a progressive shift from local-feature-based to object-based representational geometry.

A prominent feature of TEO2 is that it represents as similar -- despite substantial visual dissimilarity -- two occlusion stimuli that contain the same two objects but differ in the depth ordering of the objects. Such depth-order inverted pairs of stimuli (with the same two objects present) appear to have more similar representations in TEO2 than in the other two regions (red connection lines in \figurename~\ref{fig:mds}a). However, crossnobis distances are not directly comparable across regions and assessing the hypothesis of a representation of the objects present requires a model-based analysis. We used model-based RSA to quantify to what extent each region can be accounted for as a representation of retinotopic features and as a representation of which objects are present in the scene (\figurename~\ref{fig:mds}b; \textit{Methods}~\ref{method:variance_partitioning}). 

We modeled each session's $6\times6$ RDM as a non-negative linear combination of two model RDM components, each scaled to unit norm (\figurename~\ref{fig:mds}b, left). The retinotopic component RDM quantified dissimilarity according to the proportion of foreground pixels that differed between two stimuli. The object-presence component RDM quantifies to what extent the evidence for each object being present differs between stimuli. Each stimulus condition is represented as a vector with one evidence entry for each of the two objects, where 0 indicates absence, 0.5 indicates fragmented presence, and 1 indicates presence (as either the fully visible front object or as the partially occluded back object; evidence vectors for all six conditions are listed in \textit{Methods}~\ref{method:variance_partitioning}). In an occlusion stimulus, the front object explains why not all of the back object is visible and the image is perfectly consistent with the presence of the back object, so the evidence entry is 1 for both objects. In a fragment stimulus, the evidence is mixed since the fragmentation is not explained by the context, so the evidence entry is 0.5. To compute the object-presence component RDM, we measure dissimilarity between two stimuli as the summed absolute difference between the 2-entry evidence vectors (Manhattan distance). Stimuli were similar to the extent that they contained the same objects, irrespective of visible extent or depth ordering. The object-presence component thus formalizes amodal completion: missing parts that are explained by an occluder do not reduce the evidence for an object, whereas missing parts that are not explained do \citep{kanizsa_organization_1979, kellman_theory_1991}. The two RDM model components differ most in their predictions when object identity and image content are decoupled. For example, the depth-reversed occlusion stimuli differ substantially in their pixel content but contain the same two objects, whereas an occlusion stimulus and its front object in isolation share most of their visible content but differ in which objects are present. 

\figurename~\ref{fig:mds}b shows the results of the model-based RSA analysis. The middle panel shows the temporal dynamics of the retinotopic and object-presence components for V4, TEO1, and TEO2. The weight of the retinotopic component begins to rise at about the same time in V4 and TEO1, but roughly 20 ms later in TEO2. The peak weight of the retinotopic component is highest for V4. The object-presence component weight, conversely, is lowest in V4 and highest in TEO2. Since the weight scaling depends on the noise level in each region, an inferential analysis requires consideration of the unique variance explained by each model component in each region.

Since the two component RDMs were moderately correlated ($r=.51$), each explains some variance uniquely and some in common with the other. We define the unique variance explained by each component RDM as the extra variance explained when the component is added to the model (full-model explained variance minus reduced-model explained variance), and express the unique variance as a fraction of the total variance explained by the full model (the two components together). This method yields a scale-independent measure of the contribution of each model component that can be compared across regions (\textit{Methods}~\ref{method:variance_partitioning}).

The right panel of \figurename~\ref{fig:mds}b shows the unique-variance analysis. Before stimulus onset, the model cannot explain significant variance, so the unique portion explained by each component was equal (0.5). In V4, the unique retinotopic fraction -- variance explained by image pixel change alone -- rose after stimulus onset and remained high, while the unique object-presence fraction remained low throughout the post-stimulus period. Thus, V4's geometry is dominated by retinotopic content, with the object-presence model explaining little beyond what the two model components share. TEO1 showed a similar overall qualitative pattern with a weaker retinotopic contribution, its unique retinotopic fraction falling below that of the simultaneously recorded V4 over a sustained window (50--420~ms; $p_{\mathrm{corrected}} = .001$; Supplementary Table~\ref{tab:supp_cluster_stats}). Its unique object-presence fraction exceeded that of V4 only transiently (70--100~ms, $p_{\mathrm{corrected}} = .047$). TEO2 showed both a lower portion of the variance uniquely explained by the retinotopic component and a higher portion uniquely explained by the object-presence component, relative to simultaneously recorded V4. TEO2's unique retinotopic fraction was lower from 80--190~ms ($p_{\mathrm{corrected}}=.017$) and 240--310~ms ($p_{\mathrm{corrected}}=.037$), while its unique object-presence fraction was higher from 40--160~ms ($p_{\mathrm{corrected}}=.02$). These results suggest a transformation across stages of the visual hierarchy, from an image-based retinotopic representation (V4), through an intermediate representation that is less reflective of local image features (TEO1), to a more amodal, whole-object-like representation that better reflects which objects are present and deemphasizes their relative visual prominence (TEO2).

\begin{figure}[!tbp]
\centering
\makebox[\linewidth][c]{\includegraphics[width=0.99\linewidth]{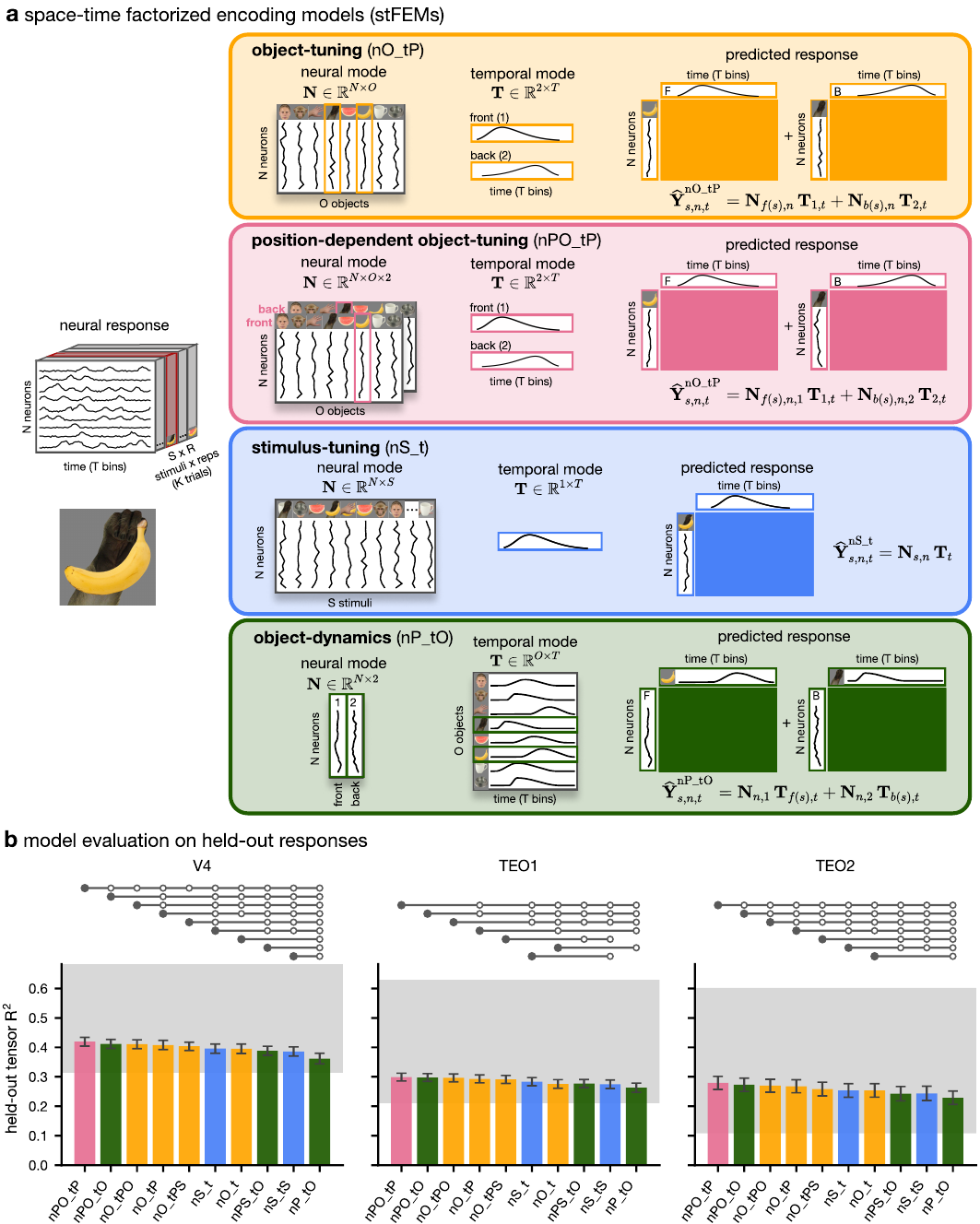}}
\caption{\footnotesize\textbf{Space–time factorized encoding models favor compositional, position-dependent object patterns scaled by front–back temporal profiles.}
\textbf{a,} Schematic of the encoding model families. We denote the neural responses as a tensor $\mathbf{Y} \in \mathbb{R}^{D \times L \times S \times R}$ of $D$ neurons, $L$ time bins, $S=56$ occlusion stimuli and $R$ repetitions. Each stimulus $s$ contains a front object $f(s)$ and a back object $b(s)$ drawn from $O=8$ object identities. Each model factorizes the response into a neural mode (n; patterns across neurons) and a temporal mode (t; response profiles over time). Model labels list the factors indexing the neural mode (letters following n) and the temporal mode (letters following t): O, object; P, position; S, stimulus. One variant of each family is shown. In the object-tuning model (nO\_tP), the neural mode contains one population pattern for each object, shared across front and back positions, and the temporal mode contains one front and one back temporal profile, shared across objects; the predicted response is the sum of the front- and back-object population patterns, each weighted over time by its position-specific temporal profile. The position-dependent object-tuning model (nPO\_tP) is as nO\_tP, except that each object has a separate population pattern for each position. In the object-dynamics model (nP\_tO), these roles are reversed: the neural mode contains one population pattern per position, and the temporal mode contains one temporal profile per object, shared across positions. In the stimulus-tuning model (nS\_t), the neural mode contains a separate population pattern for each occlusion stimulus, combined with a single temporal profile shared across stimuli. 
\textbf{b,} Cross-validated $R^2$ between predicted and held-out responses across neurons, stimuli and time bins (0--450 ms), averaged across leave-one-repetition-out folds. Per-neuron baselines were estimated from training trials and subtracted from both training and held-out responses. Bars show mean and standard error across sessions. Colors indicate model family; models are ordered by mean $R^2$ across regions. Gray band, estimated noise ceiling (\textit{Methods}~\ref{method:stfem_noise_ceiling}). Each annotation row marks one model (filled circle) and every model it predicted significantly better (open circles; two-sided Wilcoxon signed-rank tests across sessions, Holm-corrected across all 45 model pairs within each region, $p_{\mathrm{Holm}}<.05$).}
\label{fig:stFEMs}
\end{figure}

\begin{table}[htbp]
\centering
\caption{\textbf{Space--time factorized encoding model variants.}
All ten model variants, grouped by family.}
\label{tab:stfem_model_variants}

\scriptsize
\renewcommand{\arraystretch}{1.15}
\setlength{\tabcolsep}{3pt}

\begin{tabularx}{\linewidth}{
@{}
>{\raggedright\arraybackslash}p{0.20\linewidth}
>{\raggedright\arraybackslash}p{0.18\linewidth}
>{\raggedright\arraybackslash}p{0.18\linewidth}
>{\raggedright\arraybackslash}X
>{\raggedright\arraybackslash}p{0.09\linewidth}
@{}}
\toprule

\textbf{Family} &
\textbf{Neural mode $\mathbf{N}$} &
\textbf{Temporal mode $\mathbf{T}$} &
\textbf{Stimulus response prediction} &
\textbf{Model label} \\
\midrule

\textbf{Object-tuning:} \\ object tuning shared across positions
& neurons $\times$ objects
& $1 \times$ time
& $(\mathbf{N}_{n,f(s)}+\mathbf{N}_{n,b(s)})\,\mathbf{T}_t$
& \textbf{nO\_t} \\
\cmidrule(lr){3-5}

&
& positions $\times$ time
& $\mathbf{N}_{n,f(s)}\,\mathbf{T}_{1,t}+\mathbf{N}_{n,b(s)}\,\mathbf{T}_{2,t}$
& \textbf{nO\_tP} \\
\cmidrule(lr){3-5}

&
& positions $\times$ objects $\times$ time
& $\mathbf{N}_{n,f(s)}\,\mathbf{T}_{1,f(s),t}+\mathbf{N}_{n,b(s)}\,\mathbf{T}_{2,b(s),t}$
& \textbf{nO\_tPO} \\
\cmidrule(lr){3-5}

&
& positions $\times$ stimuli $\times$ time
& $\mathbf{N}_{n,f(s)}\,\mathbf{T}_{1,s,t}+\mathbf{N}_{n,b(s)}\,\mathbf{T}_{2,s,t}$
& \textbf{nO\_tPS} \\
\midrule

\textbf{Position-dependent object-tuning:} \\object tuning differs between positions
& neurons $\times$ positions $\times$ objects
& positions $\times$ time
& $\mathbf{N}_{n,1,f(s)}\,\mathbf{T}_{1,t}+\mathbf{N}_{n,2,b(s)}\,\mathbf{T}_{2,t}$
& \textbf{nPO\_tP} \\
\midrule

\textbf{Stimulus-tuning:}\\neurons tuned to holistic front--back pairs
& neurons $\times$ stimuli
& $1 \times$ time
& $\mathbf{N}_{n,s}\,\mathbf{T}_t$
& \textbf{nS\_t} \\
\cmidrule(lr){3-5}

&
& stimuli $\times$ time
& $\mathbf{N}_{n,s}\,\mathbf{T}_{s,t}$
& \textbf{nS\_tS} \\
\midrule

\textbf{Object-dynamics:}\\object-specific time courses shared across positions
& neurons $\times$ positions
& objects $\times$ time
& $\mathbf{N}_{n,1}\,\mathbf{T}_{f(s),t}+\mathbf{N}_{n,2}\,\mathbf{T}_{b(s),t}$
& \textbf{nP\_tO} \\
\cmidrule(lr){2-2}\cmidrule(lr){4-5}

& neurons $\times$ positions $\times$ objects
&
& $\mathbf{N}_{n,1,f(s)}\,\mathbf{T}_{f(s),t}+\mathbf{N}_{n,2,b(s)}\,\mathbf{T}_{b(s),t}$
& \textbf{nPO\_tO} \\
\cmidrule(lr){2-2}\cmidrule(lr){4-5}

& neurons $\times$ positions $\times$ stimuli
&
& $\mathbf{N}_{n,1,s}\,\mathbf{T}_{f(s),t}+\mathbf{N}_{n,2,s}\,\mathbf{T}_{b(s),t}$
& \textbf{nPS\_tO} \\
\bottomrule

\end{tabularx}
\end{table}

\subsection{Spatial activity patterns encode objects with distinct temporal profiles for front and back}

The cross-temporal decoding analyses showed that information about both the fully visible front object and the partially occluded back object is encoded with some stability over time. Further, cross-decoding helped us characterize the consistency of the representations across stimulus types. Decoding analyses can reveal the presence and format of information, but they operate in the inverse direction of brain information processing and do not test specific encoding hypotheses \citep{kriegeskorte_cognitive_2018, kriegeskorte_interpreting_2019}. Many different encodings can support decoding at the same accuracy. 

Are the representations object-specific neural patterns modulated over time? Are different sets of neurons dedicated to the front and the back object, or do front and back objects come to be represented in temporal succession? Do the temporal dynamics reflect which objects the monkey is looking at? To address these questions and better understand the spatiotemporal dynamics of the representations, we constructed a family of space-time factorized encoding models (stFEMs) that predict the neural responses to occlusion stimuli as products of neural modes and temporal modes motivated by specific hypotheses (\figurename~\ref{fig:stFEMs}a). The neural mode specifies the \textit{population pattern} (a spatial response pattern across neurons), and the temporal mode specifies the \textit{temporal profile} that scales this pattern over time. Each hypothesis determines which stimulus properties are represented in the neural mode and which in the temporal mode. It also specifies whether the spatiotemporal neural response is modeled as a single outer product of a neural and a temporal mode, or as a sum of two such outer products, one for the front and one for the back object. The shape of each neural and temporal mode is estimated from the data. We inferentially compared the encoding models in terms of how well they predict held-out responses (\textit{Methods}~\ref{method:stFEMs}).

The encoding models enable us to test a systematic set of hypotheses about how object identity (O), position (P: front or back), and stimulus identity (S; defined by the conjunction of objects and depth order) are reflected in the activity patterns across neurons and time (\tablename~\ref{tab:stfem_model_variants}). Model labels list the factors that index the neural mode (n) and the temporal mode (t). \textit{Object-tuning} models assign each object a neural pattern. These object-related neural modes are independent of scene context (i.e., the other object) and compositional: Responses to occlusion stimuli are predicted as linear combinations of the constituent object-related neural modes (nO), each scaled by a temporal profile that is shared across objects and positions (model label: nO\_t), position-specific (nO\_tP), or additionally object-specific (nO\_tPO) or stimulus-specific (nO\_tPS). The \textit{position-dependent object-tuning} model relaxes the assumption that each object has the same population pattern across positions. It allows each neuron's weight for an object to differ between the front and back positions, while retaining temporal profiles shared across objects at each position (nPO\_tP). 

Recent work has shown that the temporal evolution of population activity in macaque visual cortex carries object-category information beyond instantaneous neural patterns \citep{anthes_illusory_2026}. Motivated by this finding, we also considered \textit{object-dynamics} models, in which object identity is encoded in the temporal rather than neural mode. Each object is assigned a characteristic temporal mode (tO) that is consistent regardless of its position (front or back), reflecting the hypothesis that objects have intrinsic response dynamics that are preserved across positional roles. In the most constrained variant, neurons are assigned to positional slots (front, back), such that the neural mode only encodes \textit{where} and the temporal mode only encodes \textit{what} (model label: nP\_tO); further variants allow the neural mode to depend additionally on object identity (nPO\_tO) or on the stimulus (nPS\_tO). \textit{Stimulus-tuning} models treat each occlusion stimulus as a holistic condition, with no linear composition of constituent objects or positions: each of the 56 stimuli has its own population pattern, combined with a temporal profile that is shared across stimuli (nS\_t) or stimulus-specific (nS\_tS).

Varying the expressiveness of the neural and temporal modes within each family yielded ten models (\tablename~\ref{tab:stfem_model_variants}; \textit{Methods}). Many model pairs are nested and differ in a single assumption, enabling us to assess whether making the neural mode or the temporal mode specific to a particular stimulus property improves prediction of held-out responses. We fitted each model to baseline-subtracted responses averaged over training repetitions and evaluated its coefficient of determination ($R^2$) on held-out trials. $R^2$ is evaluated across the predicted tensor of stimuli, neurons, and time bins (from 0 to 450\,ms after stimulus onset). Models were compared across sessions with Holm-corrected Wilcoxon signed-rank tests (\textit{Methods}~\ref{method:stfem_cross_validation}).

The model comparisons favored a compositional account in which each object evoked a unique population pattern that depended on its position (front or back). This neural mode was modulated over time according to a position-dependent temporal mode shared across objects. The resulting spatiotemporal patterns for the front object and the back object are summed to predict the spatiotemporal response to each object-object occlusion stimulus. This \textit{position-dependent object-tuning} model (nPO\_tP) achieved the highest mean cross-validated $R^2$ in all three regions ($R^2 = .419, .299, .279$ for V4, TEO1, and TEO2, respectively; here and below, values for the three regions are reported in this order; \figurename~\ref{fig:stFEMs}b). It significantly outperformed all nine alternative models in V4 and TEO2 and all but nPO\_tO, nO\_tPO and nO\_tPS in TEO1 (all $p_{\mathrm{Holm}} \le .036$; Supplementary Table~\ref{tab:supp_encoding_comparisons}). To better illustrate the model differences, we plotted performance after subtracting the mean performance across models within each session and region (Supplementary Fig.~\ref{fig:stfem_r2_full_delta}). We next examined which aspects of this model accounted for its predictive advantage.

Object identity was better captured by population patterns across neurons than by characteristic temporal profiles. The model in which object identity was represented exclusively in the temporal mode (nP\_tO) had the lowest $R^2$ in every region. Even nO\_t, which assigns each object its own population pattern but uses a single temporal profile for all objects and positions, outperformed nP\_tO in every region ($\Delta R^2 = .0332, .0127, .0249$; all $p_{\mathrm{Holm}} \le .029$). More directly, adding object-specific population patterns to nP\_tO substantially improved prediction in every session in every region (nP\_tO $\rightarrow$ nPO\_tO; $\Delta R^2 = .0496, .0345, .0440$; all $p_{\mathrm{Holm}} \le .022$).

Making the temporal mode specific to position (front or back) improved prediction over a single shared temporal mode in all three regions (nO\_t $\rightarrow$ nO\_tP; $\Delta R^2 = .0129, .0170, .0141$; all $p_{\mathrm{Holm}} \le .022$). Even when population patterns already depended on both object identity and position, position-specific temporal profiles predicted responses better than object-specific ones in V4 and TEO2 (nPO\_tO $\rightarrow$ nPO\_tP; $\Delta R^2 = .0076$ and $.0064$, respectively; both $p_{\mathrm{Holm}} \le .022$) but not in TEO1 ($p_{\mathrm{Holm}}=1.0$). Object identity also contributed to temporal profiles: making temporal profiles additionally specific to object identity yielded smaller but significant improvements in V4 and TEO2 (nO\_tP $\rightarrow$ nO\_tPO; $\Delta R^2 = .0025$ and $.0019$; $p_{\mathrm{Holm}} = .043$ and $.029$, respectively) but not in TEO1 ($p_{\mathrm{Holm}}=.068$).

Beyond modulating temporal profiles, position (front or back) also co-determined the activity pattern across neurons evoked by each object. In nO\_tP, an object evokes the same population pattern in front and back positions, and position only selects the temporal profile (same for all objects). Making the population pattern specific to position improved prediction in all three regions (nO\_tP $\rightarrow$ nPO\_tP; $\Delta R^2 = .0111, .0062, .0114$; all $p_{\mathrm{Holm}} \le .022$). Alternatively, nO\_tPO extends nO\_tP by granting each object a different temporal profile for each position. This alternative model performs significantly worse than nPO\_tP in V4 and TEO2 (nO\_tPO $\rightarrow$ nPO\_tP, $\Delta R^2 = .0086$ and $.0095$; $p_{\mathrm{Holm}} = .000018$ and $p_{\mathrm{Holm}} = .0220$, respectively). The difference was not significant in TEO1 ($p_{\mathrm{Holm}}=.923$).

Making population patterns or temporal profiles specific to each occlusion stimulus did not improve prediction. In the stimulus-tuning model with a shared temporal profile (nS\_t), each of the 56 occlusion stimuli has its own population pattern. However, this model did not outperform nO\_t, which combines constituent-object patterns using a single shared temporal profile (nO\_t $\rightarrow$ nS\_t; all $p_{\mathrm{Holm}} > .76$), and performed worse than the compositional nO\_tP model in V4 and TEO2 ($\Delta R^2 = .012$ and $.014$; both $p_{\mathrm{Holm}} \le .022$), with no significant difference in TEO1. Giving each stimulus its own temporal profile further reduced held-out prediction in all three regions (nS\_t $\rightarrow$ nS\_tS; $\Delta R^2 = -.0098, -.0089, -.0101$; all $p_{\mathrm{Holm}} \le .036$). These results are consistent with a compositional account, in which the response to an occlusion stimulus is constructed from neural modes that depend on the objects and their positions, rather than from neural modes specific to each stimulus.

We also asked whether an object's contribution depended on the other object in the stimulus, while the response remained the sum of separate front-object and back-object components. Allowing either the population pattern (nPS\_tO) or the temporal profile (nO\_tPS) to depend on the other object did not improve prediction in any region (\ref{supp:context_dependence}).

In sum, the stFEM comparisons showed a consistent pattern across V4, TEO1 and TEO2: Models that encoded object identity in neural population patterns and position (front or back) in the temporal profiles predicted held-out responses better than models that had temporal profiles specific to the object or the stimulus (i.e., object pair and depth order). Despite the emergence of an amodal representation in TEO2, thus, the spatiotemporal responses of the three regions share a broadly similar compositional structure that jointly encodes object identity and depth order.

\subsection{Lateral recurrence best explains V4--TEO representational dynamics during occlusion}

\begin{figure}[H]
\centering
\makebox[\linewidth][c]{\includegraphics[width=\linewidth]{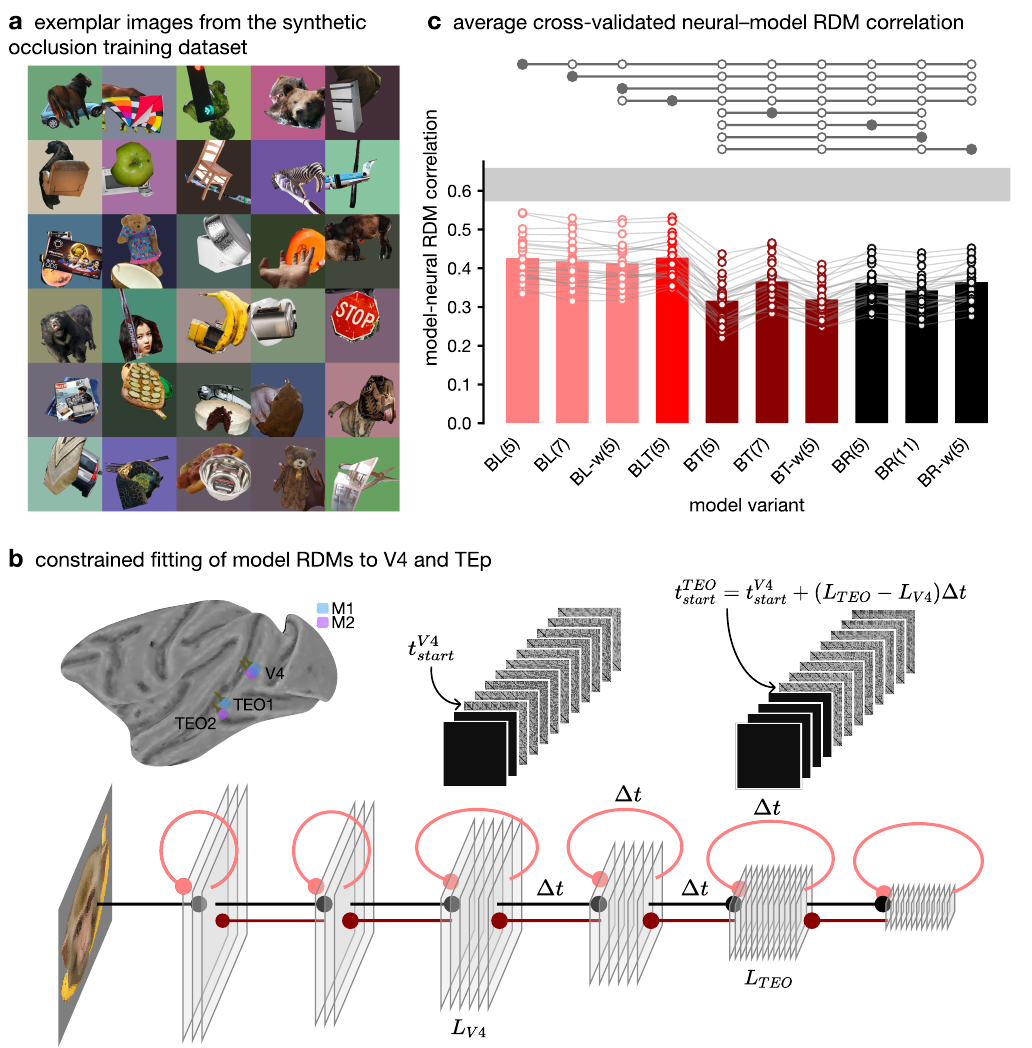}}
\caption{\footnotesize\textbf{Fitting recurrent convolutional networks to V4--TEO representational dynamics.}
\textbf{a,} Example images from the synthetic object--object occlusion dataset used to train recurrent convolutional networks. Each image contained two segmented object exemplars composited on a uniformly colored background, with one object partially occluding the other. 
\textbf{b,} Schematic of the constrained model--neural RSA procedure. For each monkey and held-out recording session, V4 and TEO were fitted jointly. Each area was assigned a candidate model layer, $L_{\mathrm{V4}}$ and $L_{\mathrm{TEO}}$, with V4 constrained to an earlier layer than TEO ($L_{\mathrm{V4}} < L_{\mathrm{TEO}}$). A single timestep duration, $\Delta t$, was fitted and shared by both areas. It set both the duration of one recurrent step and the propagation delay between adjacent model layers. The V4 response onset, $T_{\mathrm{start}}^{\mathrm{V4}}$, was a free parameter. The TEO response onset was constrained by $T_{\mathrm{start}}^{\mathrm{TEO}} = T_{\mathrm{start}}^{\mathrm{V4}} + (L_{\mathrm{TEO}} - L_{\mathrm{V4}})\,\Delta t$, so the propagation delay between areas was fully determined by their layer separation and the shared timestep (illustrative fitting landscapes are shown in Supplementary Fig.~\ref{fig:supp_dnn_fitting}). Model RDM trajectories were interpolated (and extrapolated beyond the final model timestep) to the neural time axis before computing model--neural RDM correlations.
\textbf{c,} Cross-validated model--neural RDM correlations for each recurrent model variant, averaged across V4 and TEO within each held-out recording session and pooled across both monkeys. Open circles show individual held-out session scores, with thin gray lines connecting the same session across models. The gray shaded region indicates the estimated neural noise-ceiling bounds. Model variants include bottom-up connections with lateral recurrence (BL), with top-down feedback (BT), with both lateral and top-down recurrence (BLT), and ramping self-connections (BR); numbers in parentheses indicate convolutional kernel size, and ``-w'' denotes parameter-matched wider variants with increasing number of feature maps. In the significance annotations above the data, filled gray circles identify models that significantly outperformed the models marked by connected open circles (paired two-sided $t$ tests on Fisher z-transformed joint correlations, Holm-corrected $p_{\mathrm{corrected}}<0.05$).
}
\label{fig:dnn}
\end{figure}

We next asked which combination of feedforward, lateral recurrent, and top-down feedback computational mechanisms best accounts for the dynamic representational geometry of occluded-object responses in the ventral visual pathway. To enable systematic model comparisons, we trained a family of recurrent convolutional networks on a custom-generated synthetic occlusion dataset, in which pairs of segmented objects were composited on uniformly colored backgrounds with various degrees of occlusion (\figurename~\ref{fig:dnn}a; \textit{Methods}~\ref{method:recurrent_cnn_training}). All models had bottom-up connections, optionally combined with lateral recurrence (BL), top-down feedback (BT), or both (BLT; \citep{spoerer_recurrent_2017}). In the bottom-up-only model (BR for bottom-up ramping), each unit had a self-connection to allow a minimal form of representational dynamics in which units ramp up to their final activations (BR; \citep{kietzmann_recurrence_2019}). We evaluated recognition performance for both the front and the back object across model time steps on the held-out synthetic test set and the 56 experimental occlusion stimuli presented to the macaques, measuring whether both object categories appeared among the model’s top two or top five recognized categories (Supplementary Fig.~\ref{fig:supp_dnn_recognition}).

For each monkey, we fitted each model’s layer-wise RDM movies (sequences of RDMs over time) jointly to the neural RDM movies in V4 and TEO using leave-one-session-out cross-validation (\textit{Methods}~\ref{method:model_neural_rsa}). Neural RDMs were computed using the crossnobis distance estimator \citep{walther_reliability_2016}; model RDMs were computed using squared Euclidean distances (equivalent to the crossnobis estimator under isotropic neural noise). On the training sessions, we jointly selected the model layer assigned to each area, the V4 response onset, and a shared timestep duration in ms that related time in the model to measured neural response time. V4 was assigned to an earlier layer than TEO, with one timestep of delay per layer transition between them (\figurename~\ref{fig:dnn}b). For each held-out session, we used these fitted parameters to predict the neural RDM movies. We then computed the Pearson correlation between model-predicted and measured neural dissimilarities concatenated across time within each area and averaged the correlation coefficients across areas (V4, TEO) to obtain a single score per session.

Models with within-layer lateral recurrence provided the best account of the joint V4--TEO representational dynamics (\figurename~\ref{fig:dnn}c). With matched channel widths and $5\times5$ kernels, BL(5) significantly outperformed the ramping feedforward BR(5) and top-down-only BT(5) models (both $p_{\mathrm{Holm}}<10^{-9}$; paired $t$-tests on Fisher-$z$-transformed correlations; all comparisons in Supplementary Table~\ref{tab:supp_rsa_comparisons}). Because BLT had the most parameters, we tested whether this advantage reflected model capacity, using wider (``-w'') and larger-kernel (kernel size in parentheses) variants of BL, BT, and BR with parameter counts approximately matched to that of BLT. All BL variants outperformed all BT and BR variants (all $p_{\mathrm{Holm}}<10^{-7}$), and neither larger BL variant improved on BL(5). Adding top-down feedback to lateral recurrence also did not improve the fit: BLT(5) did not differ from BL(5) ($p_{\mathrm{Holm}}=1.00$), although it outperformed BL-w(5) ($p_{\mathrm{Holm}}=.003$). Because stimuli that evoke identical population responses have an expected crossnobis distance of zero \citep{walther_reliability_2016, schutt_statistical_2023}, we repeated the analysis using cosine similarity instead of Pearson correlation as the RDM comparator (Supplementary Fig.~\ref{fig:supp_dnn_cosine}). Cosine similarity rewards models for accurately predicting dissimilarity ratios. In particular, it rewards correctly predicting a dissimilarity of 0 when neural responses do not distinguish two stimuli at all. The results were consistent: every BL model again outperformed every BT and BR model (all $p_{\mathrm{Holm}}<10^{-5}$), and BLT(5) did not differ from BL(5) ($p_{\mathrm{Holm}}=.93$). Thus, within this model family, local lateral recurrence provided the best account of the V4--TEO representational dynamics elicited by visual occlusion, and this advantage reflects the specific computational role of lateral recurrence in shaping the neural dynamics rather than an increase in model capacity.

\section{Discussion}

Our results show how pairs of natural objects, with one partially occluding the other, are represented across stages of processing in the ventral visual pathway. We observed a stronger and more temporally stable representation of the front object, consistent with the asymmetric visual evidence available for the two objects: the front object is fully visible, and its contours are unbroken, extending over the occluded object, whereas the back object is only partially visible and often fragmented by the occluder. This asymmetry is consistent with figure--ground and border-ownership computations, in which contours at the overlap boundary are assigned to the front object \citep{nakayama_stereoscopic_1989, lamme_neurophysiology_1995, zhou_coding_2000, qiu_figure_2005}. However, the foreground advantage extended beyond differences in visible evidence. Our results revealed that adding the front object reduced back-object detectability below that of visually matched fragments, consistent with competitive or normalizing interactions among objects within a receptive field \citep{desimone_neural_1995, reynolds_competitive_1999, zoccolan_multiple_2005, reddy_attention_2009, macevoy_decoding_2009, macevoy_constructing_2011, mocz_multiple_2023}, as well as mutual inhibition between neuronal populations representing nearby stimuli \citep{kienitz_theta_2018}. The temporal profile of decoding further suggests that this asymmetry affects representations differently across the hierarchy. In V4, front- and back-object information became decodable at similar latencies, suggesting that the population is sensitive to image features from both objects within the same temporal window. This is consistent with a code dominated by local contour, curvature, and complex boundary-conformation features rather than occlusion-invariant object features \citep{pasupathy_responses_1999, pasupathy_shape_2001, bushnell_partial_2011, nandy_fine_2013, kosai_role_2014, yue_curvature-processing_2014, ponce_end-stopping_2017, hu_curvature_2020}. In TEO, by contrast, the back object lags the front object in decodability, suggesting that additional processing \citep{kovacs_selectivity_1995, nielsen_dissociation_2006} is required to establish a reliable representation of the occluded object in regions with larger receptive fields and more object-selective tuning \citep{tanaka_coding_1991, tanaka_inferotemporal_1996, brincat_underlying_2004, brincat_dynamic_2006, hung_fast_2005, dicarlo_how_2012}. This temporal ordering is consistent with accounts in which partially visible objects require processing beyond the initial feedforward sweep, possibly through recurrent dynamics \citep{wyatte_early_2014, tang_spatiotemporal_2014, tang_recurrent_2018, kar_evidence_2019, graumann_spatiotemporal_2022, bognar_effects_2025, li_recurrent_2026}. 

The regions differed not only in when object information emerged but also in how it evolved over time. Temporal generalization was broader in TEO2 than in V4, indicating that object information was carried by a more temporally stable population code, rather than simply remaining decodable for a longer duration (which does not require a stable code). This effect is consistent with the literature on hierarchical temporal processing, including reports of longer temporal integration windows in higher-order cortical areas \citep{amit_paradigmatic_1997, hasson_hierarchy_2008, chaudhuri_large-scale_2015, rudelt_signatures_2024} and increasing temporal stability of visual representations along visual hierarchies \citep{piasini_temporal_2021}. 

A temporally stable code of object identity could reflect the visible parts of an occluded object or the object as a whole. Human perception reconciles these two elements: a partly hidden object is perceived as a whole, yet observers can still tell which of its parts are visible and which are hidden \citep{kanizsa_amodal_1982, gerbino_amodal_2020}. A human fMRI adaptation study suggested that the distinction between the visible and invisible parts is discarded at later stages of the hierarchy: IT cortex appeared to represent the completed shape, with the local contours of the visible part no longer preserved \citep{weigelt_separate_2007}. Our results in monkeys suggest that TEO2 does not discard information about what is visible altogether but deemphasizes this information in favor of a representation of the object as a whole. In V4 and TEO1, back objects were better decoded by fragment-trained than isolated-object-trained decoders, suggesting a representation of the visible fragments. In TEO2, back objects were better decoded by isolated-object-trained than fragment-trained decoders, suggesting a more holistic representation of back objects. Yet both types of decoder generalized and had above-chance decoding accuracy for a sustained amount of time in all three regions. Thus, the representation of the visible fragments persisted alongside the stronger whole-object representation in TEO2. The coexistence of these representations echoes theoretical and psychophysical findings suggesting competition between local and global completions \citep{van_lier_integrating_1994,van_lier_competing_1995} and separable processes underlying local contour and global shape representations \citep{carrigan_differentiating_2016, baker_independent_2023}.

The progressive transformation towards whole-object coding was also evident in the representational geometry. In V4, the geometry primarily reflected visible image content. In TEO1, fragments were closer to the isolated object than to the occlusion stimulus, and isolated-object detectors generalized to fragments more strongly than in V4 at late latencies. This is consistent with human fMRI evidence of stronger responses to class-informative than noninformative fragments in LOC, but not V1 \citep{lerner_class_2008}. In TEO2, both fragments and occlusion stimuli were closer to the isolated back-object than to each other, suggesting a representation of object identity beyond the particular image features through which the object was visible. In addition, occlusion stimuli containing the same two objects in opposite depth orders, which differ substantially in visible image content, were embedded close together in the TEO2 representation. Model-based RSA supported this interpretation, quantifying the unique contributions of differences in visible image content (retinotopic component) and the set of objects present (object-presence component). Compared with V4, the representational geometry in TEO2 was shaped more by which objects were present and less by differences in their visible appearance. TEO1 also showed a reduced retinotopic contribution relative to V4, but its object-presence contribution increased only transiently. The greater contribution of the object-presence model in TEO2 is consistent with a representation that distinguishes occlusion from deletion. This transformation toward whole-object coding may involve an intermediate representation of geometrically plausible contour connections, which are subsequently evaluated against scene constraints to establish coherent object representations \citep{kellman_visual_2023}.

This increasing abstraction of the occluded object representation raises a further question: how can a representation preserve object identity under occlusion while still encoding the objects' depth order? In TEO2, stimuli containing the same two objects in opposite depth orders occupied nearby positions in representational space, despite substantial differences in visible image content. Note that the two depth orders still elicited significantly distinct activity patterns (crossnobis dissimilarity was small but greater than 0). The code, thus, carried information about both which objects were present and their positions in depth. The encoding models provide insight into the organization of this code. Among ten encoding models, the model that best predicted the full response tensor in all three regions represented occlusion stimuli compositionally as a combination of the objects in their positional roles. In this model, object identity and front--back position jointly specified each component's population pattern, whereas position alone specified its temporal profile (shared by all objects in the same position). Thus, the increasingly whole-object-like representations emerged across regions while the compositional organization of object identity and depth order remained broadly similar. This parsimonious description of temporal profiles does not exclude object-dependent dynamics: allowing temporal profiles to additionally depend on object identity significantly improved prediction in V4 and TEO2. This is consistent with findings that object recognition times vary across images \citep{kar_evidence_2019} and that neural population dynamics carry object-category information \citep{anthes_illusory_2026}. Our results extend accounts of multiple-object coding as normalized combinations of individual-object responses, developed for spatially separated, fully visible objects \citep{zoccolan_multiple_2005, reddy_attention_2009, macevoy_decoding_2009, jeong_task-context-dependent_2017, bao_representation_2018}, to objects that overlap and contribute unequally to the image. The joint coding of identity and position is also reminiscent of object-file accounts of visual cognition, in which object identity is bound to an index that individuates objects within a scene \citep{kahneman_reviewing_1992, pylyshyn_visual_2001, xu_selecting_2009}. The present data do not test the maintenance or updating of object files, but they describe a population code that preserves the identities of multiple objects while incorporating each object's role in the depth-ordered scene.

What computations transform the fragment-aligned representation in V4 into the object-level, depth-ordered code in TEO2? Among the recurrent convolutional networks tested, those with lateral recurrence best accounted for the joint V4--TEO representational trajectories, outperforming feedforward models with ramping dynamics and models with top-down feedback alone. This is consistent with evidence that recurrence improves recognition of occluded objects and captures time-resolved ventral-stream dynamics \citep{spoerer_recurrent_2017, tang_recurrent_2018, kietzmann_recurrence_2019, kar_evidence_2019}, and that local recurrent interactions are particularly important under occlusion \citep{rajaei_beyond_2019, ahadzadeh_local_2026}. These local recurrent connections could support the integration of boundary fragments into more complete shape representations \citep{pasupathy_population_2002, lerner_object-completion_2002} and competition among alternative object interpretations. The persistence of noise correlations in V4 following extensive V1 lesions further suggests a contribution of local or feedback inputs to V4 population dynamics \citep{shapcott_correlated_2016}. Our modeling result does not rule out a role for top-down feedback. Feedback connections in our models were not trained to convey predictions \citep{rao_predictive_1999, friston_theory_2005}. Instead, all connections were trained jointly to detect the present objects. Prefrontal feedback shapes V4 responses to occluded shapes during active tasks \citep{fyall_dynamic_2017}. In our experiments, however, the monkeys viewed the stimuli passively while fixating. Feedback may contribute more when completion is behaviorally relevant or guided by object knowledge, familiarity, contextual expectations, and priming \citep{thielen_amodal_2024, hazenberg_disentangling_2016, vrins_bricks_2009, yun_temporal_2018, hazenberg_differential_2014, plomp_asymmetric_2006, zemel_experience-dependent_2002, rauschenberger_amodal_2004, aldegheri_dynamic_2026}.

Several limitations of this study should be considered when interpreting the results. First, because the monkeys viewed the stimuli passively, the neural representations could not be related to behavioral reports of recognition or perceptual completion. Second, TEO1 and TEO2 were recorded in different monkeys and sampled different parts of posterior IT cortex, so differences between them may reflect hierarchical position, individual animals, or both. Note, however, that the progression from V4 to each TEO region, on which our main conclusions rest, was assessed within each monkey and is not subject to this confound.

In 1982, Kanizsa and Gerbino asked whether amodal completion is a matter of seeing or of thinking \citep{kanizsa_amodal_1982}. Our results locate amodal completion in high-level visual cortex. Through successive cortical representations and recurrent computation, a code tied to the visible image is transformed into a code for the scene, including which objects are present, how they are ordered in depth, and which of their parts are visible. Like the amodally completed percepts characterized by classical human psychophysical studies, the amodal code in primate visual cortex simultaneously captures the visible portion and the occluded object as a whole. 

\section{Methods}

\subsection{Animals}
\label{method:animals}
Neuronal data were recorded from two male macaque monkeys (\textit{Macaca mulatta}) using chronically implanted multi-electrode arrays (Utah Arrays, Blackrock Microsystems). At the time of recording, monkeys were 8 and 9 years old and weighed between 11 and 13 kg. Both monkeys were socially housed in enriched environments with a 12-hour light/dark cycle and had \textit{ad libitum} water access. All animal care, surgery, anesthesia, and experimental procedures were carried out in accordance with the guidelines of the UK Animals (Scientific Procedures) Act of 1986, licensed by the UK Home Office, and were approved by Oxford’s Committee on Animal Care and Ethical Review.

\subsection{Experimental setup}
\label{method:experimental_setup}
The behavioral task was controlled by Monkeylogic \citep{hwang_nimh_2019}. Animals were head-fixed within a primate chair (Rogue Research), with stimuli presented on a 17-inch LED screen (resolution 1280 by 1024 pixels) placed 25 cm in front of the monkey’s chair. Eye position was sampled at 120 Hz using an infrared eye tracking system (Applied Science Laboratories). The animals underwent behavioral shaping in which they were trained to fixate on both cues and stimuli for smoothie reward delivered after every trial.

In the present experiment, animals performed a passive fixation task. Each trial began with a centrally presented red square fixation cue (radius 0.5$^\circ$), which animals were required to fixate within a 3.5$^\circ$ radius window for a randomized duration of 200--550 ms. We then presented a single image for 250 ms, drawn pseudorandomly from our full set of 120 stimuli (200 $\times$ 200 pixels, subtending 12$^\circ$ of visual angle; \figurename~\ref{fig:exp_desc}a). Animals were required to maintain fixation within a 6$^\circ$ radius window throughout stimulus presentation. Following a post-stimulus delay of 275--575 ms, animals received a smoothie reward, after which the inter-trial interval was randomized between 300 and 450 ms (\figurename~\ref{fig:exp_desc}b). Each stimulus was presented three times per session, with a very small fraction of stimuli receiving two or four presentations. Trials in which the animal broke fixation were excluded, leaving three valid trials per stimulus in most cases, with counts ranging from two to six.

\subsection{Neuronal recordings}
\label{method:recordings}
Each animal was implanted with two Utah arrays targeting foveal V4 and posterior IT (TEO). The V4 array comprised 45 channels in a staggered $5 \times 9$ configuration, formed by removing every other electrode from a $10 \times 9$ grid (interelectrode spacing 800 $\mu$m; 3.2 mm $\times$ 3.6 mm). The IT array comprised 64 channels arranged in an $8 \times 8$ configuration (interelectrode spacing 400 $\mu$m; 2.8 mm $\times$ 2.8 mm). Both arrays in each animal were connected to a 128-channel pedestal.

V4 arrays were implanted approximately 5 mm dorsal to the tip of the inferior occipital sulcus \citep{gattass_visuotopic_1988, schmid_motion-sensitive_2013}, with a large degree of overlap between the V4 arrays in each animal. For the inferotemporal arrays, due to differences in the local vasculature, the array locations did not overlap between animals. Array locations were assessed post-mortem via T1-weighted high-resolution structural MRI at 3T (0.3 mm isotropic voxels; TR = 1970 ms, TE = 5.1 ms; 15 averages). The MR images were registered to the NMT template using a seven-degree-of-freedom linear transformation, without nonlinear sulcal warping. Both inferotemporal arrays were located over the posterior middle temporal sulcus (PMTS; \citep{saleem_connections_2000}), with their anterior edges approximately 5 mm (M1) and 3 mm (M2) posterior to the anterior tip of the PMTS (Supplementary Fig. ~\ref{fig:mri_slices}).

Both arrays were located near the classical TEO--TE boundary \citep{boussaoud_visual_1991}. Although recent evidence suggests that TEO contains multiple retinotopically distinct subregions \citep{kolster_retinotopic_2014}, we do not assume that our two recording populations correspond to distinct anatomically defined cortical areas. We refer to the populations sampled within or near TEO in M1 and M2 as TEO1 and TEO2, respectively, and analyze them separately. V4 recordings were pooled across monkeys for region-level analyses, but all V4--TEO statistical comparisons were performed within monkey using simultaneously recorded sessions.

Neural signals were acquired using a 128-channel Cerebus System (Blackrock Microsystems), amplified, and bandpass filtered (300 Hz to 10 kHz). Spikes were sorted offline using Wave\_clus \citep{chaure_novel_2018}.

\subsection{Preprocessing of sorted spikes}
\label{method:preprocessing}
Sorted spike times were preprocessed separately for each recording session and cortical region. For each trial, spike times from each sorted unit were aligned to stimulus onset using behavioral event timestamps. Trials were excluded if (1) the animal broke fixation before or during stimulus presentation, (2) no stimulus onset was recorded, (3) the trial ended before stimulus onset, or (4) the stimulus or fixation epoch ended less than 250 ms after stimulus onset. All subsequent analyses were performed on the remaining valid trials.

For each valid trial, spike times were retained from 200 ms before stimulus onset until the onset of the reward signal. Spike trains were converted to continuous estimates of instantaneous firing rates by convolving each unit's spike train with a Gaussian kernel ($\sigma=25$ ms). The resulting firing-rate estimates were sampled at 1-ms resolution from $-200$ to 450 ms relative to stimulus onset. The analysis window was chosen to end conservatively, so that spikes occurring after 450 ms but before the trial’s reward-signal event could contribute to the estimates near the end of the analysis window. The resulting trial $\times$ neuron $\times$ time response matrices were used for subsequent population analyses.

\subsection{Same-time and cross-temporal decoding}
\label{method:cross_temporal_decoding}

To assess both the latency-specific decodability of object information and how that information generalized across time, we performed pairwise same-time and cross-temporal decoding separately for front- and back-object identity. Analyses were performed within each recording session and region using responses to object--object occlusion stimuli. For front-object decoding, we used all stimulus pairs that differed in the identity of the front object while sharing the same back object. For back-object decoding, we used all pairs that differed in the identity of the back object while sharing the same front object (\figurename~\ref{fig:exp_desc}d). Same-time decoding was performed at 1-ms resolution and cross-temporal decoding at 10-ms resolution, both from $-200$ to 450 ms relative to stimulus onset.

For each stimulus pair, the classifier was trained and tested on different trial folds of the same stimulus pair within a single recording session, region, and animal. Within each session, trials were randomly assigned to $K$ stimulus-stratified folds, where $K$ was the minimum number of repetitions across stimuli. Each fold thus held out approximately one trial per stimulus.

At each training latency $t_{\mathrm{train}}$, we fit a Fisher linear discriminant to the population response vectors of the training trials. The discriminant direction was computed as
\begin{equation*}
\mathbf{w}(t_{\mathrm{train}})
=
\mathbf{\Sigma}^{-1}(t_{\mathrm{train}})
\left[
\boldsymbol{\mu}_1(t_{\mathrm{train}})
-
\boldsymbol{\mu}_0(t_{\mathrm{train}})
\right].
\end{equation*}
where $\boldsymbol{\mu}_0$ and $\boldsymbol{\mu}_1$ are the per-stimulus mean response vectors over the training trials and $\mathbf{\Sigma}^{-1}$ is the inverse within-class covariance matrix. 
At each training latency, a single shared covariance matrix was estimated from the trial residuals (each trial's response minus its per-stimulus mean), pooled across the training trials of all 56 occlusion stimuli in the session, using Ledoit--Wolf shrinkage \citep{ledoit_well-conditioned_2004}. The discriminant was then applied to held-out trials at every test latency $t_{\mathrm{test}}$:

\begin{equation*}
s(t_{\mathrm{train}}, t_{\mathrm{test}}) =
\mathbf{w}(t_{\mathrm{train}})^\top \mathbf{x}(t_{\mathrm{test}}) + b(t_{\mathrm{train}}),
\end{equation*}
where \begin{equation*}
b(t_{\mathrm{train}}) =
-\frac{1}{2}
\left[
\boldsymbol{\mu}_1(t_{\mathrm{train}})^T \mathbf{\Sigma}^{-1}(t_{\mathrm{train}})
\boldsymbol{\mu}_1(t_{\mathrm{train}})-
\boldsymbol{\mu}_0(t_{\mathrm{train}})^T \mathbf{\Sigma}^{-1}(t_{\mathrm{train}})
\boldsymbol{\mu}_0(t_{\mathrm{train}})
\right]
\end{equation*}
sets the decision boundary halfway between the two class means in the covariance-normalized space. A trial is assigned to class $1$ if $s(t_{\mathrm{train}}, t_{\mathrm{test}})>0$ and to class 0 otherwise.

Classification accuracy was computed for each train--test latency pair as the proportion of correctly classified held-out trials, pooled across all cross-validation folds, yielding a generalization-across-time (GAT) matrix  \citep{meyers_dynamic_2008, carlson_representational_2013, king_characterizing_2014} for each stimulus pair. When training and test latencies were identical ($t_{\mathrm{train}}=t_{\mathrm{test}}$), this procedure yielded the same-time decoding accuracy (\figurename~\ref{fig:temporal_generalization}, row~1). Off-diagonal values ($t_{\mathrm{train}}\neq t_{\mathrm{test}}$) quantified generalization of the learned discriminant across time. GAT matrices were averaged across stimulus pairs and then across sessions.

Neuron counts were matched between simultaneously recorded regions before decoding, so that decoding accuracy, which depends strongly on population size, would be comparable across areas. Subsampling was applied throughout \figurename~\ref{fig:temporal_generalization} for both single-region matrices and between-region difference matrices. Within each session, if one region contained more sorted neurons than the other, we repeatedly subsampled the larger population without replacement 100 times to match the neuron count of the smaller region, repeated decoding for each subsample, and averaged the resulting accuracy matrices across subsamples before session-level averaging. Paired V4--TEO difference matrices were then computed within each monkey by subtracting the TEO matrix from the simultaneously recorded V4 matrix.

Statistical significance was assessed throughout using nonparametric cluster-based permutation tests to correct for multiple comparisons across latencies \citep{maris_nonparametric_2007}. Tests were restricted to post-stimulus latencies (0--450 ms). Unless otherwise noted, we used one-sample tests (MNE-Python \texttt{permutation\_cluster\_1samp\_test} \citep{gramfort_meg_2013}), computing a $t$ statistic at each latency (or train--test latency pair) with recording sessions as independent observations. The cluster-forming threshold was set to the critical $t$ value corresponding to an uncorrected significance level of $\alpha=0.05$, one-sided for tests against a fixed reference and two-sided for tests of paired differences against zero. Samples with $t$ statistics exceeding the cluster-forming threshold were grouped into contiguous clusters of the same sign. For one-dimensional time courses (\figurename~\ref{fig:temporal_generalization}, first row), temporally adjacent samples were considered neighbors; for two-dimensional train--test matrices (second and third rows), samples sharing an edge along either the training- or test-time dimension were considered neighbors. For each cluster, the $t$ statistics were summed to obtain the cluster statistic, which was compared with a null distribution of the maximum cluster statistic generated from 1000 sign-flip permutations of the session-level data. Clusters with $p < 0.05$ were considered significant.

For single-region decoding maps and same-time decoding traces, decoding accuracy was tested against chance accuracy using one-sided tests. For V4--TEO difference maps and traces, paired differences were tested against zero (two-sided). Front--back differences in same-time accuracy were tested by subtracting back-object from front-object accuracy within session and applying two-sided tests to the resulting difference time courses. For the plotted GAT contours in \figurename~\ref{fig:temporal_generalization}, the cluster-forming threshold was computed with 11 degrees of freedom for all regions, corresponding to the 12-session TEO datasets; because V4 data were pooled across both monkeys and therefore comprised more sessions, applying the TEO degrees of freedom imposed a consistent, conservative threshold across all regions.

We also repeated the above analysis using an SVM classifier, which yielded qualitatively similar results (Supplementary Fig.~\ref{fig:ctd_svm}).

\subsection{A semi-parametric model for quantifying temporal generalization in GAT matrices}
\label{method:ctg_model}

\subsubsection{Model formulation}
\label{method:ctg_model_formulation}
To quantify the temporal extent of cross-temporal generalization, we developed a semi-parametric model of the empirical GAT matrices. For each chance-subtracted GAT matrix $Y \in \mathbb{R}^{T \times T}$, let $Y_{ij}$ denote decoding performance above chance for a classifier trained at time $t_i$ and tested at time $t_j$. The model factorizes the GAT matrix $Y$ into a freely estimated temporal envelope and a stationary temporal-similarity kernel:
\begin{equation*}
\hat{Y}_{ij} = a_i a_j K_{\sigma}(t_i, t_j),
\end{equation*}
where $a_i \geq 0$ describes the strength of decodable information at time $t_i$, and $K_{\sigma}$ describes how this information generalizes across train and test times. We used a Gaussian temporal-similarity kernel,
\begin{equation*}
K_{\sigma}(t_i,t_j) =\exp\left[-\frac{(t_i-t_j)^2}{2\sigma^2}\right],
\end{equation*}
where $\sigma > 0$ is the kernel width (expressed in milliseconds). Larger values of $\sigma$ indicate broader temporal generalization, whereas smaller values indicate that decoding performance decreases more rapidly as train and test times diverge. 

The model provides a parsimonious characterization of the broad temporal-generalization structure rather than explicitly modeling separate temporally persistent and time-specific components. Although the single Gaussian kernel does not fully capture the enhanced near-diagonal decoding accuracy sometimes observed in the empirical GAT matrices (Supplementary Fig.~\ref{fig:ctg_model_fits}a), the model accounts for a large proportion of the variance in these matrices (Section~\ref{method:ctg_model_fit_quality}). The fitted $\sigma$ thus provides a summary measure of the temporal extent of generalization, while the envelope $\mathbf{a}$ captures the time-varying strength of decodable information.

\subsubsection{Preprocessing and fitting}
\label{method:ctg_model_fitting}
For each recording session, region, and decoding condition (front or back), we fitted the mean GAT matrix (\figurename~\ref{fig:temporal_generalization}) averaged across 168 independently decoded pairs of occlusion stimuli (each pair differed in the identity of either the front or back object, while the other object's identity was held fixed). Before fitting, GAT matrices were symmetrized as $Y \leftarrow \frac{1}{2}(Y + Y^\top)$, because the Gaussian kernel is defined as a function of the absolute train--test temporal separation and therefore the model predicts a symmetric GAT matrix. We then subtracted the chance-level decoding performance, so that the model was fit to above-chance decoding. For the linear discriminant decoding analyses, chance performance was 0.5.

Model parameters were estimated by nonlinear least squares using the trust-region reflective algorithm \citep{branch_subspace_1999}. The fitted parameters were the nonnegative temporal envelope values $\{a_i\}_{i=1}^{T}$ and the Gaussian kernel width $\sigma$. The objective minimized the squared residual error between the empirical and predicted chance-subtracted GAT matrices, together with a smoothness penalty on the temporal envelope:
\begin{equation*} 
\mathcal{L}=
\sum_{i,j} \big(Y_{ij} - a_i a_j K_{\sigma}(t_i, t_j)\big)^2 +
\lambda \sum_{i=2}^{T-1} \left(a_{i-1} - 2a_i + a_{i+1}\right)^2
\end{equation*}
The second term penalizes curvature in the temporal envelope, encouraging smooth temporal variation without imposing a fixed parametric shape. We set the envelope smoothness penalty coefficient to $\lambda=10$ for all fits. Envelope values were constrained to be nonnegative, and the kernel width was constrained to be at least half a time bin. Fits were initialized with the square root of the positive part of the empirical diagonal for the envelope, and with an initial Gaussian kernel width equal to five time bins. Optimization used a linear least-squares loss and a maximum of 10,000 function evaluations. For each GAT matrix, we performed 36 fits with different initializations: the canonical initialization and 35 randomly perturbed initializations (seed 0). All 36 optimization starts converged for each of the 96 fitted GAT matrices, with all solutions achieving objective values within 1\% of the minimum. The fitted kernel widths were highly consistent across initializations, with a median within-matrix range of 0.00108 ms (IQR: 0.000465--0.00257 ms; maximum: 0.0244 ms), indicating high numerical stability of the parameter estimates. We retained the fit with the lowest value of the full penalized objective. The selected fits and their residuals were subsequently used to assess how well the model reconstructed the empirical GAT structure. 

\subsubsection{Model fit assessment}
\label{method:ctg_model_fit_quality}

We assessed how well the model reconstructed the empirical GAT matrices using the coefficient of determination ($R^2$) and root-mean-square error (RMSE). For each fitted matrix, $R^2$ was calculated as
\begin{equation*}
R^2 = 1 -
\frac{\sum_{i,j}(Y_{ij}-\hat{Y}_{ij})^2}
{\sum_{i,j}(Y_{ij}-\bar{Y})^2},
\end{equation*}
where $\bar{Y}$ is the mean of the empirical chance-subtracted GAT matrix. RMSE was calculated as the square root of the mean squared residual across matrix entries. Both metrics were computed from the unpenalized residuals.

To assess whether fit quality was maintained during the stimulus-driven response, we additionally calculated $R^2$ over the post-stimulus submatrix, restricting both training and testing times to 0--450 ms. This assessment used the parameters fitted to the full temporal window ($-200$ to 450 ms), without refitting the model. The model captured the empirical GAT matrices well across all three regions. Over the full temporal window, mean $R^2$ values were .948, .952, and .967 for front-object decoding and .866, .893, and .911 for back-object decoding (in the order V4, TEO1, and TEO2). Across the 96 fitted matrices, 95.8\% had $R^2 \geq .80$.

We visualized the empirical and model-predicted GAT matrices, their residual differences, and the fitted temporal envelopes and Gaussian kernels (Supplementary Fig.~\ref{fig:ctg_model_fits}). For visualization, chance-level accuracy was added back to the model predictions. These assessments describe how well the fitted model reconstructs the empirical matrices, rather than its predictive accuracy on independent data.

\subsubsection{Kernel summary statistics and statistical comparisons}
\label{method:ctg_model_summary_statistics}
The primary summary statistic was the fitted Gaussian kernel width, $\sigma$, which directly parameterizes the temporal scale of cross-temporal generalization. Larger values of $\sigma$ indicate broader temporal generalization, and vice versa.

Statistical comparisons of $\sigma$ were performed using Wilcoxon signed-rank tests on paired session-level estimates. For front-object versus back-object cross-temporal decoding comparisons, kernel-width estimates were paired within the same region and recording session. For region comparisons, kernel-width estimates were paired across regions within the same monkey and recording session. Directional tests were used for planned comparisons testing whether temporal generalization was broader in higher visual areas (TEO1, TEO2) than in V4, or broader for front-object than back-object decoding. Multiple comparisons were controlled using the Holm family-wise error-rate correction across contrasts within each analysis family. Statistics are in Supplementary Table~\ref{tab:supp_session_wilcoxon}. 

\subsection{Cross-decoding of back-object identity from isolated-object and object-fragment decoders}
\label{method:binary_cross_decode}

To characterize the representational format of occluded back objects, we trained binary linear decoders on either isolated-object or object-fragment responses and tested their generalization to the responses evoked by occlusion stimuli. For each unordered pair of back-object identities $(A,B)$ and each front object $C \notin \{A,B\}$, we compared two decoder types. An \textit{isolated-object decoder} was trained to discriminate responses to $A$ and $B$ presented in isolation. An \textit{object-fragment decoder} was trained to discriminate responses to the visible fragments of $A$ and $B$ as they appeared behind $C$, with the region occupied by $C$ removed. Both decoders were then tested on the corresponding two occlusion conditions, in which $A$ or $B$ appeared as the back object behind the common front object $C$.

For both decoder types, we used the same Fisher linear-discriminant classifier and decision rule described in \textit{Methods}~\ref{method:cross_temporal_decoding}. Decoding was performed independently at 10-ms intervals from $-200$ to 450 ms, with training and testing at the same latency ($t_{\mathrm{train}}=t_{\mathrm{test}}=t$). Within each session and latency, the Ledoit--Wolf-shrunk within-class covariance matrix $\mathbf{\Sigma}(t)$ was estimated from condition-centered trial residuals pooled across the isolated-object and object-fragment training stimuli and shared across object pairs and decoder types. Responses to the occlusion stimuli used for testing were not included in the class means or covariance estimate.

Unlike the same-stimulus decoding analysis in \textit{Methods} \ref{method:cross_temporal_decoding}, no trial-fold cross-validation was required because the training and test condition sets were disjoint by design: classifiers were fit exclusively to isolated-object or object-fragment responses and evaluated exclusively on responses to occlusion stimuli. Thus, above-chance accuracy reflects generalization across stimulus format rather than discrimination of repeated presentations of the same image. Because an isolated-object decoder depended only on the back-object pair $(A,B)$, the same decoder was applied to all corresponding occlusion stimuli with different front objects $C$. In contrast, each object-fragment decoder was specific to a particular $(A,B,C)$ combination.

This analysis used the full recorded populations. Within each recording session and ROI, accuracy was averaged across all $(A,B,C)$ combinations, yielding one accuracy time course per decoder type per session. Group-level time courses are reported as the mean and standard errors across sessions.

Significance was assessed with cluster-based permutation tests over time as described in \textit{Methods}~\ref{method:cross_temporal_decoding} (one-sample $t$-tests across sessions; \texttt{permutation\_cluster\_1samp\_test} in MNE-Python \citep{gramfort_meg_2013}, $p_{\mathrm{corrected}} < 0.05$ at cluster level). To test whether each decoder generalized above chance, we compared its per-session accuracy against the theoretical chance level (0.5) with one-sided tests. To compare the two decoder types, we tested the per-session difference between isolated-object and object-fragment accuracy against zero with two-sided tests.

\subsection{Generalization of isolated-object detectors to front objects, back objects, and fragments}
\label{method:one_vs_rest_cross_decode}

To compare the decodability of front objects, back objects, and matched back-object fragments using a common set of detectors, we trained eight one-vs-rest object detectors on responses to isolated objects. Let $\mathcal{O}$ denote the set of eight object identities. For each object $o \in \mathcal{O}$, we fit a binary logistic-regression classifier to discriminate population responses to object $o$ from responses to the remaining seven objects ($\ell_2$ penalty, $C=1$; inverse-frequency class weighting to compensate for the class imbalance). Each detector returned a probability score for its target object, allowing evidence for the eight objects to be evaluated separately without requiring their scores to sum to one. Detectors were trained separately within each recording session and region at 10-ms intervals from $-200$ to 450 ms. All eight detectors were then applied to every occlusion and fragment trial at the corresponding latency ($t_{\mathrm{train}}=t_{\mathrm{test}}=t$). No trial-fold cross-validation was required because the training and test stimuli belonged to disjoint stimulus conditions.

For each of the 56 ordered front--back object pairs $(A,B)$, we considered three decoding conditions: detecting the front object $A$ in the occlusion stimulus in which $A$ occluded $B$ (isolated-to-front), detecting the back object $B$ in the same occlusion stimulus (isolated-to-back), and detecting $B$ in the matched fragment stimulus (isolated-to-fragment). For each test trial and decoding condition, the trial was treated as a positive example for the detector corresponding to the target object and as a negative example for each of the six detectors corresponding to objects other than $A$ and $B$. The detector score for the other member of the object pair, hereafter referred to as the non-target object ($B$ in the isolated-to-front condition and $A$ in the isolated-to-back and isolated-to-fragment conditions), was excluded from the AUROC calculation. Excluding the detector for $A$ in the isolated-to-fragment condition, despite $A$ being absent from the image, ensured that the same six detectors were evaluated on negative examples for each object pair across all three conditions.

For each recording session, decoding condition, and latency, we calculated AUROC separately for each object $o$ using its detector scores and corresponding class labels across test trials. The isolated-to-front and isolated-to-back conditions used the same 56 occlusion stimuli, whereas the isolated-to-fragment condition used the 56 matched fragment stimuli. Under the labeling scheme described above, each detector was evaluated on seven positive and 42 negative stimulus conditions, with the remaining seven excluded, maintaining a 1:6 positive-to-negative stimulus ratio across all three decoding conditions. AUROC was then averaged across the eight objects (and neuron subsamples, where applicable) to obtain one time course per recording session, region, and decoding condition. Group-level results were summarized as the mean and standard error across recording sessions. With both the visible portion of the target object and the negative examples matched, the comparison between isolated-to-back and isolated-to-fragment conditions assessed the effect of the front object's presence on back-object decodability. The complete procedure is summarized in Algorithm~\ref{alg:one_vs_rest_auroc}.

\begin{algorithm}[h]
\caption{Isolated-object detector generalization. Steps are carried out
independently within each recording session, ROI, and latency $t$.
$f_o(\cdot)$ denotes the probability returned by the detector for object $o$;
$\mathcal{C} = \{\text{front}, \text{back}, \text{fragment}\}$ indexes the three
generalization conditions.}
\label{alg:one_vs_rest_auroc}
\begin{algorithmic}[1]
\State Fit detectors $\{f_o\}_{o \in \mathcal{O}}$ on isolated-object trials,
  where $f_o$ separates object $o$ from the other seven objects
\State Initialise empty pools of detector scores for positive examples
  ($P^{+}_{c,o}$) and negative examples ($P^{-}_{c,o}$) for each
  condition $c \in \mathcal{C}$ and object $o \in \mathcal{O}$
\ForAll{front--back pairs $(A,B)$ with $A \neq B$}
  \State $X_{\mathrm{occ}} \gets$ trials of the occlusion stimulus in which
    front object $A$ partially occludes back object $B$
  \State $X_{\mathrm{frag}} \gets$ trials of the matched fragment stimulus,
    showing the visible portion of $B$ behind $A$
  \ForAll{objects $o \in \mathcal{O}$}
    \If{$o = A$}
      \State add $f_o(X_{\mathrm{occ}})$ to $P^{+}_{\mathrm{front},o}$
      \Comment{target of the front condition; discarded in the other two}
    \ElsIf{$o = B$}
      \State add $f_o(X_{\mathrm{occ}})$ to $P^{+}_{\mathrm{back},o}$ and
        $f_o(X_{\mathrm{frag}})$ to $P^{+}_{\mathrm{fragment},o}$
      \Comment{discarded in the front condition}
    \Else
      \State add $f_o(X_{\mathrm{occ}})$ to $P^{-}_{\mathrm{front},o}$ and
        $P^{-}_{\mathrm{back},o}$, and $f_o(X_{\mathrm{frag}})$ to
        $P^{-}_{\mathrm{fragment},o}$
      \Comment{one of the six competing objects}
    \EndIf
  \EndFor
\EndFor
\ForAll{$c \in \mathcal{C}$, $o \in \mathcal{O}$}
  \State $\mathrm{AUROC}_{c,o} \gets$ area under the ROC curve
  computed using $P^{+}_{c,o}$ as scores for positive examples
  and $P^{-}_{c,o}$ as scores for negative examples
\EndFor
\State \Return $\overline{\mathrm{AUROC}}_{c} = \tfrac{1}{8}
  \sum_{o \in \mathcal{O}} \mathrm{AUROC}_{c,o}$ for each $c \in \mathcal{C}$
\end{algorithmic}
\end{algorithm}

\paragraph{Statistical testing.} We used the cluster-based permutation procedure described in Section~\ref{method:cross_temporal_decoding} \citep{gramfort_meg_2013}, with cluster-forming and cluster-level thresholds at $p < 0.05$ and $\mathrm{df} = n_\mathrm{sessions} - 1$. AUROC time courses were tested against chance (0.5, one-sided). Pairwise differences between conditions (isolated-to-front vs. isolated-to-back, isolated-to-front vs. isolated-to-fragment, isolated-to-back vs. isolated-to-fragment) were computed as session-wise AUROC differences and tested against zero (two-sided); significant cluster windows are reported in Supplementary Table~\ref{tab:supp_cluster_stats}. For the cross-regional analysis of isolated-to-fragment AUROC, we used neuron-count-matched populations and performed the comparison separately within each monkey (Supplementary Fig.~\ref{fig:fig3b_supplement}; Supplementary Table~\ref{tab:supp_cluster_stats}). After averaging across object detectors and subsamples within each recording session, we computed the paired TEO-minus-V4 AUROC difference at each latency for the simultaneously recorded sessions (TEO1--V4 in M1 and TEO2--V4 in M2) and tested these session-wise differences against zero using the same two-sided cluster-based procedure; statistics are reported in \textit{Results}~\ref{sec:one-vs-rest_cross_decode}.

\subsection{Representational geometry and multidimensional scaling}
\label{method:mds}
To characterize the representational geometry of isolated-object, occlusion, and object-fragment stimuli, we computed time-resolved representational dissimilarity matrices (RDMs) separately for each recording session and region using the cross-validated Mahalanobis (crossnobis) distance \citep{walther_reliability_2016, diedrichsen_comparing_2021}. The crossnobis distance is an unbiased estimator of the squared Mahalanobis distance between population-response patterns: when two conditions elicit patterns drawn from the same distribution, its expected value is zero, and individual estimates can therefore be negative. Distances were cross-validated across folds of stimulus repetitions: within each fold, the difference between training-fold condition means was projected onto the difference between held-out-fold means, using the inverse of a noise covariance estimated from training-trial residuals only and regularized with Ledoit--Wolf shrinkage \citep{ledoit_well-conditioned_2004}. Distances were averaged across folds. Following rsatoolbox \citep{bosch_python_2025}, crossnobis distances were normalized by the number of neurons. This is equivalent to prewhitening the response patterns, such that their noise components are approximately independent and of equal variance across neurons: neurons with greater noise variance are down-weighted, and noise covariance between neurons is taken into account \citep{walther_reliability_2016}.

For each ordered pair of distinct object identities $(A,B)$, we extracted the distances among six conditions: isolated object $A$; isolated object $B$; $A$ occluding $B$ ($AB$); $B$ occluding $A$ ($BA$); and two object-fragment controls, in which only the visible portion of the back object in $AB$ or $BA$ was presented (\textit{deleted\_AB} and \textit{deleted\_BA}, respectively). This yielded a $6\times6$ RDM for each of the 56 ordered object pairs. Because averaging includes both orderings of every object pair, distances that differ only by exchanging $A$ and $B$ (e.g., $d(A,AB)$ and $d(B,BA)$) are identical, leaving nine distinct values among the 15 pairwise distances. Within each session, these RDMs were averaged across ordered object pairs. For visualization, session RDMs were further averaged across sessions within each region.

For MDS visualization, the untransformed crossnobis estimates were first averaged across ordered object pairs and recording sessions, and each averaged estimate $d$ was then transformed using the signed square root, $d'=\operatorname{sign}(d)\sqrt{|d|}$. The transformation expresses dissimilarities in units of distance rather than squared distance while retaining the sign of negative estimates. This is necessary because metric MDS in scikit-learn treats precomputed dissimilarities as distances rather than squared distances. For each region, we selected the latency at which the mean untransformed crossnobis distance across the six conditions was maximal. At this latency, we embedded the averaged signed-square-root-transformed RDM in two dimensions using metric multidimensional scaling (MDS), with the dissimilarity matrix supplied directly to the algorithm (20 random initializations; the lowest-stress solution was retained). Because metric MDS requires nonnegative dissimilarities, negative transformed values (i.e., averaged crossnobis estimates below zero) were set to zero in the MDS input only; RDM heatmaps show the signed values. MDS was used only for visualization; all statistical comparisons were performed on the untransformed crossnobis distances. MDS embeddings across the full time course are shown in Supplementary Fig.~\ref{fig:mds_timecourse}.

We tested whether each of the nine distinct distances exceeded zero at held-out peak latencies, so that the latency was not selected and tested on the same data: for each recording session, the peak latency was defined as the time of maximum mean untransformed crossnobis distance across the six conditions in the RDM averaged over the remaining sessions of the same region, and the held-out session's distances were evaluated at that latency. We then used one-sided Wilcoxon signed-rank tests across recording sessions. $P$ values were corrected across the nine tests within each region using the Holm procedure.

We additionally tested two directional predictions concerning the representation of the partially visible back object. First, we compared the distance between the isolated back object and the occlusion stimulus, $d(B,AB)$, with the distance between the occlusion stimulus and its visually matched fragment, $d(AB,\textit{deleted\_AB})$. A smaller $d(B,AB)$ indicates that the neural representation of the occluded object more closely resembles that of the isolated back object than that of its visible fragment. Second, we compared the distance between the isolated back object and its fragment, $d(B,\textit{deleted\_AB})$, with $d(AB,\textit{deleted\_AB})$. A smaller $d(B,\textit{deleted\_AB})$ indicates that the fragment response lies closer to the response to the corresponding whole object than to the response to the occlusion stimulus containing that fragment. Both predictions were tested at the region-specific peak latency used for MDS (selected from the mean distance across all six conditions, not from the tested contrasts) using one-sided paired Wilcoxon signed-rank tests across sessions. $P$ values were corrected using the Holm procedure across the two directional comparisons within each region (Supplementary Table~\ref{tab:supp_session_wilcoxon}).

\subsection{Model-based RSA and variance partitioning}
\label{method:variance_partitioning}

To quantify differences in representational organization across regions without directly comparing absolute crossnobis-distance magnitude, we used linear modeling of RDMs \citep{kriegeskorte_representational_2008}. At each time point, we expressed each session's neural RDM as a weighted combination of two model component RDMs defined over the same six conditions. We then used variance partitioning to evaluate the unique contribution of each model component RDM to the neural RDM over time.

The \textit{retinotopic model component RDM} quantified changes in visible image content. For each ordered object pair $(A,B)$, we constructed a $6 \times 6$ component RDM over the six stimulus conditions defined above (\textit{Methods}~\ref{method:mds}). To compute the dissimilarity between any two conditions, we first defined the foreground as the union of pixels that differed from the uniform background in either image. Dissimilarity was then defined as the proportion of these foreground pixels whose RGB values differed between the two images. The resulting RDMs were averaged across the 56 ordered object pairs. Thus, the retinotopic model component RDM predicted stimuli to be similar to the extent that they contained the same visible image content in the same retinotopic locations.

The \textit{object-presence model component RDM} instead described each condition by a two-element vector specifying the evidence for the presence of objects $A$ and $B$. The six conditions were encoded as
\begin{center}
\begin{tabular}{lcc}
\toprule
Condition & Evidence of $A$ & Evidence of $B$ \\
\midrule
$A$ & 1 & 0 \\
$B$ & 0 & 1 \\
$AB$ \text{ (A occluding B)} & 1 & 1 \\
$BA$ \text{ (B occluding A)} & 1 & 1 \\
$\mathrm{deleted\_AB}$ \text{ (fragments of B)} & 0 & 0.5 \\
$\mathrm{deleted\_BA}$ \text{ (fragments of A)} & 0.5 & 0 \\
\bottomrule
\end{tabular}
\end{center}
A value of 1 indicated evidence consistent with the presence of the complete object, whether fully visible or partially occluded; 0 indicated absence; and 0.5 indicated an unexplained fragment. Thus, $AB$ was assigned $(1,1)$ because $A$ explains the missing portions of $B$, whereas $\mathrm{deleted}_{AB}$ was assigned $(0,0.5)$ because the fragments of $B$ appear without an occluder to explain the missing parts. Dissimilarity between two conditions was defined as the Manhattan distance between their evidence vectors. The vectorized retinotopic and object-presence model component RDMs were moderately correlated ($r=.51$).

First, we vectorized the 15 unique off-diagonal elements of each neural RDM, $\mathbf{y}$, and the retinotopic and object-presence model component RDMs, $\mathbf{x}_{\mathrm{ret}}$ and $\mathbf{x}_{\mathrm{obj}}$. Each vectorized model RDM was normalized to unit Euclidean norm before fitting, while the neural RDM was left unnormalized. We then fitted the neural dissimilarities as a non-negative linear combination of the normalized model RDMs using non-negative least squares. We used untransformed crossnobis distances rather than their signed square roots, because least squares assumes that the data equal a linear combination of the predictors plus zero-mean noise. Untransformed estimates satisfy both assumptions: squared distances combine additively across independent representational components, and crossnobis estimates are unbiased. The fitted weights of the two components, $\hat{w}_{\mathrm{ret}}$ and $\hat{w}_{\mathrm{obj}}$, were obtained as
\begin{equation*}
    (\hat{w}_{\mathrm{ret}}, \hat{w}_{\mathrm{obj}})
    = \operatorname*{arg\,min}_{w_{\mathrm{ret}},\, w_{\mathrm{obj}} \geq 0}
    \bigl\lVert \mathbf{y} - w_{\mathrm{ret}}\mathbf{x}_{\mathrm{ret}} - w_{\mathrm{obj}}\mathbf{x}_{\mathrm{obj}} \bigr\rVert_2^2 .
\end{equation*}
These weights were used descriptively and were not used for inferential comparisons across regions.

To quantify the variance uniquely attributable to each model component RDM, we performed a nested-regression variance-partitioning analysis on the crossnobis RDMs. At each session and time point, let $\mathbf{y}$ denote the 15-element vectorized neural RDM. We fit four ordinary least-squares regressions containing an intercept:
\begin{align*}
    X_0 &= [\mathbf{1}], \\
    X_{\mathrm{ret}} &= [\mathbf{1}, \mathbf{x}_{\mathrm{ret}}], \\
    X_{\mathrm{obj}} &= [\mathbf{1}, \mathbf{x}_{\mathrm{obj}}], \\
    X_{\mathrm{full}} &= [\mathbf{1}, \mathbf{x}_{\mathrm{ret}}, \mathbf{x}_{\mathrm{obj}}],
\end{align*}
and denoted the corresponding residual sums of squares by $\mathrm{SSE}_0$, $\mathrm{SSE}_{\mathrm{ret}}$, $\mathrm{SSE}_{\mathrm{obj}}$, and $\mathrm{SSE}_{\mathrm{full}}$. The variance uniquely attributable to each model component RDM was defined as the reduction in residual variance obtained by adding it to a regression already containing the other component, and the total variance explained was defined relative to the intercept-only model:
\begin{align*}
    U_{\mathrm{ret}} &= \frac{\mathrm{SSE}_{\mathrm{obj}} - \mathrm{SSE}_{\mathrm{full}}}{\mathrm{SSE}_0}, &
    U_{\mathrm{obj}} &= \frac{\mathrm{SSE}_{\mathrm{ret}} - \mathrm{SSE}_{\mathrm{full}}}{\mathrm{SSE}_0}, &
    R^2_{\mathrm{full}} &= \frac{\mathrm{SSE}_0 - \mathrm{SSE}_{\mathrm{full}}}{\mathrm{SSE}_0}.
\end{align*}

For cross-region comparisons, we expressed each model component RDM's unique contribution as a fraction of the variance explained jointly by the two components,
\begin{align*}
    f_{\mathrm{ret}} &= \frac{U_{\mathrm{ret}}}{R^2_{\mathrm{full}}}
    = \frac{\mathrm{SSE}_{\mathrm{obj}} - \mathrm{SSE}_{\mathrm{full}}}{\mathrm{SSE}_0 - \mathrm{SSE}_{\mathrm{full}}}, \\
    f_{\mathrm{obj}} &= \frac{U_{\mathrm{obj}}}{R^2_{\mathrm{full}}}
    = \frac{\mathrm{SSE}_{\mathrm{ret}} - \mathrm{SSE}_{\mathrm{full}}}{\mathrm{SSE}_0 - \mathrm{SSE}_{\mathrm{full}}}.
\end{align*}
These fractions quantify how much of the total explained variance is uniquely attributable to each model component RDM. They are independent of the absolute scale of crossnobis distances and, because measurement noise reduces $U$ and $R^2_{\mathrm{full}}$ together, less sensitive than $U$ alone to differences in signal-to-noise ratio between regions. The fractions can therefore be compared across regions.

For inferential comparisons, TEO1 and TEO2 were each compared with V4 using simultaneously recorded sessions from the same animal. For each model component RDM, we computed the paired session-wise difference in unique explained-variance fraction (TEO minus V4) at each post-stimulus latency and tested it against zero with two-sided cluster-based permutation tests over time, as described in \textit{Methods}~\ref{method:cross_temporal_decoding} (one-sample $t$-tests across sessions; \texttt{permutation\_cluster\_1samp\_test} in MNE-Python \citep{gramfort_meg_2013}, $p_{\mathrm{corrected}} < 0.05$ at cluster level).

\subsection{Space-time factorized encoding models (stFEMs)}
\label{method:stFEMs}

To investigate how object identity and front--back position are represented in population activity, we developed a family of space-time factorized encoding models (stFEMs). Tensor component analysis (TCA; \citep{williams_unsupervised_2018}) approximates a neurons $\times$ time $\times$ trials tensor by a small number of components, each the outer product of a neuron factor, a within-trial temporal factor and a trial factor; the components are estimated without reference to task variables and are interpreted afterwards. Our approach similarly expresses neural responses as products of neural modes and temporal modes, but constrains the structure of the decomposition according to explicit hypotheses about the neural representation. Rather than estimating the decomposition in an unsupervised manner, we specified which stimulus properties could influence each mode and how the modes combine to predict neural activity. By comparing the models' predictions of held-out repetitions, we assessed which dependencies of the neural and temporal modes on stimulus properties improved prediction. Because the ten models relax the sharing assumptions one at a time, and many model pairs are nested, the comparison does not test a single prespecified hypothesis; it identifies, within this set of hypothesis-defined factorizations, which stimulus properties must be represented in the neural mode and which in the temporal mode to predict the responses.

\subsubsection{Model formulation}
We analyzed population responses to the occlusion stimuli, with each stimulus $s$ defined by its front object $f(s)$ and back object $b(s)$. For each recording session and region, responses were organized into a tensor $\mathbf{Y}\in\mathbb{R}^{S\times R\times N\times T}$, where $S=56$ is the number of occlusion stimuli, $R$ is the number of stimulus repetitions, $N$ is the number of simultaneously recorded neurons, and $T$ is the number of time points. Because our models predict the mean response to each stimulus rather than trial-to-trial variability, we omit the repetition dimension in the model formulations. Individual repetitions were retained for cross-validation, as described below.

Each model predicts the spatiotemporal response to a stimulus as an outer product of a neural mode, specifying the response pattern across neurons, and a temporal mode, specifying how that pattern is expressed over time. Depending on the hypothesis, the predicted response consists of either a single outer product or the sum of two outer products corresponding to the front and back objects. The models differ in which stimulus properties determine the neural and temporal modes, and consequently which factors are shared across different stimuli. These relationships were specified by the hypotheses, whereas the values of the neural and temporal modes were estimated from the data. The mathematical formulations of all ten models are provided in \tablename~\ref{tab:stfem_model_variants}.

We constructed ten models differing in whether object identity (O), front--back position (P), and stimulus identity (S) determine the neural mode, the temporal mode, or both (\figurename~\ref{fig:stFEMs}a). Model labels indicate the properties indexing the neural mode (following n) and the temporal mode (following t). The ten models fall into four families. In the \textit{object-tuning} family, each object has a single population pattern regardless of its position or the object it is paired with in the stimulus. The four models in this family differ only in the temporal mode: the temporal profile is either shared across all objects and positions (nO\_t) or depends on position (nO\_tP), on position and object identity (nO\_tPO), or on position and the other object in the stimulus (nO\_tPS; \ref{supp:context_dependence}). The \textit{position-dependent object-tuning} model (nPO\_tP) relaxes the assumption that an object evokes the same population pattern in both positions: each object has separate population patterns for the front and back positions, combined with position-specific temporal profiles. The \textit{object-dynamics} family reverses the roles of the two modes. Here, each object has a characteristic shared temporal profile, and the population pattern depends on position (nP\_tO), on position and object identity (nPO\_tO), or on position and the other object in the stimulus (nPS\_tO; \ref{supp:context_dependence}). Finally, the \textit{stimulus-tuning} models do not decompose stimuli into their constituent objects: each of the 56 occlusion stimuli evokes its own population pattern, combined with a temporal profile that is either shared across stimuli (nS\_t) or stimulus-specific (nS\_tS). The models therefore differ in which response components are shared across objects, positions and pairings.

\subsubsection{Temporal basis}
\label{method:temporal_basis}
Rather than estimating each temporal profile independently at every time point, we represented it as a linear combination of $M=8$ smooth, non-negative raised-cosine basis functions in all ten models:
\begin{equation*}
\tau(t) = \sum_{m=1}^{M} \beta_m \phi_m(t),
\end{equation*}
where $\phi_m(t)$ is the $m$th basis function and $\beta_m$ is its fitted coefficient. Each temporal profile was assigned its own set of coefficients, reducing the number of fitted parameters per profile from $T$ to $M$.

The basis functions were constructed over the interval from $-200$ to $450$\,ms relative to stimulus onset. Their centers were evenly spaced across this interval, and each function followed a raised cosine that decreased smoothly from its maximum at the center to zero at a distance of 1.5 times the center spacing on either side, giving a support width of three times the center spacing (truncated at the interval boundaries). Neighboring functions overlapped, allowing their linear combinations to capture smooth temporal variations. Each basis function was normalized to unit Euclidean norm over the sampled time points. We constrained the fitted coefficients to be nonnegative, such that predicted responses were nonnegative.

\subsubsection{Model fitting}

Models were fitted to baseline-subtracted responses sampled at 10-ms intervals from $-200$ to 450 ms. For each neuron, we estimated a baseline firing rate separately for each cross-validation fold by averaging across all training trials and time points from $-200$ to $-50$~ms relative to stimulus onset. Neural-mode values and temporal-basis coefficients were constrained to be nonnegative.

Because the models are bilinear in their neural and temporal factors, we fitted them by minimizing
\begin{equation*}
\mathcal{L}=\sum_{s,n,t}\bigl(Y^{\mathrm{train}}_{s,n,t}-\widehat{Y}_{s,n,t}\bigr)^2
+\lambda\sum_{s}\sum_{k=1}^{K_s}\bigl\|\mathbf{u}_{g(s,k)}\bigr\|_2^2\bigl\|\boldsymbol{\beta}_{h(s,k)}\bigr\|_2^2,
\end{equation*}
subject to nonnegativity, where term $k$ of stimulus $s$ ($K_s\in\{1,2\}$) pairs neural weights $\mathbf{u}_{g(s,k)}$ with temporal-basis coefficients $\boldsymbol{\beta}_{h(s,k)}$, and $\lambda=10^{-3}$. The penalty is a ridge on each rank-one term in temporal-basis coefficient space ($\|\mathbf{u}\boldsymbol{\beta}^{\top}\|_F^2$), so it does not depend on how scale is split between the two factors. Here $Y^{\mathrm{train}}_{s,n,t}$ denotes the mean baseline-subtracted response across training repetitions, and $\widehat{Y}_{s,n,t}$ denotes the corresponding model prediction specified in \tablename~\ref{tab:stfem_model_variants}.

We used alternating nonnegative least squares. Each iteration updated every neural factor and then every temporal factor in turn. Each update minimized $\mathcal{L}$ over that factor with all other factors held fixed, ensuring that $\mathcal{L}$ was nonincreasing up to numerical precision. After each iteration, we resolved multiplicative scale ambiguities by jointly rescaling neural factors that shared a scale ambiguity to unit root-mean-square magnitude and inversely rescaling their associated temporal factors. This changes neither the predictions nor $\mathcal{L}$.

A fit stopped once $\mathcal{L}$ stopped improving (relative change $<10^{-7}$) and the solution reached a stationary point under the nonnegativity constraints (tolerance $10^{-6}$), or after 5000 iterations. Because $\mathcal{L}$ is not convex, we ran ten random initializations per fit and kept the one with the lowest $\mathcal{L}$. All initializations across models, recordings and cross-validation folds met both convergence criteria. In 97.62\% of them, the final training SSE was within 1\% of the best value for the same model, recording and fold.

Example fitted neural and temporal modes, together with session-averaged temporal profiles, are shown in Supplementary Fig.~\ref{fig:stfem_modes}. These fitted modes illustrate how the models decompose population responses and are interpretable within each model's assumptions. The neural modes reflect the population patterns attributed to objects or positions, but are not independent measurements of object tuning. Similarly, because neural and temporal modes are fitted jointly, the temporal modes describe how these fitted patterns contribute to responses over time, rather than directly measuring when object identity becomes decodable.

\subsubsection{Cross-validation and evaluation metrics}
\label{method:stfem_cross_validation}
Models were fitted independently for each recording session and ROI. Predictive performance was evaluated using leave-one-repetition-out cross-validation. In fold $k$, one repetition of each stimulus was held out for testing, and all remaining repetitions were averaged within stimulus to form the training tensor. The number of folds was the minimum number of available repetitions across stimuli, capped at three, and each model was fitted separately in each fold.

We evaluated model performance using the coefficient of determination ($R^2_{\mathrm{full}}$), which measures the variance explained in held-out baseline-subtracted responses across stimuli, neurons, and time points from 0 to 450\,ms after stimulus onset:
\begin{equation*}
R^2_{\mathrm{full}}=1-
\frac{
\sum_{s,n,t}
\left(Y^{\mathrm{test}}_{s,n,t}
-\widehat{Y}_{s,n,t}\right)^2
}{
\sum_{s,n,t}
\left(Y^{\mathrm{test}}_{s,n,t}
-\overline{Y}^{\mathrm{test}}\right)^2
},
\end{equation*}
where $\overline{Y}^{\mathrm{test}}$ is the grand mean of the held-out responses across all stimuli, neurons, and time points in the evaluation interval. Thus, $R^2_{\mathrm{full}}$ evaluates prediction of both stimulus-dependent and stimulus-independent response structure. The latter includes differences in response magnitude and temporal profiles across neurons that are shared across stimuli. We focus on this metric in the main analysis because the encoding models make hypotheses about the complete spatiotemporal response. However, accurate prediction of shared response structure can contribute to a high $R^2_{\mathrm{full}}$ without equally accurate prediction of differences among stimuli.

We additionally evaluated stimulus-dependent explained variance ($R^2_{\mathrm{stim}}$), which measures how well each model predicts differences in responses among the 56 occlusion stimuli (Supplementary Fig.~\ref{fig:stfem_r2_stim}). To restrict the evaluation to stimulus-dependent response structure, we removed the stimulus-independent component from both the predicted and held-out response tensors by subtracting their respective means across stimuli at each neuron and time point. This centering was performed solely for evaluation and did not affect model fitting. We then computed $R^2_{\mathrm{stim}}$ as one minus the sum of squared errors between the centered predicted and held-out responses, normalized by the sum of squares of the centered held-out responses, over the same evaluation interval (0--450\,ms).

For both metrics, we computed $R^2$ separately for each cross-validation fold and averaged across folds to obtain one score per model, recording session and ROI.

\subsubsection{Noise ceiling}
\label{method:stfem_noise_ceiling}
To assess model performance relative to the reliability of the neural responses, we computed two empirical noise-ceiling estimates. For the lower estimate, we used the mean response across training repetitions of each stimulus to predict its held-out repetition. For the upper estimate, we used the mean across all repetitions of each stimulus, including the held-out repetition. Both estimates were evaluated using the same $R^2$ metrics as the encoding models and averaged across cross-validation folds.

A condition-unaware predictor, which assigns the same response to all stimuli, cannot capture differences in neural responses among stimuli. However, with few repetitions, independently estimated stimulus-specific means can be less accurate than a condition-unaware predictor---or an encoding model that reduces estimation noise by sharing parameters across stimuli---because of trial-to-trial variability. We therefore interpreted the empirical noise-ceiling estimates as performance references rather than strict bounds on model performance. The relationship between stimulus-dependent variance, trial-to-trial variability, and held-out prediction accuracy is derived in \ref{supp:explainable_variance}.

\subsubsection{Statistical inference}

For both $R^2_{\mathrm{full}}$ and $R^2_{\mathrm{stim}}$, model performance was compared using two-sided exact Wilcoxon signed-rank tests across recording sessions, treating session as the unit of observation. Tests were performed separately for each brain region (V4, TEO1, and TEO2) and performance metric. For each pair of models, we tested the paired differences in session-level $R^2$ against zero. We applied Holm correction for multiple comparisons across all model pairs within each region and metric, with adjusted $p < 0.05$ considered significant. Effect sizes were quantified using the matched-pairs rank-biserial correlation \citep{kerby_simple_2014}, $r = (R^+ - R^-)/(R^+ + R^-)$, where $R^+$ and $R^-$ denote the sums of ranks for positive and negative paired differences, respectively. Statistical results for $R^2_{\mathrm{full}}$ and $R^2_{\mathrm{stim}}$ are reported in Supplementary Table~\ref{tab:supp_encoding_comparisons}.

\subsubsection{Model complexity and predictive performance}
\label{method:stfem_model_complexity}

We examined the relationship between parameter count and predictive performance using two complementary analyses. First, we plotted the across-session mean held-out $R^2_{\mathrm{full}}$ against the across-session mean parameter count for each encoding model. For a model with $G_n$ neural factors, $G_t$ temporal factors, $N$ recorded neurons, and $M$ temporal basis functions, the number of fitted neuronal and temporal coefficients was
\begin{equation*}
K = G_n N + G_t M.
\end{equation*}
Parameter counts were calculated separately for each session before averaging, without adjusting for scaling redundancies between factors. Predictive performance did not vary monotonically with parameter count across the ten models (Supplementary Fig.~\ref{fig:stfem_complexity_analysis}a).

Second, we assessed whether increasing model flexibility or matching parameter counts reduced the performance difference between \texttt{nO\_tP} and \texttt{nP\_tO}. These models exchange the assignments of object identity and depth position between neural and temporal modes: \texttt{nO\_tP} uses object-specific neural tuning and position-specific temporal profiles, whereas \texttt{nP\_tO} uses position-specific neural tuning and object-specific temporal profiles. Their parameter counts are $8N+2M$ and $2N+8M$, respectively. Thus, \texttt{nP\_tO} has fewer fitted parameters when $N>M$. All sessions contained more than eight recorded neurons, so this condition held for every session at the default basis size of $M=8$.

We varied the temporal basis size of \texttt{nP\_tO} over $M \in \{1,2,4,8,16,32,64,66\}$ while retaining \texttt{nO\_tP} at $M=8$. The fitting interval extended from $-200$ to $450$~ms at $10$-ms spacing, yielding 66 sampled time points. Accordingly, we capped the temporal basis size at $M=66$. We also fitted session-specific parameter-matched \texttt{nP\_tO} models using $M_{\mathrm{matched}}=\lceil 3N/4+2\rceil$, the smallest integer basis size for which $2N+8M$ equaled or exceeded the reference count of $8N+16$. The parameter-matched comparison was restricted to sessions for which $M_{\mathrm{matched}}\leq 66$, with both models evaluated on the same subset of sessions. The temporal-basis sweep used the same fitting procedure and leave-one-repetition-out cross-validation as in \textit{Methods}~\ref{method:stfem_cross_validation}. Held-out $R^2_{\mathrm{full}}$ was averaged across folds within each session and summarized across sessions as mean $\pm$ SEM. Each sweep size and the parameter-matched fit was compared with the eight-basis reference using two-sided exact paired Wilcoxon signed-rank tests on session-level scores. Holm correction covered the nine planned comparisons separately for each ROI, with adjusted $p<0.05$ considered significant. 

Increasing temporal basis size initially improved \texttt{nP\_tO} performance, with little further change beyond 16 temporal bases. In V4 and TEO2, \texttt{nP\_tO} performed significantly worse than \texttt{nO\_tP} at all tested basis sizes and after parameter matching (V4: $\Delta R^2 \approx -.025$ for $M \geq 16$, all $p_{\mathrm{Holm}} \leq 3.3\times10^{-5}$; TEO2: $\Delta R^2 \approx -.034$, all $p_{\mathrm{Holm}} = .0044$). In TEO1, \texttt{nP\_tO} was significantly worse at $M \leq 8$ ($p_{\mathrm{Holm}} = .0044$). For $M \geq 16$ and after parameter matching, it still had a lower mean $R^2$ in TEO1 ($\Delta R^2 \approx -.013$), but the difference was no longer significant after correction ($p_{\mathrm{Holm}} \geq .105$; Supplementary Fig.~\ref{fig:stfem_complexity_analysis}b). Thus, neither increasing temporal flexibility nor matching the parameter count removed the predictive advantage of assigning object identity to neural population patterns in V4 and TEO2. In TEO1, the advantage was smaller and was not significant once the temporal basis was sufficiently flexible.

\subsection{Training recurrent convolutional networks on synthetic occlusion images}
\label{method:recurrent_cnn_training}

\subsubsection{Synthetic object--object occlusion dataset}
To train object-recognition models on images containing object--object occlusion, we generated a synthetic dataset from segmented object exemplars. The training categories were selected to span a broad range of common objects while including categories closely matching the eight objects used in our neurophysiological experiment. Starting from the 80 MS COCO object categories \citep{lin_microsoft_2014}, we excluded six categories and added eight experiment-matched categories, yielding 82 training categories in total (\ref{supp:dnn_category_selection}).

For each of the 82 training categories, we manually selected 100 exemplar cut-outs depicting relatively complete objects with minimal occlusion by other objects, sufficient resolution, and color information. Exemplars were obtained from MS COCO and supplemented with freely available stock images from Pixabay where necessary. Additional images were segmented using the Segment Anything Model (SAM; \citep{ravi_sam_2025}). Representative segmented exemplars from the eight experiment-matched categories are shown in Supplementary Fig.~\ref{fig:supp_dnn_exemplars}. 

Each synthetic occlusion image was generated by randomly pairing two object exemplars from distinct categories and rendering them on a uniformly colored canvas whose hue, saturation, and value were independently sampled from uniform distributions (hue: $[0,1]$; saturation: $[0.1,0.5]$; value: $[0.2,0.8]$). The objects were randomly rescaled, positioned around a shared center, and independently rotated by angles sampled uniformly from $-30^\circ$ to $30^\circ$. They were then composited in a randomly determined depth order, producing variable degrees of occlusion. Details of object scaling and positioning are provided in \ref{supp:dnn_image_generation}. All images were rendered at $512 \times 512$ pixels. The intersection-over-union between the two object masks, object identities, exemplar indices, object coordinates, and background color were stored in the image metadata.

We generated 480,000 training images, 20,000 validation images and 20,000 test images. Train, validation and test sets were disjoint at both the exemplar and category-pair levels. Within each category, the 100 exemplars were split into train, validation and test pools using a 70/15/15 split. In addition, all $\binom{82}{2}=3321$ unordered category pairs were split across train, validation and test sets using an 80/10/10 split, so that validation and test images contained both held-out object exemplars and held-out category pairings.

\subsubsection{Model architectures}

We trained biologically unrolled recurrent CNNs on the object--object occlusion categorization task. All architectures had bottom-up connections, combined with same-layer lateral recurrence (BL), cross-layer top-down feedback (BT), both lateral recurrence and top-down feedback (BLT; \citep{spoerer_recurrent_2017}), or ramping self-connections (BR; \citep{kietzmann_recurrence_2019}). In BR, a learnable non-negative scalar, shared across units within each layer, scaled the previous timestep's activity, permitting progressive evidence accumulation within an otherwise feedforward hierarchy.

All models contained six convolutional blocks followed by a classification readout. For all convolutional blocks except the first, bottom-up input was max-pooled ($2\times2$, stride 2) before convolution. Convolutions used same padding and unit stride. Each convolutional unit computed a linear combination of its incoming bottom-up and recurrent signals, added a bias and applied a ReLU nonlinearity. In BT and BLT, top-down projections between convolutional blocks consisted of convolutions followed by nearest-neighbor upsampling. The base channel widths were $[64,64,96,96,128,128]$, with $5\times5$ convolutional kernels. We also trained approximately parameter-matched variants with increased channel widths or kernel sizes (\ref{supp:dnn_variants}; Supplementary Table~\ref{tab:supp_recurrent_cnn_architecture_performance}a).

The classification readout combined globally averaged activity from the final convolutional block with fully connected lateral recurrence (BL, BT and BLT) or a non-negative scalar self-connection (BR), producing one logit per object category. Elementwise sigmoid transformations yielded category-presence probabilities. In BT and BLT, feedback from the readout to the final convolutional block was implemented by a fully connected projection reshaped to the block's activation dimensions. All recurrent connections involving the readout operated on logits rather than sigmoid-transformed probabilities. Weight normalization was applied to convolutional and fully connected weights \citep{salimans_weight_2016}.

Our models were implemented with biological unrolling \citep{van_bergen_going_2020}. Indexing computational blocks by $L$ and model timesteps by $k$, both starting from zero, block $L$ first became active at timestep $k=L$, with the classification readout constituting block $L=6$. All bottom-up and recurrent connections operated on the preceding timestep's activity, except that the first convolutional block received the static input image at every timestep. Biological unrolling treats every connection, feedforward or recurrent, as taking one timestep to transmit activity, analogous to the axonal and synaptic delays in cortex. A single fitted timestep duration, $\Delta t$, therefore defines both the recurrence-step duration and the inter-block propagation delay in the model--neural RSA (\textit{Methods}~\ref{method:model_neural_rsa}).

\subsubsection{Training objective and optimization}

Each image was assigned a multi-label target vector of length 82. The entries corresponding to the front and back object categories were set to 1, and all other entries were set to 0. Thus, models were trained to report the presence of both objects in the image rather than to classify the image into a single mutually exclusive category.

Models were trained with a focal binary cross-entropy objective applied independently to each category logit and averaged across categories. For a target label $y \in \{0,1\}$ and logit $z$, focal loss was
\begin{equation*}
\mathcal{L}_{\mathrm{focal}}(z,y)=-(1-p_y)^\gamma \log(p_y),
\end{equation*}
where $p_y=\sigma(z)$ when $y=1$ and $p_y=1-\sigma(z)$ when $y=0$, $\sigma(\cdot)$ denotes the sigmoid function, and $\gamma=2$. The focal loss down-weights the contribution of confidently classified examples and concentrates gradient signal on harder predictions.

Networks were unrolled for $T=12$ timesteps ($k=0,\ldots,11$), and the scalar training loss was computed as a weighted sum of per-timestep losses. Because of biological unrolling, the classification readout first received bottom-up input at timestep $k=6$, with its logits remaining zero at all preceding timesteps ($k=0,\ldots,5$). The loss was therefore evaluated only over the six active timesteps ($k=6,\ldots,11$), with a weight of 0.6 assigned to the final timestep and equal weights of 0.08 assigned to the other five. Concentrating weight on the final timestep encouraged the networks to use their full recurrent processing for recognition, whereas the nonzero weights on earlier timesteps encouraged category information to be available from the first timestep at which the readout received input.

All images were resized to $96\times96$ pixels and normalized using channel-wise statistics computed over the training set. Training images were additionally augmented using random affine transformations and horizontal flipping (\ref{supp:dnn_preprocessing}).

Models were optimized using AdamW \citep{kingma_adam_2014,loshchilov_decoupled_2019} with a weight decay of $10^{-4}$ and a cosine-annealing learning rate schedule with warm restarts \citep{loshchilov_sgdr_2017}. The schedule used fixed 10-epoch cycles and a minimum learning rate of 1\% of the initial learning rate. Models were trained for up to 120 epochs with a batch size of 64 and gradient-norm clipping at 1.0. The initial learning rates for all model variants are provided in Supplementary Table~\ref{tab:supp_recurrent_cnn_architecture_performance}a.

Recognition performance was quantified using both-object top-2 and top-5 accuracies, defined as the proportion of images for which both ground-truth object categories were among the two or five highest-scoring predictions, respectively. Checkpoints were selected based on the highest validation top-5 accuracy at the final model timestep. Recognition performance was evaluated on the held-out synthetic test set of 20,000 images, which was not used for model selection or hyperparameter tuning, and separately on the 56 experimental occlusion stimuli. Final-timestep validation and synthetic test accuracies are reported in Supplementary Table~\ref{tab:supp_recurrent_cnn_architecture_performance}b. To characterize the temporal evolution of recognition performance, we additionally computed both-object top-2 and top-5 accuracies at each model timestep (Supplementary Fig.~\ref{fig:supp_dnn_recognition}). The model--neural RSA described below additionally included the eight isolated-object stimuli.

\subsection{Joint fitting of recurrent convolutional networks to neural representational dynamics}
\label{method:model_neural_rsa}

We used representational dynamics analysis (RDA; \citep{kietzmann_recurrence_2019}), a time-resolved extension of representational similarity analysis (RSA; \citep{kriegeskorte_representational_2008}), to compare the temporal evolution of model representations with the neural representational dynamics in V4 and TEO. Separately for each monkey, we jointly fit the simultaneously recorded V4 and TEO RDMs within each recording session.

The joint fitting was based on RDMs comprising 64 stimulus conditions: 56 occlusion stimuli and eight isolated-object stimuli, excluding the object-fragment controls. Model RDMs were computed from model activations as squared Euclidean distances normalized by the number of units, and neural RDMs were computed separately for each recording session and region using cross-validated Mahalanobis (crossnobis) distances. The noise covariance matrix was estimated from trial residuals and regularized using Ledoit–Wolf shrinkage \citep{ledoit_improved_2003} (as described in \textit{Methods}~\ref{method:mds}). Neural RDMs were computed every 10 ms over a 0--450 ms post-stimulus window. We then fitted the correspondence between model and neural representational dynamics across both regions within each monkey.

Specifically, we performed a joint constrained fitting procedure that mapped two model layers to V4 and TEO simultaneously, under the anatomical constraint that the assigned V4 layer index $L_{\mathrm{V4}}$ was strictly less than the TEO layer index $L_{\mathrm{TEO}}$ (\figurename~\ref{fig:dnn}). Candidate layers comprised the pre-activation, post-ReLU and max-pooling outputs of each convolutional block (with max pooling assigned to the subsequent convolutional block), together with the global-average-pooled and logit outputs of the readout. The temporal mapping from model timesteps to real time was parameterized by two free quantities: the V4 onset time $t_{\mathrm{start}}^{\mathrm{V4}}$ (the absolute time at which the model's V4-assigned layer begins to align with the neural response), and a timestep duration $\Delta t$ in milliseconds. The timestep duration was used both as the recurrence-step duration and as the inter-layer propagation delay. Thus, the TEO response onset was then fully determined: 
\begin{equation*}
    t_{\mathrm{start}}^{TEO} = t_{\mathrm{start}}^{V4} + (L_{TEO} - L_{V4}) \cdot \Delta t.
\end{equation*}
For each region, the model RDM trajectory was linearly interpolated onto the neural time axis and linearly extrapolated beyond the final model timestep; model dissimilarities at neural time points preceding each area's fitted onset were set to zero (neural RDMs were not modified).

Layer assignment and temporal parameters were fitted by leave-one-session-out cross-validation. For each held-out recording session, we performed a grid search over candidate V4 layers, TEO layers, $t_{\mathrm{start}}^{\mathrm{V4}}$, and $\Delta t$ using the remaining sessions from the same monkey. The grid searched $t_{\mathrm{start}}^{\mathrm{V4}}$ from 0 to 200 ms in 10-ms increments and $\Delta t$ from 10 to 100 ms in 10-ms increments. For each candidate fit, we concatenated the dissimilarity vectors (upper triangles of the RDMs) across time into a single vector and computed the Pearson correlation between the model and neural RDM, separately for V4 and TEO. The joint fit quality was defined as the average of the V4 and TEO correlations. The optimal parameters were identified by maximizing the joint fit quality, computed separately for each training session and averaged across training sessions. The test performance was then evaluated on the held-out session using those parameters. Representative training-session fitting landscapes are shown for each monkey in Supplementary Fig.~\ref{fig:supp_dnn_fitting}. Because TEO1 and TEO2 were recorded in different monkeys, all three regions could not be fitted simultaneously; model performance results are therefore reported as the mean joint correlation across all sessions and both monkeys.

Noise ceilings were estimated separately for each region and monkey following standard procedures \citep{nili_toolbox_2014}: the lower bound was the correlation between the leave-one-session-out mean neural RDM trajectory and the held-out session's trajectory, averaged across sessions; the upper bound was computed analogously using the mean trajectory including the held-out session.

For statistical model comparison, joint (V4 + TEO) correlations were Fisher-$z$ transformed and compared between models using paired two-sided $t$-tests across sessions. All pairwise model comparisons were corrected for multiple comparisons using the Holm method (Supplementary Table~\ref{tab:supp_rsa_comparisons}).

\section*{Data availability}
The neural data will be made available upon publication in a journal. Datasets used to train the recurrent models are available on Hugging Face (\url{https://huggingface.co/wenx-guo/occlusion-recurrent-models}).

\section*{Code availability}
Code for neural data analysis and recurrent model training and evaluation is available on GitHub (\url{https://github.com/wenx-guo/monkey-occlusion-rsvp}). Trained recurrent model checkpoints are available on Hugging Face (\url{https://huggingface.co/wenx-guo/occlusion-recurrent-models}).

\section*{Use of generative AI}

ChatGPT (OpenAI) and Claude (Anthropic) were used to assist with language editing and improve manuscript readability. The codebase was developed by W.G., with assistance from Codex (OpenAI) in implementing selected plotting functions, refactoring and improving code maintainability. Codex was also used to convert CSV files containing statistical results into LaTeX tables. The authors carefully reviewed and revised the manuscript and verified the AI-assisted code and its outputs. The authors take full responsibility for the scientific content and integrity of the work.

\bibliography{citations}

\section*{Funding}

Research reported in this publication was supported in part by the National Institute of Neurological Disorders and Stroke of the National Institutes of Health under award number 4R01NS128897 (to NK). Data collection was supported by a European Research Council Starting Grant (ERC-2010-StG 261352 to NK) and a Biotechnology and Biological Sciences Research Council (BBSRC) grant (BB/T00598X/1 to MA and MJB). The content is solely the responsibility of the authors and does not necessarily represent the official views of the National Institutes of Health.

\section*{Author contributions}

N.K., T.C.K., and M.M. conceived the project and designed the experiments. M.A. and A.H.B. collected the data with advisory support from J.D. and M.J.B. W.G. and N.K. developed the analytical methods. W.G. performed the analyses. T.C.K. and H.H.S. advised on methodology. F.C. assisted with image segmentation for model training. M.A., A.H.B., and T.C.K. advised on the interpretation of results. W.G. and N.K. wrote the manuscript, incorporating feedback from M.A., T.C.K., H.H.S., and A.H.B.

\section*{Additional information}

Supplementary Information is available for this paper.

Correspondence and requests for materials should be addressed to W.G. or N.K.

\section*{Competing interests}

The authors declare no competing interests.

\noindent

\backmatter

\clearpage
\thispagestyle{empty}

\vspace*{2cm}

\begin{center}

{\LARGE\bfseries Supplementary Information\par}

\vspace{1.5cm}

{\Large\bfseries
An amodal code for occluded objects emerges
in primate visual cortex\par}

\vspace{1cm}

{\large
Wenxuan Guo, Matthew Ainsworth, Tim C. Kietzmann,
Marieke Mur, Heiko H. Schütt, Fan L. Cheng,
Mark J. Buckley, John Duncan, Andrew H. Bell,
and Nikolaus Kriegeskorte\par}

\vspace{1.5cm}

Supplementary Notes 1--7\\
Supplementary Figures 1--16\\
Supplementary Tables 1--5

\end{center}

\clearpage
\setcounter{subsection}{0}
\renewcommand{\thesubsection}{Supplementary Note \arabic{subsection}}
\renewcommand{\theHsubsection}{supplement.\arabic{subsection}}

\setcounter{figure}{0}
\renewcommand{\figurename}{Supplementary Fig.}
\renewcommand{\thefigure}{\arabic{figure}}

\setcounter{table}{0}
\renewcommand{\tablename}{Supplementary Table}
\renewcommand{\thetable}{\arabic{table}}

\captionsetup[table]{
    labelfont={bf,large}
}

\setcounter{equation}{0}
\renewcommand{\theequation}{S\arabic{equation}}

\subsection{Visual response latency}
To estimate the onset of stimulus-evoked neuronal responses without backward temporal smoothing, we constructed spike-density functions by averaging 1-ms binned spike trains across all valid trials for each neuron and convolving them with a causal, excitatory-postsynaptic-potential-like kernel \citep{thompson_perceptual_1996, marino_linking_2015}. The kernel was proportional to $k(t) = (1-\exp(-\frac{t}{1\,\mathrm{ms}}))\exp(-\frac{t}{20\,\mathrm{ms}})$, defined for $0\leq t\leq125$ ms and zero otherwise, and normalized to unit integral. Spike-density functions were evaluated over a common interval from $-75$ to 250 ms relative to stimulus onset.

For each neuron, baseline firing rate was defined as the mean spike density from -75 to 0 ms relative to stimulus onset, and peak firing rate as the maximum between 0 and 250 ms. Response latency was estimated as the first rising threshold crossing of 50\% of the baseline-to-peak response amplitude \citep{zamarashkina_timing_2020}. For each recording session, we computed the median latency across neurons and the difference between simultaneously recorded TEO and V4 median latencies. Visual response latencies were earlier in M1 than in M2 in both V4 and TEO (median across sessions: V4, 74 vs. 88 ms; TEO, 86 vs. 113 ms; \figurename~\ref{fig:latency_and_functional_characterization}a). Within each monkey, TEO responses lagged those in simultaneously recorded V4 in all 12 sessions, with a shorter median delay in M1 than M2 (13.5 vs. 25.25 ms). To visualize population responses, spike-density functions from neurons with positive response amplitudes were normalized by subtracting the baseline and dividing by the baseline-to-peak amplitude, averaged across neurons within sessions, and then summarized by the median across sessions.

The causal kernel was used specifically for response-latency estimation because it does not spread spikes backward in time. The main time-resolved decoding, representational and encoding analyses instead used a symmetric Gaussian kernel $\sigma=25$ ms for smoother estimates of population activity (\textit{Methods}~\ref{method:preprocessing}).

\subsection{Face selectivity}
We assessed face selectivity following the procedures of \citep{issa_precedence_2012}, using eight isolated-object stimuli (two faces and six non-face objects). For each neuron and stimulus, baseline firing rate was calculated from 0--50 ms after stimulus onset. Neurons were considered visually responsive if the mean firing rate from 60--160 ms exceeded the corresponding baseline by more than twice the standard error of the mean response rate across trials for at least one stimulus.

For each responsive stimulus, we estimated response onset using a change-point method \citep{friedman_estimating_1998, issa_precedence_2012}. Two continuous linear segments were fitted to the cumulative baseline-subtracted response, and onset was defined as the change point minimizing squared error between 50 ms and the initial response peak (identified within 50--200 ms). For each neuron, the earliest valid onset across stimuli defined a common 40-ms window for measuring baseline-subtracted firing rates across all eight images.

The face selectivity index (FSI) was calculated from the mean baseline-subtracted responses to face ($r_{\mathrm{face}}$) and non-face ($r_{\mathrm{nonface}}$) images, weighting images equally \citep{tsao_cortical_2006, issa_precedence_2012}:
$\mathrm{FSI}=\frac{r_{\mathrm{face}}-r_{\mathrm{nonface}}}{|r_{\mathrm{face}}|+|r_{\mathrm{nonface}}|}$.
Positive values indicate greater responses to faces, whereas negative values indicate greater responses to non-face images. Selectivity distributions were summarized using normalized histograms and Gaussian kernel density estimates, averaged across sessions with pointwise standard errors (\figurename~\ref{fig:latency_and_functional_characterization}b).

The V4 populations showed broadly similar face-selectivity distributions across monkeys (\figurename~\ref{fig:latency_and_functional_characterization}b). TEO1 exhibited a greater preference for face stimuli than TEO2, which showed a higher proportion of negative FSI.

\subsection{Context-dependent object contributions in space-time factorized encoding models}
\label{supp:context_dependence}

The space-time factorized encoding models (stFEMs; \textit{Methods}~\ref{method:stFEMs}) that best predicted held-out responses were compositional: the response to an occlusion stimulus was the sum of a front-object and a back-object component, and each object's component did not depend on which other object appeared in the stimulus. We tested this last assumption with two models, each of which extends a model in the main comparison by letting one mode depend on the other object.

nPS\_tO extends nPO\_tO by making the population pattern context-dependent. As in nPO\_tO, the predicted response is the sum of two components, one scaled by the front object's temporal profile and one by the back object's, and the temporal profiles are object-specific and shared across positions and pairings. Unlike nPO\_tO, each occlusion stimulus has its own pair of population patterns. For example, in nPO\_tO a banana in front evokes the same population pattern whether it occludes a monkey face or a human face; in nPS\_tO the two patterns can differ, while the banana's temporal profile stays the same. The position index identifies which of the stimulus's two population patterns is paired with the front object's temporal profile and which with the back object's; it adds no information beyond stimulus identity, which already determines the front and back objects.

nO\_tPS extends nO\_tPO by making the temporal profile context-dependent instead. Each object has a single population pattern shared across positions and pairings, but its temporal profile can depend on both its position and the other object in the stimulus. In the example above, the banana evokes the same population pattern in both stimuli, but that pattern can evolve differently over time depending on which face is behind it. Both models were fitted, cross-validated and compared as described in \textit{Methods}~\ref{method:stfem_cross_validation}.

Making population patterns context-dependent reduced held-out prediction in all three regions (nPO\_tO $\rightarrow$ nPS\_tO; $\Delta R^2 = -.030$--$-.020$; all $p_{\mathrm{Holm}} \le .029$). Making temporal profiles context-dependent did not improve prediction in any region and reduced it in TEO2 (nO\_tPO $\rightarrow$ nO\_tPS; $\Delta R^2 = -.0112$; $p_{\mathrm{Holm}} = .038$). Allowing an object's contribution to depend on the other object therefore added parameters without improving prediction of held-out responses. This does not rule out weak context effects, but it shows that any such effects were not reliable enough to improve prediction over the context-independent models.

\subsection{Explainable and unexplainable response variance}
\label{supp:explainable_variance}

The predictive performance of an encoding model is limited by trial-to-trial variability in neural responses. Repeated presentations of the same stimulus produce different responses because of intrinsic neuronal variability and measurement noise. A deterministic encoding model can predict the mean response to each stimulus but cannot predict the trial-to-trial variability around that mean. Distinguishing stimulus-driven variance from trial-to-trial variability is therefore important for interpreting the explained variance of encoding models, particularly when the number of repetitions is small \citep{schoppe_measuring_2016, sahani_how_2002}.

\subsubsection{Variance decomposition}
To distinguish stimulus-driven variability from trial-to-trial variability, we decomposed the response variance into signal and noise components. The derivation below is performed separately for each neuron $n$ and time bin $t$, whose indices are omitted for clarity. We write the response to stimulus $s\in\{1,\dots,S\}$ on repetition $r\in\{1,\dots,R_s\}$ as
\begin{equation}
Y_{s,r}=\mu_s+\epsilon_{s,r},
\qquad
\mathbb{E}[\epsilon_{s,r}]=0,
\qquad
\operatorname{Var}(\epsilon_{s,r})=\sigma^2_{\mathrm{noise},s},
\end{equation}
where $\mu_s$ is the true mean response to stimulus $s$, $\epsilon_{s,r}$ is the deviation of trial $r$ from that mean, $S$ is the number of stimuli, and $R_s$ is the number of repetitions of stimulus $s$. We treat the set of $S \ge 2$ stimuli as fixed and assume that trial noise is independent across presentations, while allowing its variance to differ between stimuli. All expectations and variances of trial noise are taken over repeated presentations of the fixed stimulus set.

We define the stimulus-driven signal variance as the variance of the true mean responses across stimuli, and the noise variance as the trial-to-trial variance averaged across stimuli:
\begin{equation}
\sigma^2_{\mathrm{sig}}
=
\frac{1}{S-1}\sum_{s=1}^{S}\left(\mu_s-\overline{\mu}\right)^2,
\qquad
\sigma^2_{\mathrm{noise}}
=
\frac{1}{S}\sum_{s=1}^{S}\sigma^2_{\mathrm{noise},s},
\end{equation}
where $\overline{\mu}=\frac{1}{S}\sum_{s=1}^{S}\mu_s$ is the grand mean of the true mean responses across stimuli.

Because the true stimulus means are unknown, we estimate them by averaging repeated presentations:
\begin{equation}
\overline{Y}_s
=
\frac{1}{R_s}\sum_{r=1}^{R_s}Y_{s,r}
=
\mu_s+\overline\epsilon_s,
\qquad
\operatorname{Var}(\overline\epsilon_s)=\frac{1}{R_s^2}\sum_{r=1}^{R_s}\operatorname{Var}(\epsilon_{s,r})= \frac{\sigma^2_{\mathrm{noise},s}}{R_s},
\end{equation}
where $\overline\epsilon_s=\frac{1}{R_s}\sum_{r=1}^{R_s}\epsilon_{s,r}$ is the mean trial noise for stimulus $s$. The observed variance across the estimated stimulus means is
\begin{equation}
V
=
\frac{1}{S-1}\sum_{s=1}^{S}\left(\overline{Y}_s-\overline Y\right)^2,
\qquad
\overline Y=\frac{1}{S}\sum_{s=1}^{S}\overline{Y}_s.
\end{equation}

This variance contains both stimulus-driven signal variance and residual trial noise. To separate the two, we substitute $\overline{Y}_s=\mu_s+\overline{\epsilon}_s$ into the grand mean $\overline{Y}$ to write it in terms of its signal and noise components:
\begin{equation}
\overline{Y}
=
\frac{1}{S}\sum_{s=1}^{S}\left(\mu_s+\overline{\epsilon}_s\right)
=
\overline{\mu}+\overline{\epsilon},
\qquad
\overline{\epsilon}=\frac{1}{S}\sum_{s=1}^{S}\overline{\epsilon}_s.
\end{equation}
Here $\overline{\epsilon}$ is the mean of the stimulus-averaged trial noise $\overline{\epsilon}_s$ across stimuli, which is a random quantity with zero expectation (equal to the overall trial-averaged noise when all $R_s$ are equal).

Substituting these into $V$ and expanding the square yields a signal term, a cross term, and a noise term. We take the expectation over trial noise, that is, over repeated presentations of the same stimulus set. Because the stimulus set is fixed, the $\mu_s$ are constants and can be taken outside the expectation, giving
\begin{equation}
\begin{aligned}
\mathbb{E}[V]
&=
\frac{1}{S-1}\sum_{s=1}^{S}\left(\mu_s-\overline{\mu}\right)^2
+
\frac{2}{S-1}\sum_{s=1}^{S}\left(\mu_s-\overline{\mu}\right)\mathbb{E}\!\left[\overline\epsilon_s-\overline\epsilon\right]
+
\frac{1}{S-1}\,
\mathbb{E}\!\left[\sum_{s=1}^{S}\left(\overline\epsilon_s-\overline\epsilon\right)^2\right]\\
&=
\sigma^2_{\mathrm{sig}}
+
\frac{1}{S-1}\,
\mathbb{E}\!\left[\sum_{s=1}^{S}\left(\overline\epsilon_s-\overline\epsilon\right)^2\right]\\
&=
\sigma^2_{\mathrm{sig}}
+
\frac{1}{S-1}
\left(
\sum_{s=1}^{S}\operatorname{Var}(\overline\epsilon_s)
-
S\operatorname{Var}(\overline\epsilon)
\right)\\
&=
\sigma^2_{\mathrm{sig}}
+
\frac{1}{S-1}\left(1-\frac{1}{S}\right)
\sum_{s=1}^{S}\frac{\sigma^2_{\mathrm{noise},s}}{R_s}\\
&=
\sigma^2_{\mathrm{sig}}
+
\frac{1}{S}\sum_{s=1}^{S}\frac{\sigma^2_{\mathrm{noise},s}}{R_s}.
\end{aligned}
\label{eq:variance-decomposition}
\end{equation}
The cross term vanishes because the noise has zero mean, so that $\mathbb{E}[\overline\epsilon_s-\overline\epsilon]=0$. The third line uses $\sum_s(\overline\epsilon_s-\overline\epsilon)^2=\sum_s\overline\epsilon_s^{\,2}-S\overline\epsilon^{\,2}$ together with the zero mean of the noise, and the fourth line uses $\operatorname{Var}(\overline\epsilon)=\frac{1}{S^2}\sum_s\operatorname{Var}(\overline\epsilon_s)$, which follows from the independence of trial noise across presentations. In expectation, the observed variance across stimulus means therefore exceeds the signal variance by the residual trial noise. When all stimuli have the same number of repetitions ($R_s=R$), this excess equals $\sigma^2_{\mathrm{noise}}/R$.

We estimate the noise variance of each stimulus from the variability across its repetitions, which requires $R_s\geq 2$:
\begin{equation}
\hat{\sigma}^2_{\mathrm{noise},s}
=
\frac{1}{R_s-1}\sum_{r=1}^{R_s}\left(Y_{s,r}-\overline{Y}_s\right)^2,
\qquad
\widehat\sigma^2_{\mathrm{noise}}
=
\frac{1}{S}\sum_{s=1}^{S}\hat{\sigma}^2_{\mathrm{noise},s}.
\label{eq:noise-est}
\end{equation}
The stimulus-driven signal variance is then estimated by subtracting the expected contribution of trial noise from the observed variance across stimulus means:
\begin{equation}
\widehat\sigma^2_{\mathrm{sig}}
=
V-\frac{1}{S}\sum_{s=1}^{S}\frac{\hat{\sigma}^2_{\mathrm{noise},s}}{R_s}.
\label{eq:signal-est}
\end{equation}
Because $\mathbb{E}[\hat{\sigma}^2_{\mathrm{noise},s}]=\sigma^2_{\mathrm{noise},s}$, Eq.~\eqref{eq:variance-decomposition} implies that $\widehat\sigma^2_{\mathrm{sig}}$ is an unbiased estimator of $\sigma^2_{\mathrm{sig}}$ under the assumptions above. Because it is the difference of two estimates, $\widehat\sigma^2_{\mathrm{sig}}$ can be negative when the stimulus-driven variance is small relative to trial noise.

\subsubsection{Prediction with limited repetitions}
The relationship between signal and noise variance also determines the accuracy of empirical response predictors. Consider two predictors: a condition-aware predictor that uses the mean of the training repetitions for each stimulus, and a condition-unaware predictor that uses the mean of the training repetitions across all stimuli. The condition-aware predictor retains stimulus-specific information but also contains estimation noise from the limited training repetitions. The condition-unaware predictor reduces this estimation noise by averaging across stimuli, at the cost of ignoring differences among stimuli.

To quantify this trade-off, suppose each stimulus has $Q$ training repetitions and one held-out test repetition, all independent. As in the previous section, we omit the indices $n$ and $t$, treat the stimulus set as fixed, and take expectations over trial noise. The training mean for stimulus $s$, the training mean across stimuli, and the test response are
\begin{equation}
\overline Y^{\mathrm{train}}_s
=
\frac{1}{Q}\sum_{r=1}^{Q}Y_{s,r}
=
\mu_s+\overline\epsilon^{\,\mathrm{train}}_s,
\qquad
\overline Y^{\mathrm{train}}
=
\frac{1}{S}\sum_{s=1}^{S}\overline Y^{\mathrm{train}}_s
=
\overline{\mu}+\overline\epsilon^{\,\mathrm{train}},
\qquad
Y^{\mathrm{test}}_s
=
\mu_s+\epsilon^{\mathrm{test}}_s,
\end{equation}
where $\overline\epsilon^{\,\mathrm{train}}_s$ is the mean training noise for stimulus $s$, $\overline\epsilon^{\,\mathrm{train}}=\frac{1}{S}\sum_s\overline\epsilon^{\,\mathrm{train}}_s$, and $\epsilon^{\mathrm{test}}_s$ is the noise on the test repetition. As before, independence of trial noise gives
\begin{equation}
\operatorname{Var}(\epsilon^{\mathrm{test}}_s)=\sigma^2_{\mathrm{noise},s},
\qquad
\operatorname{Var}(\overline\epsilon^{\,\mathrm{train}}_s)=\frac{\sigma^2_{\mathrm{noise},s}}{Q},
\qquad
\operatorname{Var}(\overline\epsilon^{\,\mathrm{train}})
=
\frac{1}{S^2}\sum_{s=1}^{S}\frac{\sigma^2_{\mathrm{noise},s}}{Q}
=
\frac{\sigma^2_{\mathrm{noise}}}{SQ}.
\end{equation}
We evaluate each predictor $\widehat Y_s$ by its expected squared error on the test repetition, averaged across stimuli:
\begin{equation}
\mathrm{MSE}
=
\frac{1}{S}\sum_{s=1}^{S}\mathbb{E}\!\left[\left(Y^{\mathrm{test}}_s-\widehat Y_s\right)^2\right].
\end{equation}

For the condition-aware predictor, $\widehat Y_s=\overline Y^{\mathrm{train}}_s$, so the prediction error contains only noise: $Y^{\mathrm{test}}_s-\overline Y^{\mathrm{train}}_s=\epsilon^{\mathrm{test}}_s-\overline\epsilon^{\,\mathrm{train}}_s$. Because the test and training noise are independent with zero mean, the cross term $-2\,\mathbb{E}[\epsilon^{\mathrm{test}}_s\overline\epsilon^{\,\mathrm{train}}_s]$ vanishes, and
\begin{equation}
\mathbb{E}\!\left[\left(Y^{\mathrm{test}}_s-\overline Y^{\mathrm{train}}_s\right)^2\right]
=
\operatorname{Var}(\epsilon^{\mathrm{test}}_s)+\operatorname{Var}(\overline\epsilon^{\,\mathrm{train}}_s)
=
\sigma^2_{\mathrm{noise},s}\left(1+\frac{1}{Q}\right).
\end{equation}
Averaging across stimuli gives
\begin{equation}
\mathrm{MSE}_{\mathrm{aware}}
=
\sigma^2_{\mathrm{noise}}\left(1+\frac{1}{Q}\right).
\label{eq:mse-aware}
\end{equation}
The two terms correspond to noise in the test response and estimation noise in the training mean.

For the condition-unaware predictor, $\widehat Y_s=\overline Y^{\mathrm{train}}$ for every stimulus, so the prediction error contains a signal component as well as noise: $Y^{\mathrm{test}}_s-\overline Y^{\mathrm{train}}=(\mu_s-\overline{\mu})+\epsilon^{\mathrm{test}}_s-\overline\epsilon^{\,\mathrm{train}}$. Because the $\mu_s$ are fixed, the noise terms have zero mean, and the test noise is independent of the training noise, all cross terms vanish in expectation, and
\begin{equation}
\mathbb{E}\!\left[\left(Y^{\mathrm{test}}_s-\overline Y^{\mathrm{train}}\right)^2\right]
=
\left(\mu_s-\overline{\mu}\right)^2
+
\operatorname{Var}(\epsilon^{\mathrm{test}}_s)
+
\operatorname{Var}(\overline\epsilon^{\,\mathrm{train}})
=
\left(\mu_s-\overline{\mu}\right)^2
+
\sigma^2_{\mathrm{noise},s}
+
\frac{\sigma^2_{\mathrm{noise}}}{SQ}.
\end{equation}
Averaging across stimuli and using $\frac{1}{S}\sum_s(\mu_s-\overline{\mu})^2=\frac{S-1}{S}\sigma^2_{\mathrm{sig}}$ gives
\begin{equation}
\mathrm{MSE}_{\mathrm{unaware}}
=
\frac{S-1}{S}\sigma^2_{\mathrm{sig}}
+
\sigma^2_{\mathrm{noise}}\left(1+\frac{1}{SQ}\right).
\label{eq:mse-unaware}
\end{equation}
The first term reflects the stimulus-dependent variation that the condition-unaware predictor cannot capture, and the remaining terms reflect noise in the test response and estimation noise in the training mean across stimuli.

Subtracting Eq.~\eqref{eq:mse-aware} from Eq.~\eqref{eq:mse-unaware} gives
\begin{equation}
\mathrm{MSE}_{\mathrm{unaware}}-\mathrm{MSE}_{\mathrm{aware}}
=
\frac{S-1}{S}\sigma^2_{\mathrm{sig}}
+
\frac{\sigma^2_{\mathrm{noise}}}{SQ}
-
\frac{\sigma^2_{\mathrm{noise}}}{Q}
=
\frac{S-1}{S}\left(\sigma^2_{\mathrm{sig}}-\frac{\sigma^2_{\mathrm{noise}}}{Q}\right).
\end{equation}
The condition-aware predictor therefore has a lower expected squared error if and only if
\begin{equation}
\frac{\sigma^2_{\mathrm{sig}}}{\sigma^2_{\mathrm{noise}}}
>
\frac{1}{Q}.
\label{eq:snr-condition}
\end{equation}
Equivalently, the signal variance must exceed $\sigma^2_{\mathrm{noise}}/Q$, the contribution of residual trial noise to the variance of the training means (Eq.~\eqref{eq:variance-decomposition}). With two training repetitions ($Q=2$), the signal variance must exceed half the single-trial noise variance for the empirical stimulus-specific mean to outperform the condition-unaware predictor in expectation.

This illustrates why a condition-unaware predictor can perform well on raw responses despite containing no information about stimulus identity. It also explains why the mean response estimated from a small number of repetitions is not necessarily an upper bound on the performance of an encoding model. A model that shares parameters across stimuli can reduce estimation noise and predict held-out responses more accurately than independently estimated stimulus means.

\subsubsection{Implications for explained variance}
The fraction of response variance that can be explained depends on the evaluation metric. The full-response coefficient of determination, $R^2_{\mathrm{full}}$, includes predictable differences in activity across neurons and time bins, even when those differences are shared across stimuli. In contrast, $R^2_{\mathrm{stim}}$ is computed after subtracting, separately for each neuron and time bin, the mean across stimuli from both the observed and the predicted responses, so it evaluates only the prediction of differences among stimuli.

To relate $R^2_{\mathrm{stim}}$ to the variance decomposition, we first consider a single neuron and time bin and, as before, omit the indices $n$ and $t$. Consider an ideal deterministic model that predicts the true mean response $\mu_s$, evaluated on a single test repetition $Y^{\mathrm{test}}_s=\mu_s+\epsilon^{\mathrm{test}}_s$. Before computing $R^2_{\mathrm{stim}}$, the mean across stimuli is subtracted from both the observed and the predicted responses. The centered observed response is
\begin{equation}
Y^{\mathrm{test}}_s-\overline Y^{\mathrm{test}}
=
\left(\mu_s-\overline{\mu}\right)
+
\left(\epsilon^{\mathrm{test}}_s-\overline\epsilon^{\,\mathrm{test}}\right),
\qquad
\overline Y^{\mathrm{test}}=\frac{1}{S}\sum_{s=1}^{S}Y^{\mathrm{test}}_s,
\qquad
\overline\epsilon^{\,\mathrm{test}}=\frac{1}{S}\sum_{s=1}^{S}\epsilon^{\mathrm{test}}_s,
\end{equation}
and the centered prediction is $\mu_s-\overline{\mu}$. The prediction error after centering is therefore $\epsilon^{\mathrm{test}}_s-\overline\epsilon^{\,\mathrm{test}}$, which differs from the raw error $\epsilon^{\mathrm{test}}_s$ because the observed mean across stimuli also contains trial noise. Because test noise is independent across stimuli,
\begin{equation}
\operatorname{Var}\!\left(\overline\epsilon^{\,\mathrm{test}}\right)
=
\frac{1}{S^2}\sum_{s=1}^{S}\sigma^2_{\mathrm{noise},s}
=
\frac{\sigma^2_{\mathrm{noise}}}{S}.
\end{equation}
Expanding the square and using the zero mean of the noise, the expected error sum of squares is
\begin{equation}
\begin{aligned}
\mathbb{E}\!\left[\sum_{s=1}^{S}\left(\epsilon^{\mathrm{test}}_s-\overline\epsilon^{\,\mathrm{test}}\right)^2\right]
&=
\sum_{s=1}^{S}\operatorname{Var}\!\left(\epsilon^{\mathrm{test}}_s\right)
-
S\operatorname{Var}\!\left(\overline\epsilon^{\,\mathrm{test}}\right)\\
&=
S\,\sigma^2_{\mathrm{noise}}-\sigma^2_{\mathrm{noise}}
=
(S-1)\,\sigma^2_{\mathrm{noise}}.
\end{aligned}
\end{equation}
With a single repetition per stimulus, the total sum of squares equals $(S-1)V$, so Eq.~\eqref{eq:variance-decomposition} with $R_s=1$ gives
\begin{equation}
\mathbb{E}\!\left[\sum_{s=1}^{S}\left(Y^{\mathrm{test}}_s-\overline Y^{\mathrm{test}}\right)^2\right]
=
(S-1)\left(\sigma^2_{\mathrm{sig}}+\sigma^2_{\mathrm{noise}}\right).
\end{equation}

Restoring the indices $n$ and $t$, the stimulus-dependent explained variance of a predictor $\widehat Y_{s,n,t}$ on the test repetition is
\begin{equation}
R^2_{\mathrm{stim}}
=
1-
\frac{
\sum_{n,t}\sum_{s=1}^{S}
\left[
\left(Y^{\mathrm{test}}_{s,n,t}-\overline Y^{\mathrm{test}}_{n,t}\right)
-
\left(\widehat Y_{s,n,t}-\overline{\widehat Y}_{n,t}\right)
\right]^2
}{
\sum_{n,t}\sum_{s=1}^{S}
\left(Y^{\mathrm{test}}_{s,n,t}-\overline Y^{\mathrm{test}}_{n,t}\right)^2
},
\label{eq:r2-stim}
\end{equation}
where $\overline{\widehat Y}_{n,t}=\frac{1}{S}\sum_s\widehat Y_{s,n,t}$ and the sums over $t$ run over time bins in the 0--450\,ms evaluation interval. For the ideal predictor, $\widehat Y_{s,n,t}=\mu_{s,n,t}$, the term in square brackets equals the centered test noise $\epsilon^{\mathrm{test}}_{s,n,t}-\overline\epsilon^{\,\mathrm{test}}_{n,t}$, so
\begin{equation}
\begin{aligned}
R^2_{\mathrm{stim,max}}
&=
1-
\frac{
\sum_{n,t}\sum_{s=1}^{S}
\left(\epsilon^{\mathrm{test}}_{s,n,t}-\overline\epsilon^{\,\mathrm{test}}_{n,t}\right)^2
}{
\sum_{n,t}\sum_{s=1}^{S}
\left(Y^{\mathrm{test}}_{s,n,t}-\overline Y^{\mathrm{test}}_{n,t}\right)^2
}\\
&\approx
1-
\frac{
\sum_{n,t}(S-1)\,\sigma^2_{\mathrm{noise},n,t}
}{
\sum_{n,t}(S-1)\left(\sigma^2_{\mathrm{sig},n,t}+\sigma^2_{\mathrm{noise},n,t}\right)
}\\
&=
1-
\frac{
\sum_{n,t}\sigma^2_{\mathrm{noise},n,t}
}{
\sum_{n,t}
\left(
\sigma^2_{\mathrm{sig},n,t}
+
\sigma^2_{\mathrm{noise},n,t}
\right)
}
=
\frac{x}{1+x},
\qquad
x=
\frac{
\sum_{n,t}\sigma^2_{\mathrm{sig},n,t}
}{
\sum_{n,t}\sigma^2_{\mathrm{noise},n,t}
}.
\end{aligned}
\label{eq:r2-stim-max}
\end{equation}
The quantity $x$ is the pooled counterpart of the signal-to-noise ratio in Eq.~\eqref{eq:snr-condition}. Because the approximation replaces a ratio of random sums of squares by the ratio of their expectations, Eq.~\eqref{eq:r2-stim-max} describes the expected stimulus-dependent explained variance of an ideal predictor rather than a strict finite-sample bound.

This relationship does not directly determine the noise-limited value of $R^2_{\mathrm{full}}$, because the latter also includes predictable variation in the mean responses across neurons and time bins.

\subsubsection{Empirical noise-ceiling estimates}
For the model comparisons, we used empirical noise-ceiling references computed with the same cross-validation folds and $R^2$ metrics as the encoding models. The lower reference predicted each held-out test response using the mean of the remaining training repetitions of the same stimulus, $\overline Y^{\mathrm{train}}_s$. When a single repetition of stimulus $s$ is held out, this is the condition-aware predictor described above with $Q=R_s-1$. The upper reference predicted each test response using the mean across all repetitions of that stimulus, $\overline{Y}_s$, including the test repetition. We computed both $R^2_{\mathrm{full}}$ and $R^2_{\mathrm{stim}}$ for these predictions and averaged the resulting scores across folds.

Following the derivation of Eq.~\eqref{eq:mse-aware}, the expected squared errors of the two references for stimulus $s$ are
\begin{equation}
\mathbb{E}\!\left[\left(Y^{\mathrm{test}}_s-\overline Y^{\mathrm{train}}_s\right)^2\right]
=
\sigma^2_{\mathrm{noise},s}\,\frac{R_s}{R_s-1},
\qquad
\mathbb{E}\!\left[\left(Y^{\mathrm{test}}_s-\overline{Y}_s\right)^2\right]
=
\sigma^2_{\mathrm{noise},s}\,\frac{R_s-1}{R_s},
\end{equation}
where the second expression is smaller because the test repetition contributes a fraction $1/R_s$ of its own prediction. These errors bracket the expected squared error $\sigma^2_{\mathrm{noise},s}$ of an ideal predictor of $\mu_s$.

The lower reference reflects the predictive accuracy of independently estimated stimulus means, including estimation noise from the training repetitions. It is therefore not a strict lower bound on encoding-model performance: as shown above, a model that shares parameters across stimuli can predict held-out responses more accurately than independently estimated stimulus means. Conversely, the upper reference is optimistic because the test repetition contributes to its own prediction. These two estimates define the empirical noise-ceiling bands shown in the figures and should be interpreted as performance references rather than theoretical bounds.

\subsection{Encoding model performance on stimulus-dependent responses}
\label{supp:stfem_r2_stim}

To assess whether the relative predictive advantages of the encoding models reflected their ability to capture differences in responses among stimuli, rather than stimulus-independent response structure, we additionally evaluated model performance using $R^2_{\mathrm{stim}}$ (Methods~\ref{method:stfem_cross_validation}; Supplementary Fig.~\ref{fig:stfem_r2_stim}).

Consistent with the results obtained using $R^2_{\mathrm{full}}$, analyses restricted to stimulus-dependent response variance similarly favored encoding object identity in population patterns (nP\_tO $\rightarrow$ nPO\_tO) and front--back position in temporal profiles (nO\_t $\rightarrow$ nO\_tP; all $p_{\mathrm{Holm}}\leq .022$). However, allowing object-specific population patterns to additionally depend on front--back position did not significantly improve prediction (nO\_tP $\rightarrow$ nPO\_tP; all $p_{\mathrm{Holm}}=1.0$).

\subsection{Consistency and individual differences in V4 across monkeys}

To assess the consistency of the pooled V4 results, we repeated the analyses separately for the V4 populations recorded in M1 and M2 (12 sessions each; \figurename~\ref{fig:supp_fig_separate_v4}). Both populations showed stronger same-time decoding of front- than back-object identity over sustained post-stimulus intervals (both cluster-corrected, $p=.001$), with broadly similar cross-temporal generalization patterns (\figurename~\ref{fig:supp_fig_separate_v4}a).

Cross-decoding revealed some small differences between the two V4 populations (\figurename~\ref{fig:supp_fig_separate_v4}b). Both isolated-object-trained and fragment-trained decoders generalized to occluded back objects significantly above chance in both monkeys (all cluster-corrected, $p=.001$). However, the advantage of fragment-trained over isolated-object-trained decoding observed in pooled V4 was significant only in M2 (110--170 ms, $p_{\mathrm{corrected}}=.004$), with no significant difference in M1. This contrasts with the more sustained fragment-trained decoding advantage observed in TEO1 (Fig.~\ref{fig:cross_decode}a). The one-versus-rest decoding results were consistent across monkeys. Both V4 populations showed the same ordering of isolated-object detector AUROC: highest for the front object, followed by matched object fragments, and lowest for the occluded back object. All three pairwise differences were significant in each monkey ($p_{\mathrm{corrected}}\le .014$). In particular, fragment AUROC significantly exceeded back-object AUROC in M1 (40--290 ms) and M2 (90--180 ms and 260--340 ms), demonstrating that the reduction in back-object decodability beyond the loss of visible image information was present in both animals independently.

The representational geometries of the two V4 populations were broadly similar (\figurename~\ref{fig:supp_fig_separate_v4}c). All nine unique representational distances were significantly greater than zero in both monkeys (all $p_{\mathrm{Holm}}=.0022$). We tested the two predictions of whole-object alignment separately in each monkey: whether fragments were closer to isolated back objects (green) than to occlusion stimuli (blue), and whether occlusion stimuli were closer to isolated back objects (orange) than to matched fragments (blue). Of these four comparisons, only the latter was significant in M1 ($p_{\mathrm{Holm}}=.027$); neither prediction was supported in M2. Thus, despite this exception in M1, neither prediction was consistently supported across the two V4 populations, in contrast to TEO1, where one prediction was supported, and TEO2, where both were supported (Fig.\ref{fig:mds}a). Model-based variance partitioning showed similar patterns in the two V4 populations, with the retinotopic component making a much greater unique contribution than the object-presence component in both monkeys (\figurename~\ref{fig:supp_fig_separate_v4}c). Importantly, although V4 sessions were pooled for visualization in the main figure, all statistical comparisons between V4 and TEO were performed within monkey, using simultaneously recorded V4 and TEO1 in M1 or V4 and TEO2 in M2 (Fig.\ref{fig:mds}b). These comparisons revealed reduced retinotopic contributions in both TEO populations relative to V4, with a greater contribution of object-presence information in TEO2 and a transient increase in TEO1.

The space-time factorized encoding models showed broadly similar performance patterns in the two V4 populations (\figurename~\ref{fig:supp_fig_separate_v4}d). The position-dependent object-tuning model (nPO\_tP) achieved the highest mean cross-validated $R^2$ in both M1 ($R^2=.467$) and M2 ($R^2=.372$), significantly outperforming all nine alternative models in M1 and eight models in M2 (all significant $p_{\mathrm{Holm}}\leq .031$). Key findings were consistent across monkeys: encoding object identity in population patterns improved prediction (nP\_tO $\rightarrow$ nPO\_tO), as did allowing separate temporal profiles for front and back objects (nO\_t $\rightarrow$ nO\_tP) and allowing object-specific population patterns to depend on front--back position (nO\_tP $\rightarrow$ nPO\_tP; all $p_{\mathrm{Holm}}=.022$). Increasing stimulus specificity in the neural or temporal modes did not improve prediction in either monkey. Thus, the two V4 populations showed consistent preferences for position-dependent object-specific population patterns scaled by position-specific temporal profiles.

\subsection{BLT model training}
\subsubsection{Category selection}
\label{supp:dnn_category_selection}
We excluded six MS COCO categories whose exemplars were either visually mismatched to the corresponding object used in the experimental stimuli or unsuitable as isolable foreground objects: banana, bowl, cup, vase, dining table and person. The cup, vase and banana categories contained substantial within-category variation, rendering category membership poorly diagnostic of visual form. The dining table category routinely contains multiple co-occurrent objects from other categories; the COCO bowl category was dominated by ceramic bowls and did not match the stainless-steel pet bowl in the experimental stimulus set; and the person category did not distinguish the human face and human hand categories used experimentally. We then added eight categories chosen to match the experimental stimulus set: banana, watermelon, bowl, mug, human face, monkey face, human hand and monkey hand, and segmented the instances accordingly. The final training taxonomy therefore contained 82 categories, comprising 74 retained COCO categories and eight experiment-matched categories.

\subsubsection{Synthetic image generation}
\label{supp:dnn_image_generation}
\textbf{Object size.} Each object was rescaled so that it covered about the same area as a square whose side was 50--60\% of the image width (sampled uniformly for each object). For elongated objects, such as a banana, matching pixel area alone would make the object very long. We therefore measured an object's size as the larger of its pixel area and one third of the squared distance between its two farthest points.

\textbf{Object position.} A shared center point was sampled uniformly within the central 40\% of the image along each axis. The two objects were placed symmetrically around this point. The offset between their centers was drawn independently along the horizontal and vertical axes from a zero-mean Gaussian distribution with a standard deviation of 15\% of the image width, and each object was shifted by half of this offset in opposite directions.

\subsubsection{Image preprocessing and augmentation}
\label{supp:dnn_preprocessing}

All images were resized to $96\times96$ pixels and normalized using channel-wise means ($R: 0.440, G: 0.414, B: 0.393$) and standard deviations ($R: 0.216, G: 0.205, B: 0.209$) computed over the generated training set. Training images were augmented using random affine transformations, including rotations within $\pm30^\circ$ and isotropic scaling by factors ranging from 0.9 to 1.1, with the image-specific background color used as the fill value, followed by random horizontal flipping ($p=0.5$). Validation and test images were resized and normalized without augmentation.

\subsubsection{Model variants}
\label{supp:dnn_variants}
Two sets of parameter-matched variants were trained for BL, BT, and BR, treating BLT as the reference. The first set of variants increased the number of feature maps while retaining the kernel size of 5. In the second set of variants, the number of channels was held fixed but the convolutional kernel size was increased: BL and BT used kernel size 7, whereas BR used kernel size 11. These variants allowed us to test whether differences between architectures were attributable to recurrent connectivity rather than parameter count. The exact per-layer parameter breakdown for all variants is provided in \tablename~\ref{tab:supp_recurrent_cnn_architecture_performance}.

\clearpage

\begin{figure}[H]
\centering
\makebox[\linewidth][c]{\includegraphics[]{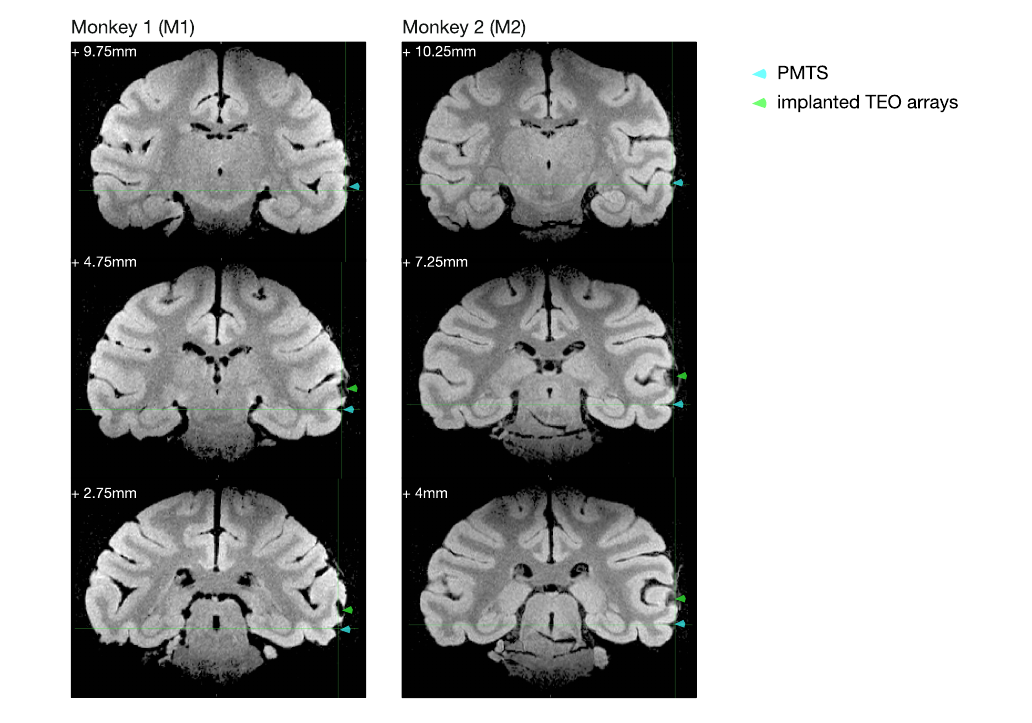}}
\caption{\footnotesize\textbf{Anatomical localization of the TEO recording sites.} Coronal MRI slices showing PMTS and the TEO electrode array location for M1 and M2. 
For each monkey, the top, middle, and bottom slices show the anterior tip of the PMTS, the anterior edge of the array, and the posterior edge of the array, respectively. White numbers indicate anteroposterior coordinates relative to the interaural line, with positive values indicating anterior positions. Cyan and green arrows indicate the PMTS and electrode arrays, respectively.}
\label{fig:mri_slices}
\end{figure}

\begin{figure}[H]
\centering
\makebox[\linewidth][c]{\includegraphics[]{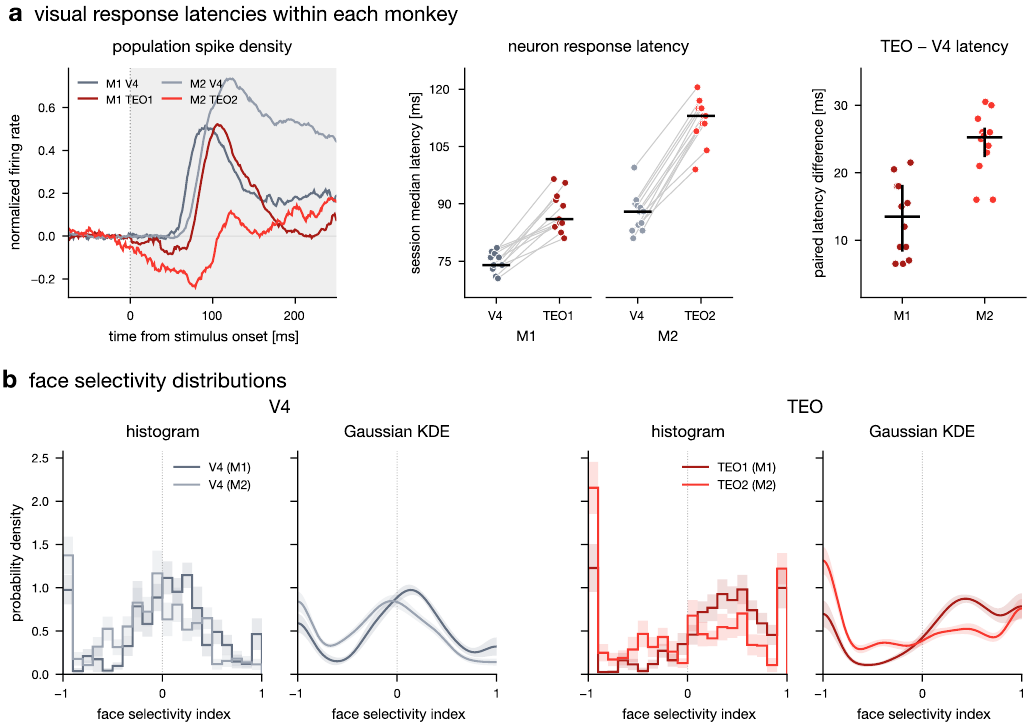}}
\caption{\footnotesize\textbf{Visual response latency and functional characterization of the recording sites.}
\textbf{a,} Visual response latencies. Left, population spike-density functions for V4 and TEO in each monkey, obtained using an excitatory-postsynaptic-potential-like \citep{thompson_perceptual_1996, marino_linking_2015} and normalized to each neuron's baseline-to-peak response amplitude before averaging within sessions. Lines show the median across recording sessions. Gray shading indicates the stimulus presentation period (0--250 ms). Middle, session-median neuronal response latencies for the simultaneously recorded V4 and TEO populations in M1 and M2. Response latency was defined as the first rising threshold crossing at 50\% of the baseline-to-peak response amplitude \citep{zamarashkina_timing_2020}. Dots indicate individual sessions, connected lines indicate paired recordings, and black horizontal bars indicate medians across sessions. Right, within-session differences between median TEO and V4 response latencies. Positive values indicate later responses in TEO. Black horizontal bars indicate medians, and vertical bars indicate interquartile ranges.
\textbf{b,} Distributions of face selectivity indices computed from baseline-subtracted responses to two isolated face images (human and monkey faces) and six non-face images, measured over a 40-ms window beginning at each neuron's estimated response onset \citep{issa_precedence_2012}. Histograms and Gaussian kernel density estimates compare the V4 populations from M1 and M2 (left) and the TEO1 and TEO2 populations (right). Each curve represents the mean of session-wise probability densities, with sessions weighted equally. Shading indicates the pointwise standard error across sessions. Positive values indicate stronger net responses to face images, and negative values indicate stronger net responses to non-face images.
}
\label{fig:latency_and_functional_characterization}
\end{figure}

\begin{figure}[H]
\centering
\makebox[\linewidth][c]{\includegraphics[]{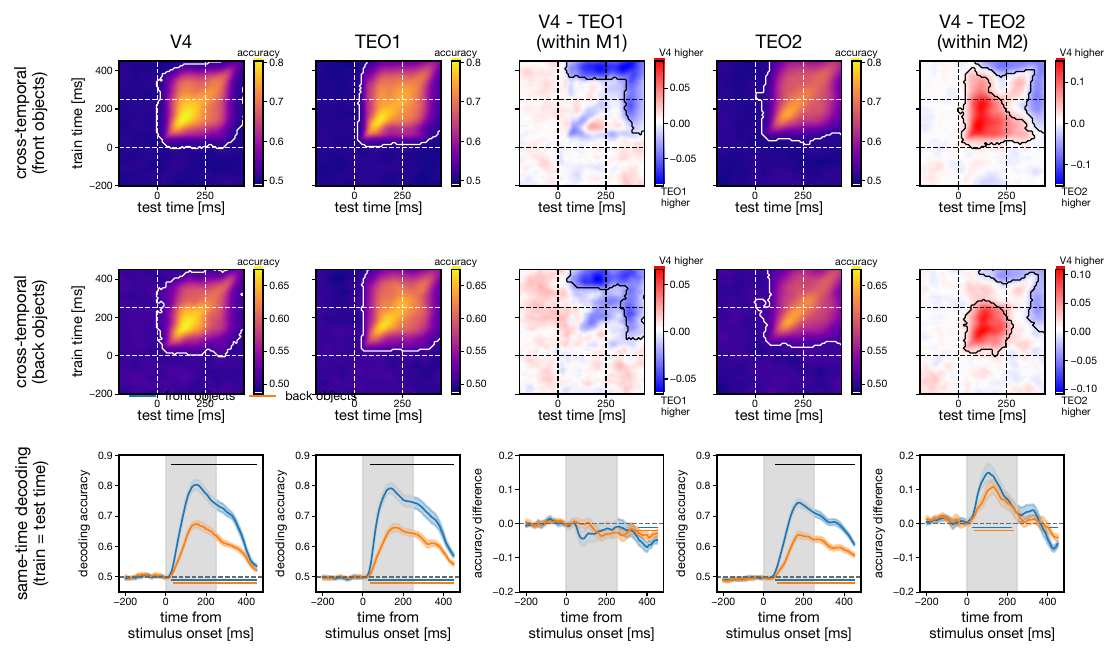}}
\caption{\footnotesize\textbf{Cross-temporal decoding of front and back objects using support vector machine classifiers.}
The analysis is identical to that shown in Fig.~\ref{fig:temporal_generalization}, except that decoding was performed using support vector machine (SVM) classifiers instead of Fisher's linear discriminant classifiers. Linear SVMs ($C=10^{-4}$) used inverse-frequency class weights so that both classes contributed equally regardless of trial counts. Columns show V4, TEO1, and TEO2 decoding results and the corresponding paired V4--TEO difference maps. Row 1 shows same-time decoding accuracy for front and back objects, and rows 2 and 3 show GAT matrices for front- and back-object decoding, respectively. Neuron-count matching, cross-validation, averaging, plotting conventions, and cluster-based statistical testing are the same as in Fig.~\ref{fig:temporal_generalization}.}
\label{fig:ctd_svm}
\end{figure}

\begin{figure}[H]
\centering
\makebox[\linewidth][c]{\includegraphics[width=0.93\linewidth]{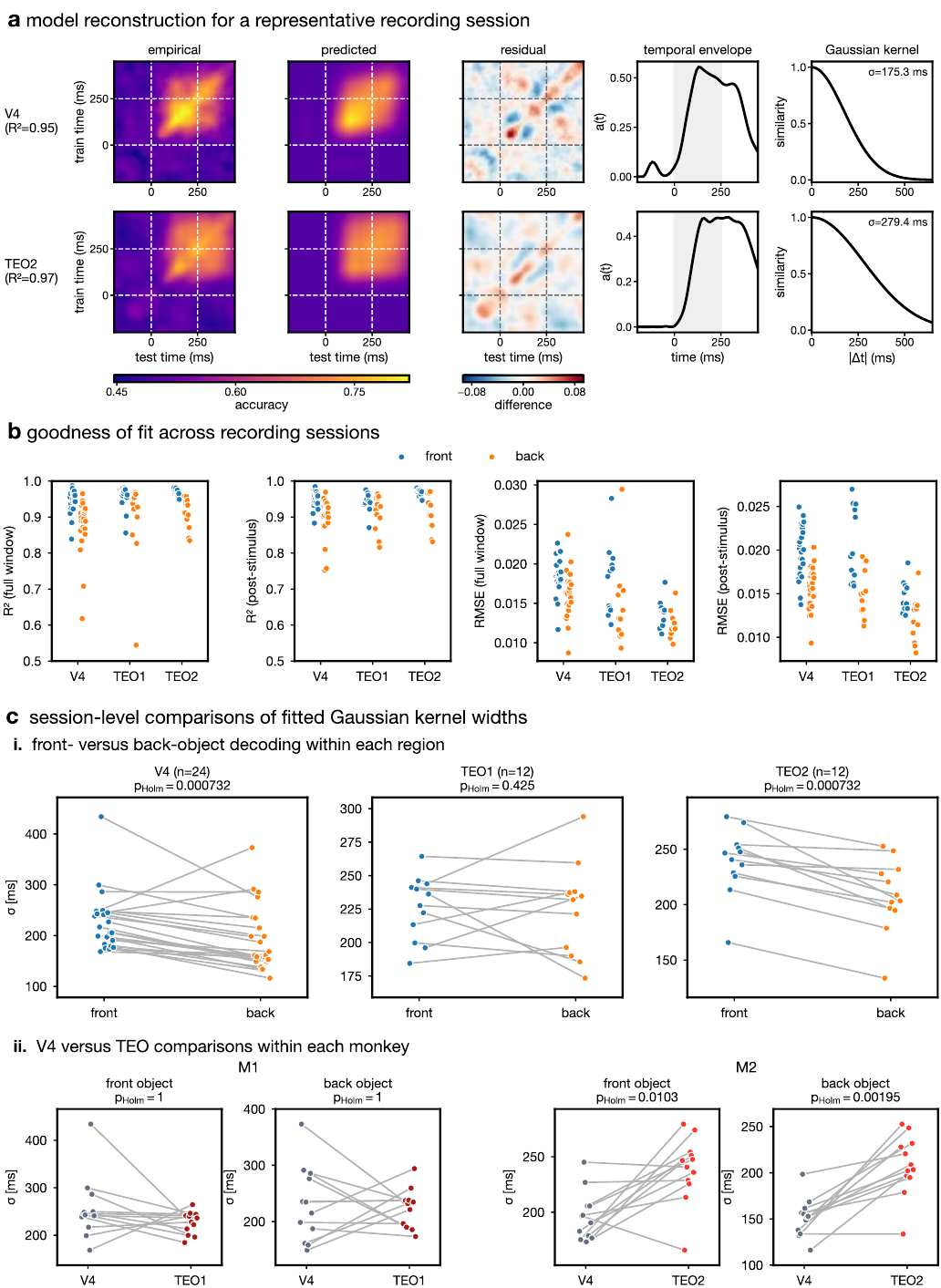}}
\caption{\footnotesize
\textbf{Model reconstruction, goodness of fit, and estimated temporal generalization widths.}
\textbf{a,} Representative fits of the semi-parametric Gaussian-kernel model to front-object GAT matrices from simultaneously recorded V4 and TEO2 in monkey M2. From left to right, columns show the empirical GAT matrices, model predictions, residual differences (empirical minus predicted), fitted temporal envelopes, and Gaussian temporal-similarity kernels. The temporal envelope $a(t)$ describes changes in the strength of decodable information, whereas the Gaussian kernel characterizes how generalization decreases with increasing train--test temporal separation. The model captures the broad off-diagonal generalization structure, while finer features including some near-diagonal deviations remain in the residuals. The model was designed to characterize broad temporal generalization rather than explicitly capture these additional time-specific features. The coefficient of determination ($R^2$) and fitted kernel width ($\sigma$) are indicated for each region. Dashed lines in GAT matrices indicate stimulus onset and offset, and gray shading marks the stimulus-presentation period in the temporal envelope plots. Thin gray curves show the fitted temporal envelopes and Gaussian kernels from all 36 optimization starts, while black curves indicate the selected best-fitting solutions. The curves are nearly indistinguishable, demonstrating high agreement across initializations.
\textbf{b,} Goodness of fit across recording sessions, measured by $R^2$ and root-mean-square error (RMSE) over the full fitting window ($-200$ to 450 ms) and the post-stimulus window (0--450 ms). Each point represents a session-level fit for front- or back-object decoding. Post-stimulus fit metrics were calculated using the parameters fitted to the full temporal window, without refitting.
\textbf{c,} Session-level comparisons of fitted Gaussian kernel widths ($\sigma$). Upper panels compare front- and back-object decoding within each region (V4, TEO1, and TEO2). Lower panels compare V4 with TEO1 in monkey M1 and V4 with TEO2 in monkey M2, separately for front- and back-object decoding. In all comparisons, estimates were paired within the same recording session, either between front- and back-object decoding in the same region or between simultaneously recorded regions for the same decoding condition (front or back). Lines connect paired estimates from the same recording session. Statistical comparisons were performed using one-sided Wilcoxon signed-rank tests with Holm correction for multiple comparisons within each analysis family. Holm-corrected $p$ values are indicated above the panels (Supplementary Table~\ref{tab:supp_session_wilcoxon}).
}
\label{fig:ctg_model_fits}
\end{figure}

\begin{figure}[H]
\centering
\makebox[\linewidth][c]{\includegraphics[]{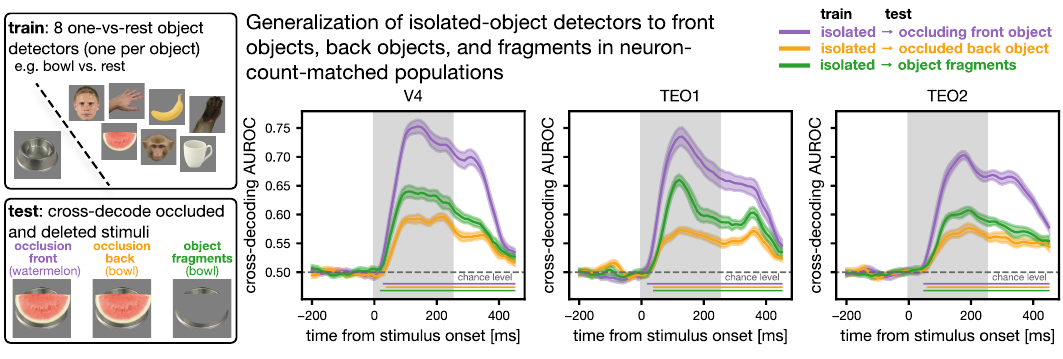}}
\caption{\footnotesize\textbf{Generalization of isolated-object detectors to front objects, back objects, and fragments in neuron-count-matched populations.}
The analysis is identical to that shown in Fig.~\ref{fig:cross_decode}b, except that within each recording session the larger of the two simultaneously recorded neuron populations was subsampled without replacement to the neuron count of the other region, with AUROC averaged over 100 independent subsamples. Significant cluster windows for pairwise differences between conditions within each region are reported in Supplementary Table~\ref{tab:supp_cluster_stats} rather than marked on the traces.}
\label{fig:fig3b_supplement}
\end{figure}

\begin{figure}[H]
\centering
\includegraphics[width=\linewidth]{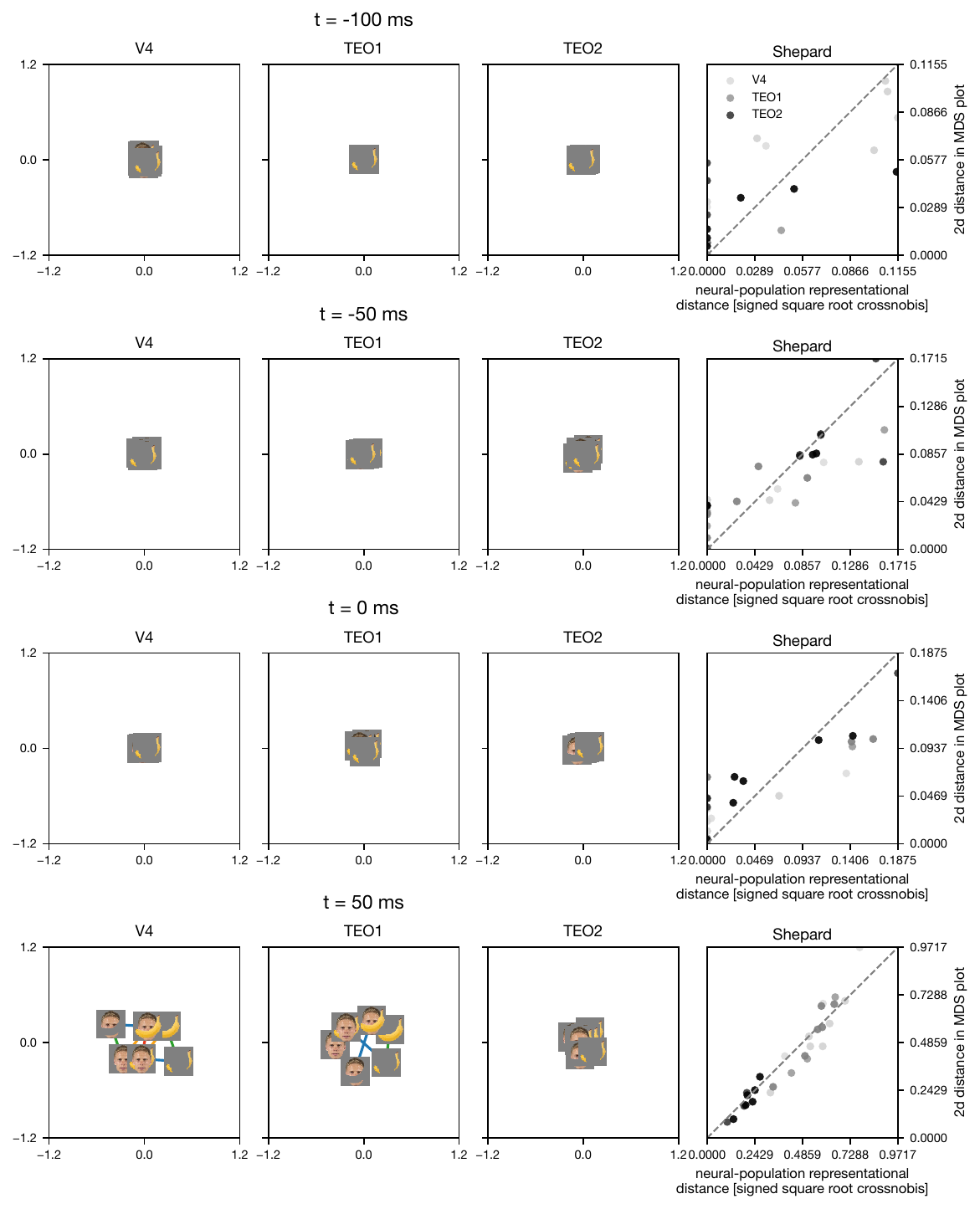}
\caption{\footnotesize
\textbf{Representational geometry of isolated objects, occluded objects, and object fragments across time.}
Two-dimensional MDS embeddings of the averaged RDMs are shown every 50~ms from $-100$ to $450$~ms for V4, TEO1, and TEO2. All plotting conventions, stimulus icons, and highlighted pairwise distances are the same as in Fig.~\ref{fig:mds}a.
}
\label{fig:mds_timecourse}
\end{figure}

\begin{figure}[H]
\ContinuedFloat
\centering
\includegraphics[width=\linewidth]{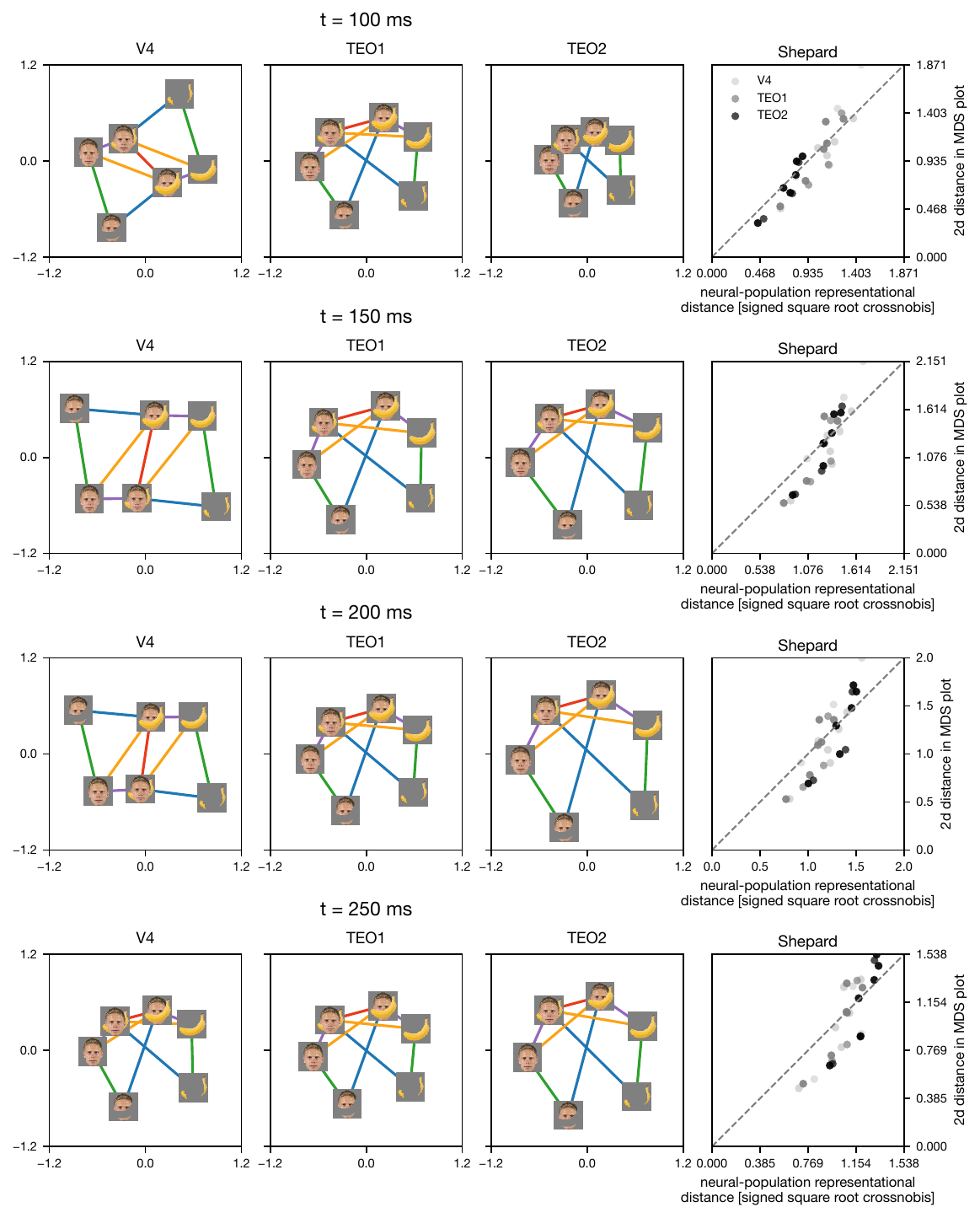}
\caption{\footnotesize
\textbf{Representational geometry of isolated objects, occluded objects, and object fragments across time (continued).}
}
\end{figure}

\begin{figure}[H]
\ContinuedFloat
\centering
\includegraphics[width=\linewidth]{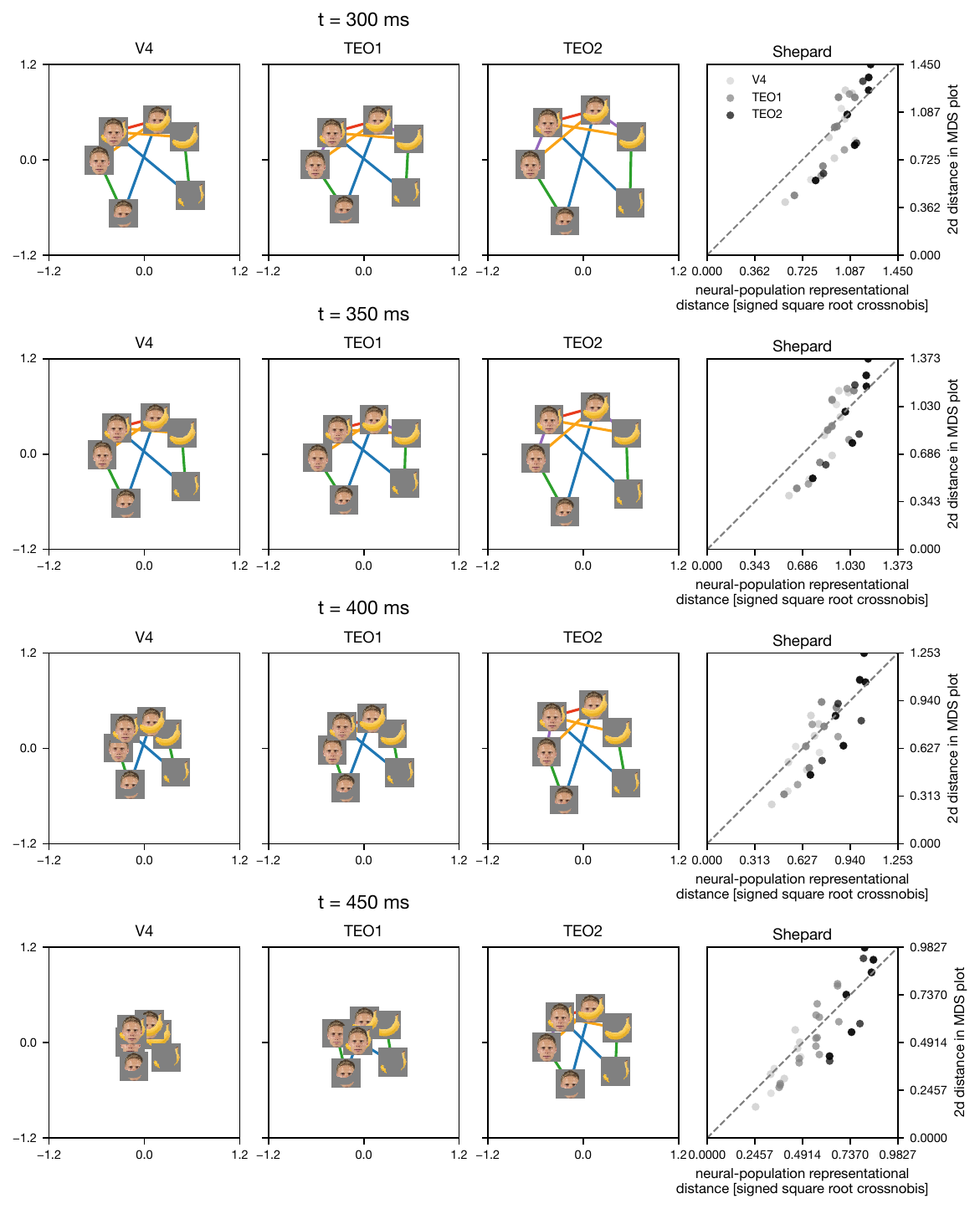}
\caption{\footnotesize
\textbf{Representational geometry of isolated objects, occluded objects, and object fragments across time (continued).}
}
\end{figure}

\begin{figure}[H]
\centering
\includegraphics[width=\linewidth]{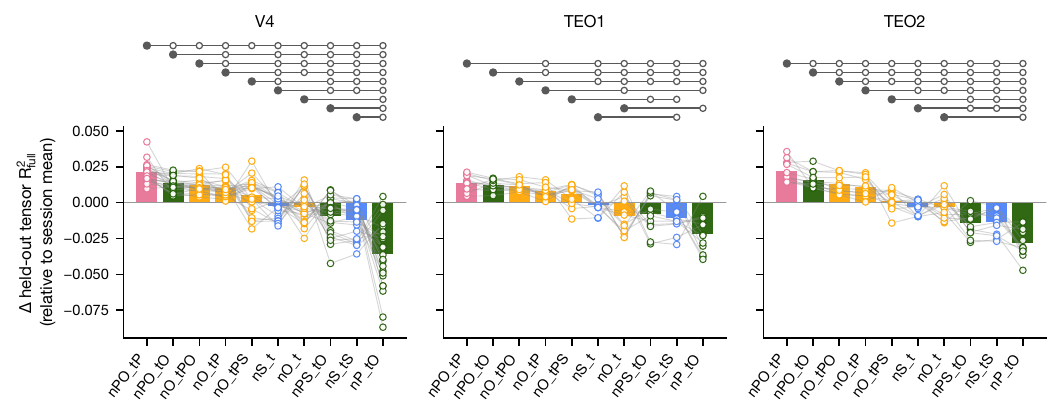}
\caption{\footnotesize
\textbf{Relative predictive performance of the space-time factorized encoding models.} To visualize differences in predictive performance among models, we subtracted the mean cross-validated $R^2_{\mathrm{full}}$ across all ten models within each recording session and region from each model's score. Positive and negative values indicate performance above and below the ten-model average for that recording, respectively. Bars show the mean session-centered scores across recordings; open circles show individual recordings, with gray lines connecting scores from the same recording. Horizontal annotations indicate significant paired comparisons: the model marked by a filled circle significantly outperformed each model marked by an open circle on the same line. Statistical tests were performed on the original, uncentered scores (two-sided exact Wilcoxon signed-rank tests, Holm-corrected across all 45 model pairs within each region, $p_{\mathrm{Holm}}<.05$).}
\label{fig:stfem_r2_full_delta}
\end{figure}

\begin{figure}[H]
\centering
\includegraphics[width=\linewidth]{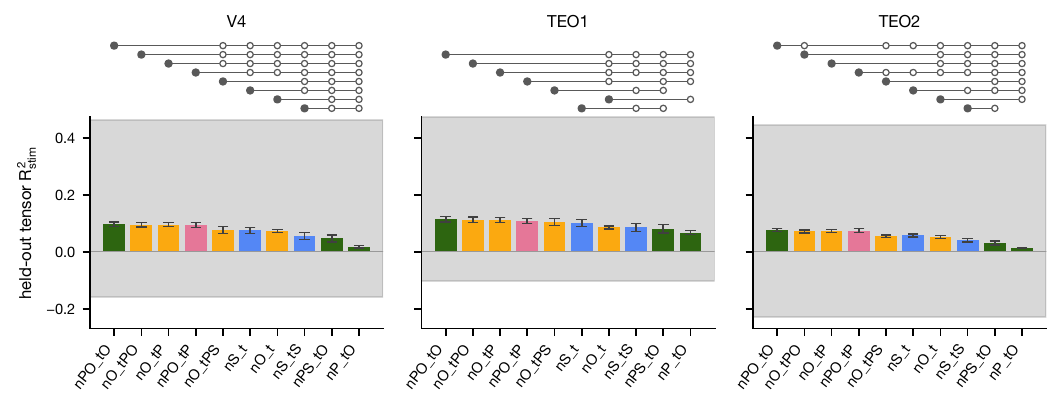}
\caption{\footnotesize
\textbf{Stimulus-dependent variance explained by the encoding models.}
Cross-validated stimulus-dependent $R^2$ ($R^2_{\mathrm{stim}}$) for the ten encoding models in V4, TEO1, and TEO2 (\textit{Methods}~\ref{method:stfem_cross_validation}). Predicted and held-out responses were independently centered across stimuli for each neuron and time point before computing $R^2$ across stimuli, neurons, and time bins (0--450 ms). Scores were averaged across leave-one-repetition-out folds. Plotting conventions and statistical annotations are as in Fig.~\ref{fig:stFEMs}b.
}
\label{fig:stfem_r2_stim}
\end{figure}

\begin{figure}[H]
\centering
\includegraphics[width=\linewidth]{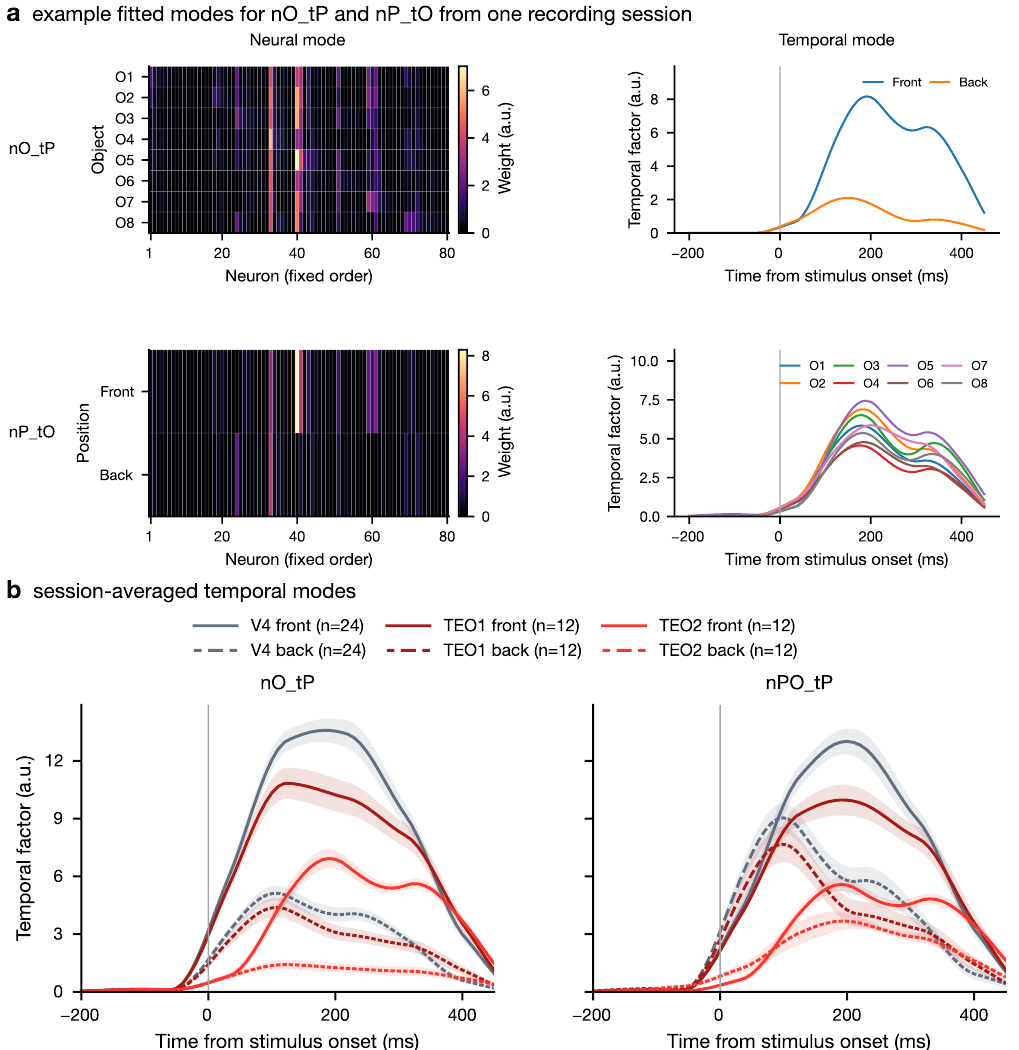}
\caption{\footnotesize
\textbf{Fitted neural and temporal modes of the space-time factorized encoding models.}
\textbf{a}, Example fitted neural and temporal modes for nO\_tP and nP\_tO from one TEO2 recording session. Heatmaps show the neural-mode weights across neurons for each object or front–back position. Curves show the corresponding temporal profiles. \textbf{b,} Session-averaged front- and back-object temporal profiles for nO\_tP and nPO\_tP in V4, TEO1, and TEO2. Solid and dashed lines indicate front and back positions, respectively. Curves show mean $\pm$ SEM across sessions after averaging the fitted profiles across cross-validation folds within each session. Neural factors were normalized to unit root-mean-square magnitude within each independently scalable component, with corresponding rescaling of temporal factors. Temporal amplitudes are therefore expressed in arbitrary units.
}
\label{fig:stfem_modes}
\end{figure}

\begin{figure}[H]
\centering
\includegraphics[width=\linewidth]{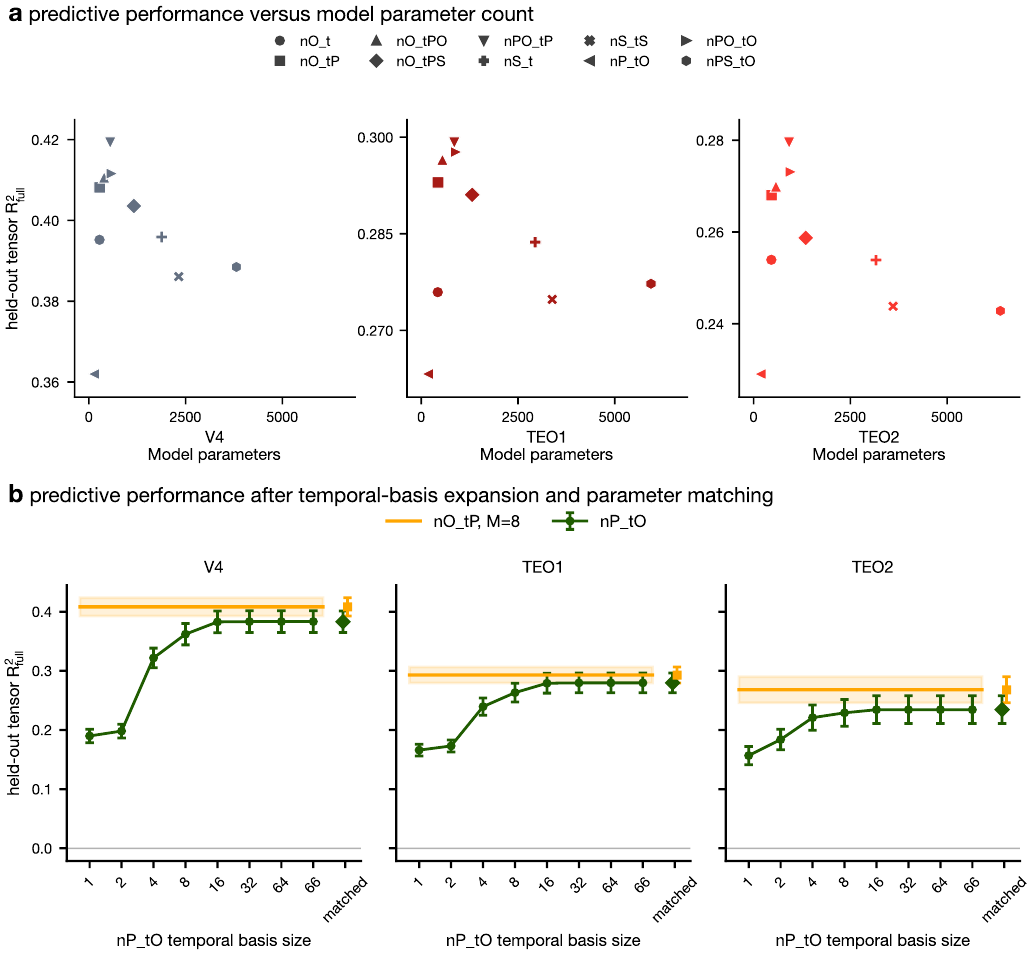}
\caption{\footnotesize
\textbf{Model complexity and held-out predictive performance.} 
\textbf{a,} Mean held-out $R^2_{\mathrm{full}}$ plotted against mean parameter count for ten factorized encoding models. Each point represents one model, with both coordinates averaged across recording sessions within each ROI. Marker shapes identify models; colors indicate V4, TEO1, and TEO2. Parameter counts include neuronal and temporal mode parameters.
\textbf{b,} Performance of nP\_tO (green) as its temporal basis size increases through $M=1,2,4,8,16,32,64,66$, compared with nO\_tP (orange) using eight temporal bases. The maximum basis size, $M=66$, equals the number of sampled time points. Points and error bars show mean $\pm$ SEM across sessions; the orange line and shading show the reference mean $\pm$ SEM. At "matched", green diamonds show nP\_tO with a session-specific basis size chosen to match or slightly exceed the parameter count of nO\_tP. Orange squares show the eight-basis nO\_tP model evaluated on the same sessions, restricted to those for which matching is feasible. Increasing temporal flexibility initially improves nP\_tO performance, followed by a plateau; parameter matching does not eliminate the observed mean performance gap.
}
\label{fig:stfem_complexity_analysis}
\end{figure}

\begin{figure}[H]
\centering
\includegraphics[width=\linewidth]{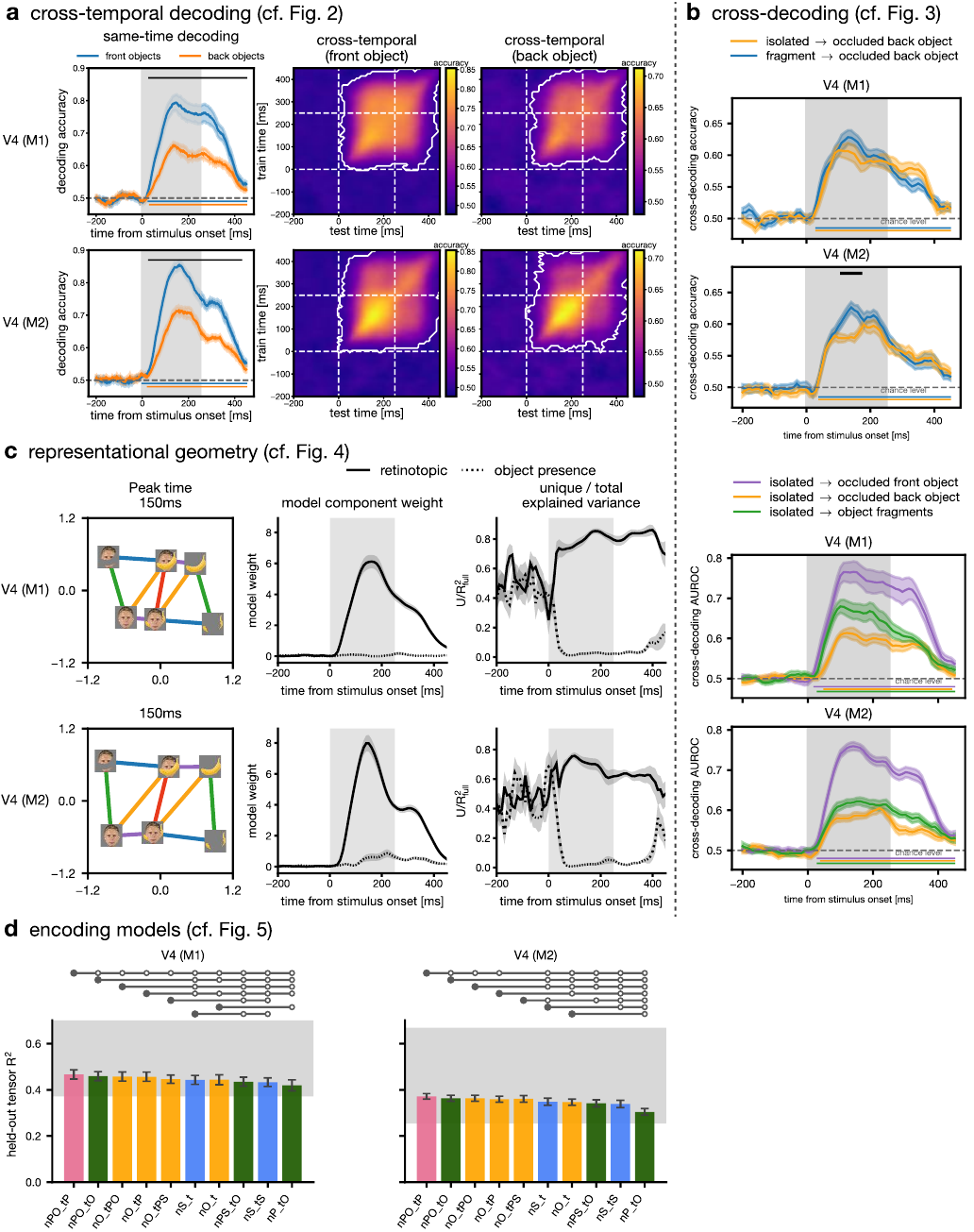}
\caption{\footnotesize
\textbf{Comparison of V4 results between the two monkeys.} Analyses corresponding to Figs.~\ref{fig:temporal_generalization}--~\ref{fig:stFEMs}, performed separately for V4 in monkeys M1 and M2 (12 sessions each), rather than pooling sessions across monkeys.
\textbf{a,} Same-time and cross-temporal decoding of front- and back-object identity (corresponding to Fig.~\ref{fig:temporal_generalization}).
\textbf{b,} Cross-decoding accuracy (top) and one-versus-rest AUROC (bottom) for object identity (corresponding to Fig.~\ref{fig:cross_decode}).
\textbf{c,} Representational geometry and model-based variance partitioning (corresponding to Fig.~\ref{fig:mds}). Each row shows the V4 results from one monkey (M1, top; M2, bottom). Columns show the MDS embeddings at peak representational dissimilarity, fitted weights of the retinotopic and object-presence model components, and their unique contributions to the total explained variance, respectively.
\textbf{d,} Cross-validated variance explained by space-time factorized encoding models (corresponding to Fig.~\ref{fig:stFEMs}).
Plotting conventions and statistical tests are as described in the corresponding main figure captions.
}
\label{fig:supp_fig_separate_v4}
\end{figure}

\begin{figure}[H]
\centering
\includegraphics[width=\linewidth]{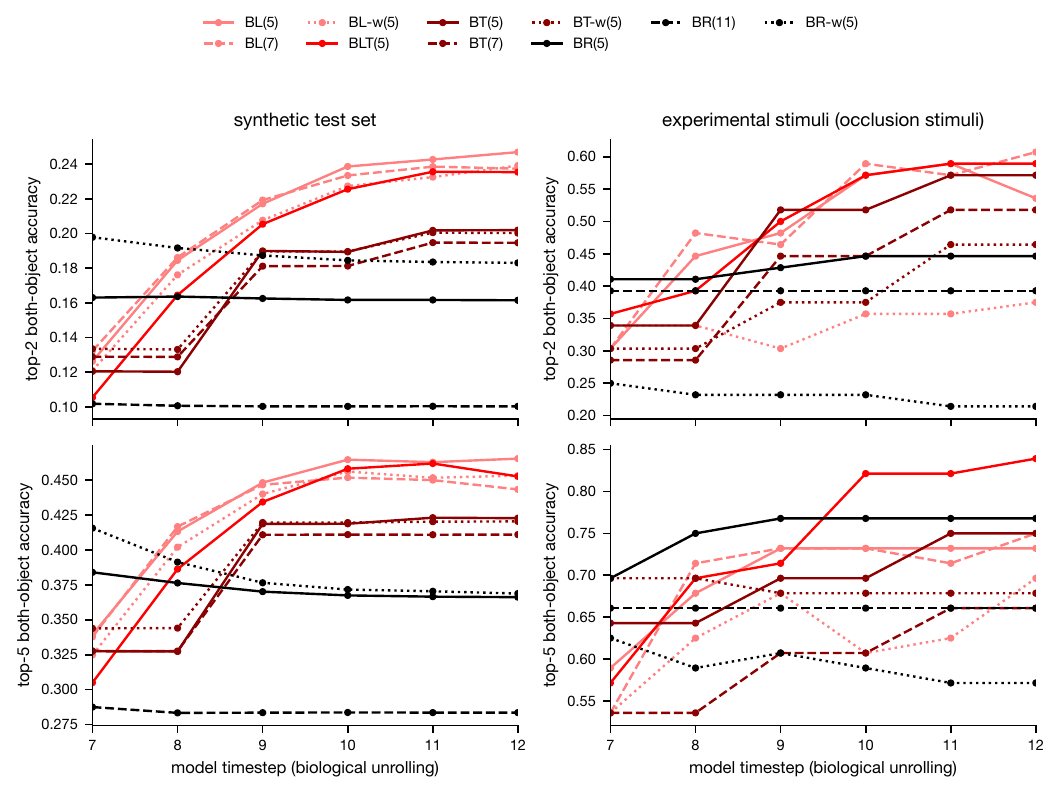}
\caption{\footnotesize
\textbf{Object recognition performance of recurrent convolutional networks.}
Models were trained to recognize both objects in synthetic occlusion images (see Fig.~\ref{fig:dnn}a for example images) using a multi-label classification objective. Each model produced 82 category logits, independently transformed by a sigmoid function, and was trained using focal binary cross-entropy against a target vector with two positive entries corresponding to the front and back object categories. Both-object recognition accuracy is shown across model timesteps on the held-out synthetic test set (20,000 images; left) and the 56 experimental occlusion stimuli (right). The upper and lower panels show top-2 and top-5 accuracy, respectively, defined as the proportion of images for which both ground-truth object categories were among the two or five highest-scoring category predictions. Models were biologically unrolled, such that bottom-up signals propagated through successive convolutional layers over discrete timesteps, with lateral and top-down connections drawing on activity from the preceding timestep. The six convolutional layers were activated sequentially, and classification readouts were evaluated from timestep 7 onward, when all layers had received bottom-up input. Subsequent timesteps reflected additional recurrent processing. Colors distinguish recurrent architecture families, and line styles distinguish the base, wider (``-w'') and larger-kernel variants. Numbers in parentheses indicate convolutional kernel size. Each panel has an independently scaled vertical axis.
}
\label{fig:supp_dnn_recognition}
\end{figure}

\begin{figure}[H]
\centering
\includegraphics[width=\linewidth]{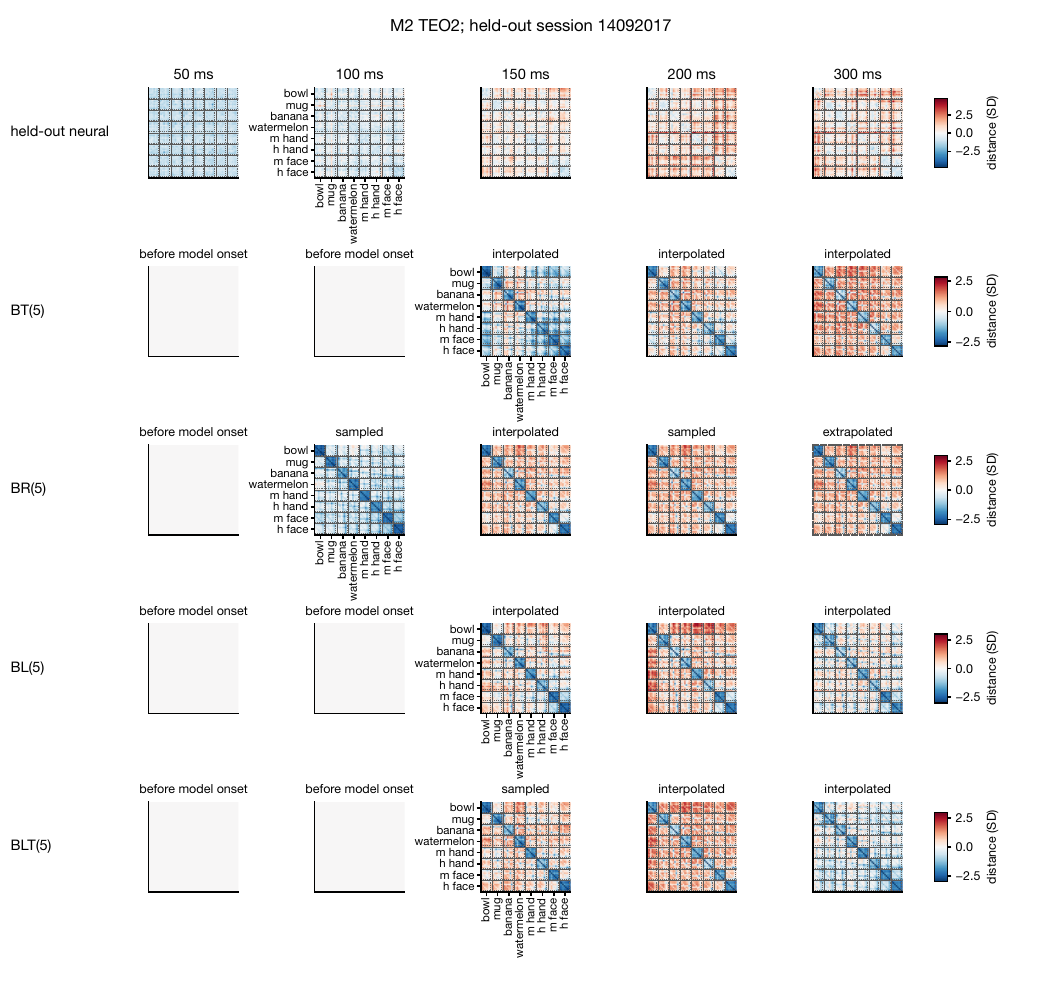}
\caption{\footnotesize
\textbf{Neural and model representational dynamics in an example held-out recording session.}
Representational dissimilarity matrices (RDMs) from 50--300\,ms (at 50-ms interval) are shown for neural responses in TEO2 (top row) and the corresponding predictions of four recurrent CNNs (BT(5), BR(5), BL(5), and BLT(5)). Each model's layer assignment and temporal parameters were fitted using Pearson correlation as the measure of RDM similarity, with the session shown here held out from fitting. The example was selected as the recording session and region yielding the highest held-out Pearson correlation for BL(5) across both monkeys and recorded regions.
Neural dissimilarities were quantified using crossnobis distances and model dissimilarities using squared Euclidean distances. Each RDM comprises 64 stimuli, grouped by front-object identity, with each group containing seven occlusion stimuli and the corresponding isolated object.
For visualization, dissimilarities were standardized separately for each row using the mean and standard deviation of all off-diagonal entries pooled across the displayed time points, excluding time points preceding the fitted model onset. Color limits are shared across time points within each row but differ across rows. Uniform white matrices indicate time points preceding the fitted model onset, when no representational geometry is predicted. Model RDMs were linearly interpolated between model timesteps and extrapolated beyond the final timestep where indicated.
}
\label{fig:supp_dnn_rdm}
\end{figure}

\begin{figure}[H]
\centering
\includegraphics[width=\linewidth]{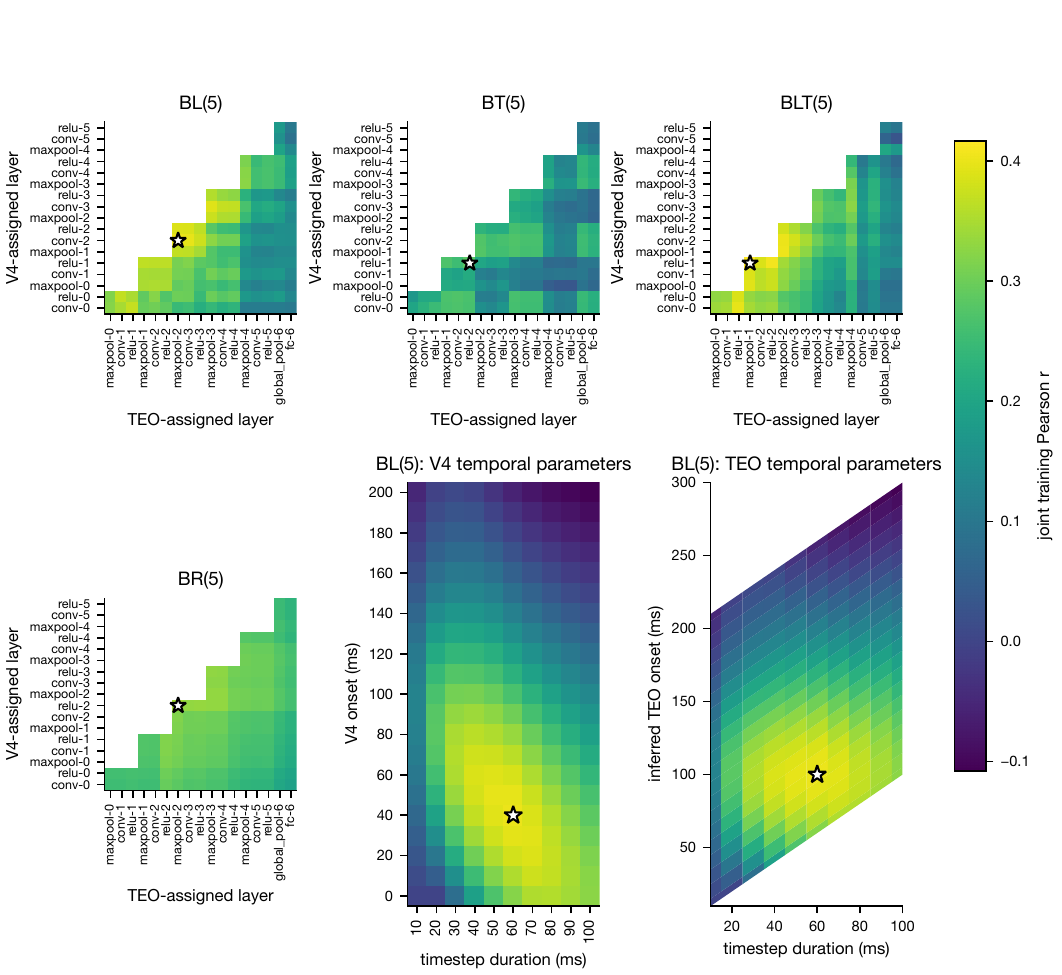}
\caption{\footnotesize
\textbf{Layer and temporal parameter fitting of recurrent convolutional networks to V4 and TEO representational dynamics.} Representative parameter-fitting landscapes for M1, showing model--neural correlations across candidate layer assignments and temporal parameters evaluated on the training sessions, with recording session 02012018 excluded from fitting and held out for evaluation. Model parameters were fitted using the remaining recording sessions. The four layer-assignment heatmaps show the joint V4--TEO1 training correlation for networks with lateral recurrence (BL), top-down feedback (BT), both lateral recurrence and top-down feedback (BLT), and ramping self-connections (BR), all with kernel size 5. Each cell represents a candidate pair of model layers assigned to V4 and TEO1, with the V4-assigned layer constrained to precede the TEO1-assigned layer. Color indicates the maximum joint training correlation across candidate temporal parameters for each layer pair, where the joint correlation is the mean of the V4 and TEO1 model--neural RDM correlations. The remaining two heatmaps show the temporal fitting landscape for BL(5) at its selected layer pair. The first shows the joint training correlation as a function of V4 onset time and model timestep duration. The second shows the same correlations in terms of the inferred TEO1 onset time, constrained by the V4 onset, timestep duration and separation between assigned model layers. Stars indicate the selected parameters. All heatmaps share a common color scale. Continued on the next page.
}
\label{fig:supp_dnn_fitting}
\end{figure}

\clearpage

\begin{figure}[H]
\ContinuedFloat
\centering
\includegraphics[width=\linewidth]{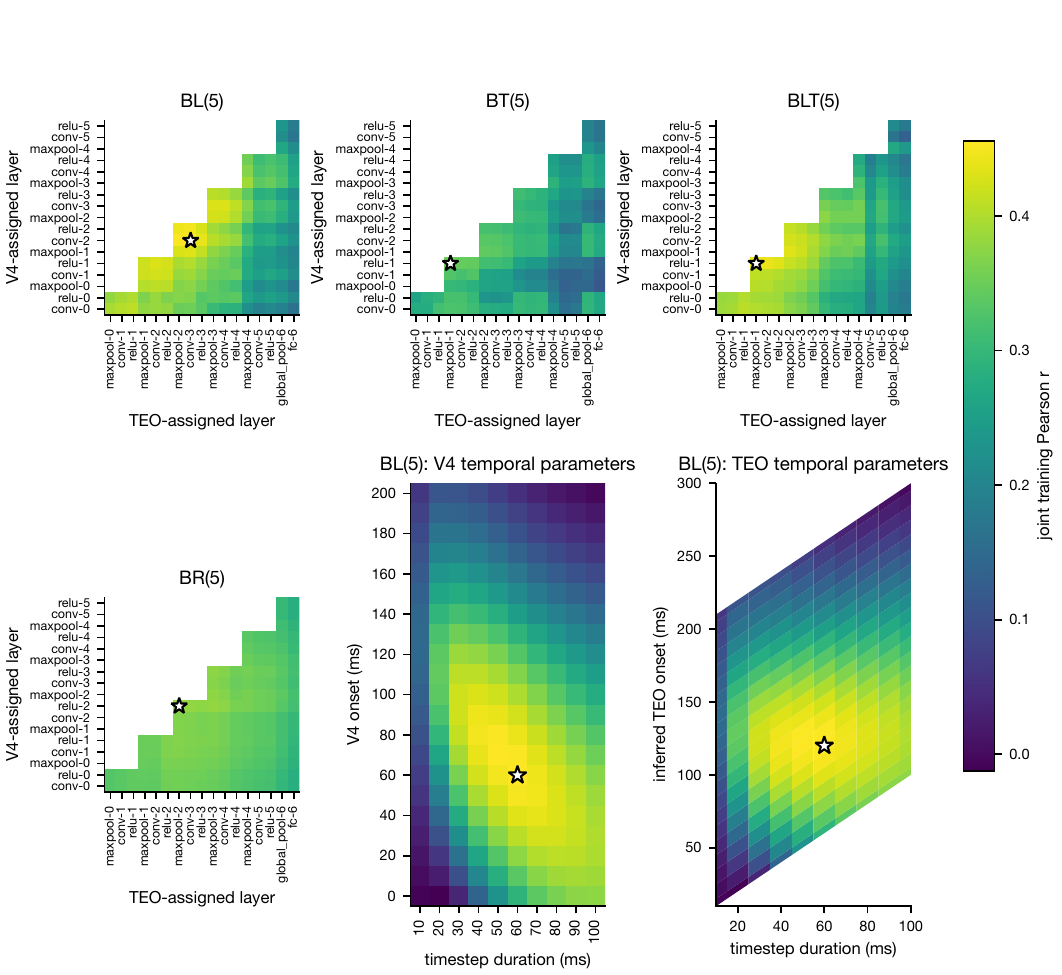}
\caption{\footnotesize
\textbf{Layer and temporal parameter fitting of recurrent convolutional networks to V4 and TEO representational dynamics (continued).} Same as \figurename~\ref{fig:supp_dnn_fitting}, but for M2, with recording session 02102017 excluded from fitting and held out for evaluation.
}
\end{figure}

\clearpage

\begin{figure}[H]
\centering
\includegraphics[]{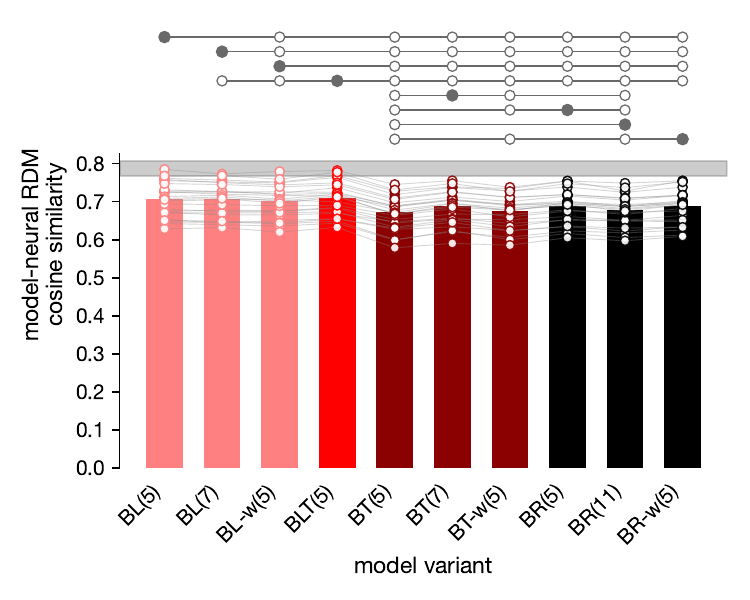}
\caption{\footnotesize\textbf{Held-out model--neural fits using cosine similarity.} Same comparison as Fig.~\ref{fig:dnn}c, with layer assignments and timing refitted using cosine similarity between model and neural RDM trajectories. The shaded band shows the cosine-based neural noise ceiling. Plotting conventions follow \figurename~\ref{fig:dnn}c. Significance markers denote paired two-sided $t$-tests on $\operatorname{arctanh}$-transformed joint cosine similarities, with Holm correction across all 45 model pairs.}
\label{fig:supp_dnn_cosine}
\end{figure}

\begin{figure}[H]
\centering
\includegraphics[width=0.6\linewidth]{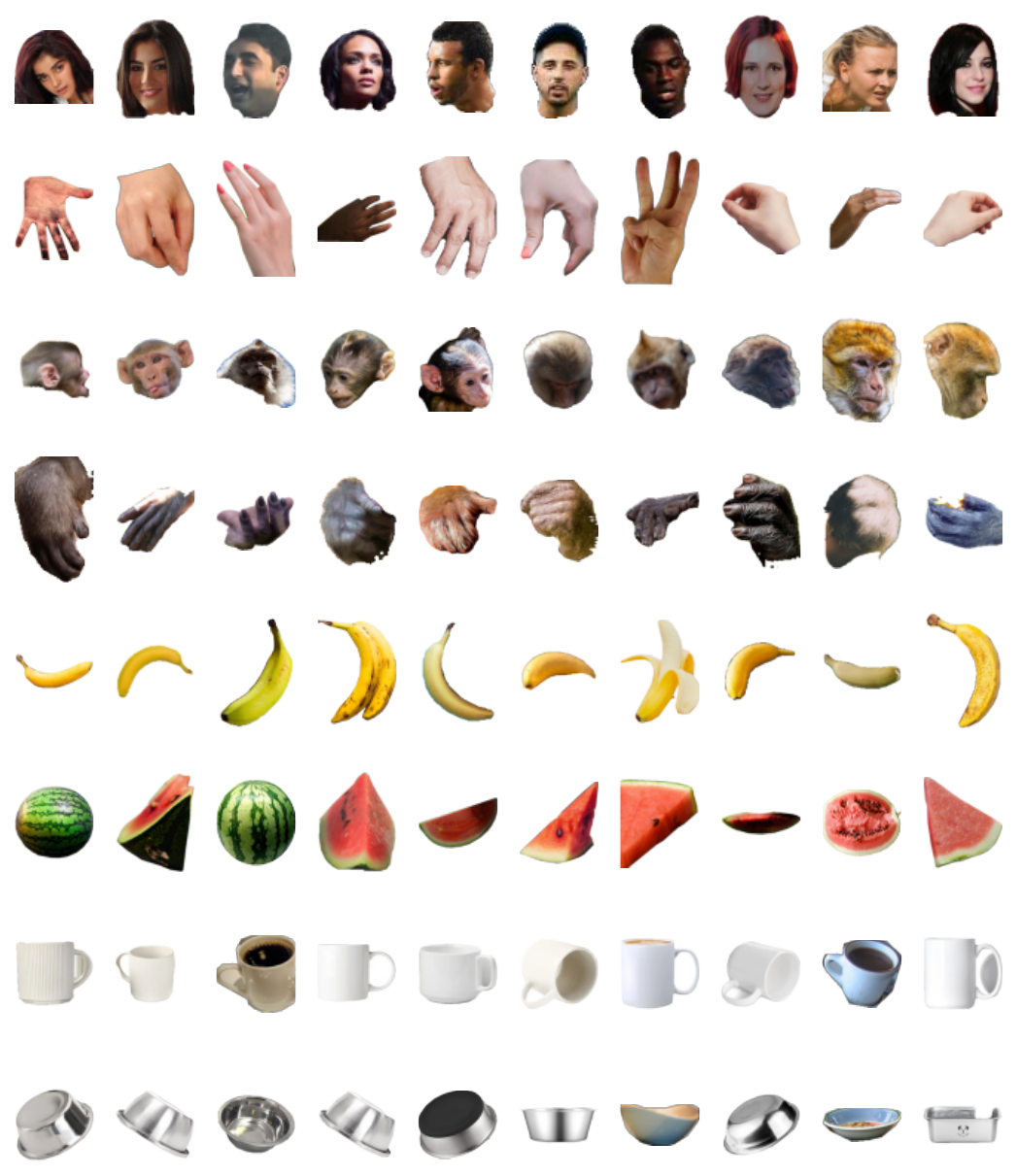}
\caption{\footnotesize
\textbf{Representative object exemplars from eight experiment-matched training categories.}
Ten segmented object exemplars from each of the eight categories corresponding to the objects used in the neurophysiology experiment. These categories were either absent from the original MS COCO taxonomy or replaced existing categories whose exemplars did not adequately match the experimental objects (e.g. ceramic bowls rather than the metal pet bowl used experimentally). For all 82 training categories, 100 relatively complete object exemplars were manually selected for generating the synthetic occlusion dataset.
}
\label{fig:supp_dnn_exemplars}
\end{figure}

\clearpage
\sisetup{group-digits=false}
\begin{small}
\setlength{\tabcolsep}{4pt}
\begin{longtable}{@{}l S[table-format=2] p{44mm} S[table-format=+5.1] l r@{}}
\caption{\textbf{Significant clusters from cluster-based permutation tests.}
$n$, number of recording sessions; for V4--TEO differences, number of simultaneously recorded session pairs within one monkey. At each latency (or train--test latency pair; 0--450~ms), a one-sample $t$ statistic (df $=n-1$) was computed across sessions. Points exceeding the critical $t$ for uncorrected $P<0.05$ (one-sided for tests against chance; $|t|$, two-sided, for differences) were grouped into clusters of adjacent points of the same sign. Cluster mass, the sum of $t$ within a cluster, was the test statistic. $P$ is the proportion of 1,000 sign-flip permutations whose maximum cluster mass (in absolute value for two-sided tests) was at least as large as the observed one (smallest attainable $P=0.001$). $P$ is corrected for multiple comparisons across latencies within each time course or map, but not across tests. Mean $\pm$ s.d. is computed from the contrast averaged over each cluster's points within each session (for tests against chance, the value minus chance), summarized across sessions. Because clusters were defined on the same data, these values are inflated and are reported as descriptive effect sizes, in the units given in each panel title. Only clusters with $P<0.05$ are listed. $^\dagger$For pooled V4 GAT maps, the cluster-forming threshold used df $=11$, matching the 12-session TEO datasets (\textit{Methods}~\ref{method:cross_temporal_decoding}).}
\label{tab:supp_cluster_stats}\\
\toprule
{ROI} & {$n$} & {Window (ms)} & {Cluster mass ($\Sigma t$)} & {Mean $\pm$ SD} & {$P$} \\
\midrule
\endfirsthead
\multicolumn{6}{c}{\textbf{\tablename\ \thetable{} -- continued from previous page}} \\
\toprule
{ROI} & {$n$} & {Window (ms)} & {Cluster mass ($\Sigma t$)} & {Mean $\pm$ SD} & {$P$} \\
\midrule
\endhead
\midrule
\multicolumn{6}{r}{Continued on next page} \\
\endfoot
\bottomrule
\endlastfoot
\addlinespace
\multicolumn{6}{@{}l@{}}{\textbf{A. Fig. 2, same-time decoding (accuracy; 1-ms grid; LDA, neuron-matched)}} \\*
\addlinespace
\multicolumn{6}{@{}l@{}}{\textit{Front $>$ chance (one-sided)}} \\*
V4 & 24 & 19--450 & 6670 & $0.208\pm0.053$ & $0.001$ \\
TEO1 & 12 & 20--450 & 5320 & $0.221\pm0.054$ & $0.001$ \\
TEO2 & 12 & 48--450 & 9180 & $0.192\pm0.020$ & $0.001$ \\
\addlinespace
\multicolumn{6}{@{}l@{}}{\textit{Back $>$ chance (one-sided)}} \\*
V4 & 24 & 23--450 & 5650 & $0.116\pm0.032$ & $0.001$ \\
TEO1 & 12 & 46--450 & 4790 & $0.130\pm0.030$ & $0.001$ \\
TEO2 & 12 & 62--450 & 5230 & $0.110\pm0.019$ & $0.001$ \\
\addlinespace
\multicolumn{6}{@{}l@{}}{\textit{Front $-$ back (two-sided)}} \\*
V4 & 24 & 21--450 & 4840 & $0.093\pm0.029$ & $0.001$ \\
TEO1 & 12 & 27--450 & 4080 & $0.100\pm0.032$ & $0.001$ \\
TEO2 & 12 & 44--450 & 5440 & $0.085\pm0.012$ & $0.001$ \\
\addlinespace
\multicolumn{6}{@{}l@{}}{\textit{V4 $-$ TEO, front (two-sided)}} \\*
V4 $-$ TEO1 (M1) & 12 & 361--450 & -390 & $-0.053\pm0.036$ & $0.019$ \\
V4 $-$ TEO2 (M2) & 12 & 13--219 & 1140 & $0.095\pm0.050$ & $0.001$ \\
 &  & 384--450 & -508 & $-0.064\pm0.027$ & $0.017$ \\
\addlinespace
\multicolumn{6}{@{}l@{}}{\textit{V4 $-$ TEO, back (two-sided)}} \\*
V4 $-$ TEO1 (M1) & 12 & 161--237 & -205 & $-0.037\pm0.045$ & $0.038$ \\
 &  & 360--441 & -271 & $-0.033\pm0.028$ & $0.019$ \\
V4 $-$ TEO2 (M2) & 12 & 0--221 & 870 & $0.063\pm0.048$ & $0.002$ \\
 &  & 410--450 & -182 & $-0.039\pm0.028$ & $0.049$ \\
\addlinespace
\multicolumn{6}{@{}l@{}}{\textbf{B. Fig. 2, GAT maps (accuracy; 10-ms grid; train $\times$ test; LDA, neuron-matched)}} \\*
\addlinespace
\multicolumn{6}{@{}l@{}}{\textit{Front $>$ chance (one-sided)}} \\*
V4$^{\dagger}$ & 24 & 0--450 $\times$ 0--450 & 22200 & $0.128\pm0.034$ & $0.001$ \\
TEO1 & 12 & 10--450 $\times$ 10--450 & 18900 & $0.147\pm0.039$ & $0.001$ \\
TEO2 & 12 & 30--450 $\times$ 40--450 & 30200 & $0.129\pm0.014$ & $0.001$ \\
\addlinespace
\multicolumn{6}{@{}l@{}}{\textit{Back $>$ chance (one-sided)}} \\*
V4$^{\dagger}$ & 24 & 0--450 $\times$ 0--450 & 18100 & $0.069\pm0.019$ & $0.001$ \\
TEO1 & 12 & 30--450 $\times$ 40--450 & 16700 & $0.085\pm0.022$ & $0.001$ \\
TEO2 & 12 & 40--450 $\times$ 50--450 & 17300 & $0.070\pm0.013$ & $0.001$ \\
\addlinespace
\multicolumn{6}{@{}l@{}}{\textit{V4 $-$ TEO, front (two-sided)}} \\*
V4 $-$ TEO1 (M1) & 12 & 60--450 $\times$ 20--450 & -3520 & $-0.050\pm0.022$ & $0.001$ \\
V4 $-$ TEO2 (M2) & 12 & 0--410 $\times$ 0--390 & 4710 & $0.066\pm0.032$ & $0.001$ \\
 &  & 70--450 $\times$ 70--450 & -3710 & $-0.062\pm0.020$ & $0.001$ \\
\addlinespace
\multicolumn{6}{@{}l@{}}{\textit{V4 $-$ TEO, back (two-sided)}} \\*
V4 $-$ TEO1 (M1) & 12 & 90--450 $\times$ 30--450 & -2970 & $-0.033\pm0.016$ & $0.001$ \\
V4 $-$ TEO2 (M2) & 12 & 0--290 $\times$ 0--270 & 2510 & $0.050\pm0.030$ & $0.002$ \\
 &  & 70--450 $\times$ 110--450 & -2040 & $-0.037\pm0.016$ & $0.003$ \\
\addlinespace
\multicolumn{6}{@{}l@{}}{\textbf{C. Fig. 3a, isolated- vs fragment-trained cross-decoding (full recorded populations; accuracy)}} \\*
\addlinespace
\multicolumn{6}{@{}l@{}}{\textit{Isolated-trained $>$ chance (one-sided)}} \\*
V4 & 24 & 40--450 & 418 & $0.068\pm0.024$ & $0.001$ \\
TEO1 & 12 & 40--450 & 379 & $0.077\pm0.020$ & $0.001$ \\
TEO2 & 12 & 50--450 & 341 & $0.072\pm0.022$ & $0.001$ \\
\addlinespace
\multicolumn{6}{@{}l@{}}{\textit{Fragment-trained $>$ chance (one-sided)}} \\*
V4 & 24 & 30--450 & 465 & $0.071\pm0.021$ & $0.001$ \\
TEO1 & 12 & 40--450 & 406 & $0.102\pm0.030$ & $0.001$ \\
TEO2 & 12 & 50--450 & 249 & $0.043\pm0.013$ & $0.001$ \\
\addlinespace
\multicolumn{6}{@{}l@{}}{\textit{Isolated $-$ fragment-trained (two-sided)}} \\*
V4 & 24 & 110--210 & -37.9 & $-0.023\pm0.023$ & $0.002$ \\
TEO1 & 12 & 70--320 & -116 & $-0.040\pm0.022$ & $0.001$ \\
TEO2 & 12 & 100--170 & 26.7 & $0.030\pm0.027$ & $0.022$ \\
 &  & 200--450 & 95.1 & $0.033\pm0.021$ & $0.001$ \\
\addlinespace
\multicolumn{6}{@{}l@{}}{\textbf{D. Fig. 3b, one-vs-rest AUROC (AUROC; full recorded populations)}} \\*
\addlinespace
\multicolumn{6}{@{}l@{}}{\textit{Front $>$ chance (one-sided)}} \\*
V4 & 24 & 20--450 & 597 & $0.174\pm0.052$ & $0.001$ \\
TEO1 & 12 & 20--450 & 499 & $0.187\pm0.045$ & $0.001$ \\
TEO2 & 12 & 50--450 & 579 & $0.200\pm0.033$ & $0.001$ \\
\addlinespace
\multicolumn{6}{@{}l@{}}{\textit{Back $>$ chance (one-sided)}} \\*
V4 & 24 & 40--450 & 399 & $0.069\pm0.024$ & $0.001$ \\
TEO1 & 12 & 40--450 & 328 & $0.071\pm0.020$ & $0.001$ \\
TEO2 & 12 & 60--450 & 293 & $0.080\pm0.026$ & $0.001$ \\
\addlinespace
\multicolumn{6}{@{}l@{}}{\textit{Fragment $>$ chance (one-sided)}} \\*
V4 & 24 & 30--450 & 430 & $0.097\pm0.029$ & $0.001$ \\
TEO1 & 12 & 40--450 & 328 & $0.122\pm0.042$ & $0.001$ \\
TEO2 & 12 & 50--450 & 390 & $0.105\pm0.026$ & $0.001$ \\
\addlinespace
\multicolumn{6}{@{}l@{}}{\textit{Front $-$ back (two-sided)}} \\*
V4 & 24 & 20--450 & 432 & $0.109\pm0.039$ & $0.001$ \\
TEO1 & 12 & 30--450 & 381 & $0.121\pm0.037$ & $0.001$ \\
TEO2 & 12 & 60--450 & 408 & $0.125\pm0.029$ & $0.001$ \\
\addlinespace
\multicolumn{6}{@{}l@{}}{\textit{Front $-$ fragment (two-sided)}} \\*
V4 & 24 & 30--410 & 271 & $0.088\pm0.044$ & $0.001$ \\
TEO1 & 12 & 30--420 & 214 & $0.075\pm0.034$ & $0.002$ \\
TEO2 & 12 & 60--450 & 310 & $0.097\pm0.030$ & $0.001$ \\
\addlinespace
\multicolumn{6}{@{}l@{}}{\textit{Back $-$ fragment (two-sided)}} \\*
V4 & 24 & 0--340 & -157 & $-0.036\pm0.018$ & $0.001$ \\
TEO1 & 12 & 70--390 & -168 & $-0.061\pm0.030$ & $0.001$ \\
TEO2 & 12 & 100--290 & -66.0 & $-0.040\pm0.031$ & $0.002$ \\
\addlinespace
\multicolumn{6}{@{}l@{}}{\textbf{E. Supplementary Fig.~\ref{fig:fig3b_supplement}, neuron-count-matched AUROC (AUROC)}} \\*
\addlinespace
\multicolumn{6}{@{}l@{}}{\textit{Front $-$ back (two-sided)}} \\*
V4 & 24 & 30--450 & 447 & $0.107\pm0.035$ & $0.001$ \\
TEO1 & 12 & 30--450 & 334 & $0.100\pm0.035$ & $0.001$ \\
TEO2 & 12 & 60--450 & 443 & $0.092\pm0.019$ & $0.001$ \\
\addlinespace
\multicolumn{6}{@{}l@{}}{\textit{Front $-$ fragment (two-sided)}} \\*
V4 & 24 & 30--410 & 276 & $0.084\pm0.041$ & $0.001$ \\
TEO1 & 12 & 30--430 & 213 & $0.066\pm0.033$ & $0.001$ \\
TEO2 & 12 & 60--450 & 312 & $0.071\pm0.022$ & $0.001$ \\
\addlinespace
\multicolumn{6}{@{}l@{}}{\textit{Back $-$ fragment (two-sided)}} \\*
V4 & 24 & 30--340 & -152 & $-0.036\pm0.019$ & $0.001$ \\
TEO1 & 12 & 70--380 & -166 & $-0.045\pm0.019$ & $0.001$ \\
TEO2 & 12 & 100--300 & -71.8 & $-0.028\pm0.022$ & $0.003$ \\
 &  & 320--390 & -21.8 & $-0.018\pm0.017$ & $0.040$ \\
\addlinespace
\multicolumn{6}{@{}l@{}}{\textit{TEO $-$ V4, fragment (two-sided)}} \\*
TEO1 $-$ V4 (M1) & 12 & 350--420 & 28.6 & $0.032\pm0.024$ & $0.005$ \\
TEO2 $-$ V4 (M2) & 12 & 40--120 & -39.6 & $-0.046\pm0.024$ & $0.001$ \\
\addlinespace
\multicolumn{6}{@{}l@{}}{\textbf{F. Fig. 4b, variance partitioning (variance fraction)}} \\*
\addlinespace
\multicolumn{6}{@{}l@{}}{\textit{TEO $-$ V4, unique retinotopic (two-sided)}} \\*
TEO1 $-$ V4 (M1) & 12 & 50--420 & -139 & $-0.184\pm0.114$ & $0.001$ \\
TEO2 $-$ V4 (M2) & 12 & 80--190 & -40.8 & $-0.246\pm0.230$ & $0.017$ \\
 &  & 240--310 & -26.5 & $-0.170\pm0.162$ & $0.037$ \\
\addlinespace
\multicolumn{6}{@{}l@{}}{\textit{TEO $-$ V4, unique object-presence (two-sided)}} \\*
TEO1 $-$ V4 (M1) & 12 & 70--100 & 12.5 & $0.028\pm0.027$ & $0.047$ \\
TEO2 $-$ V4 (M2) & 12 & 40--160 & 40.5 & $0.149\pm0.148$ & $0.020$ \\
\end{longtable}
\end{small}

\sisetup{group-digits=false}
\begin{small}
\setlength{\tabcolsep}{4pt}
\begin{longtable}{@{}p{40mm} S[table-format=2] l S[table-format=3] S[table-format=+1.4] r@{}}
\caption{\textbf{Wilcoxon signed-rank tests on session-level estimates.} $n$, number of recording sessions. Median $\Delta$ [Q1, Q3], median and interquartile range across sessions of the paired differences, taken in the direction of the hypothesis: front minus back in \textbf{A}, TEO minus V4 in \textbf{B}, and as listed in \textbf{C}. All tests are one-sided paired Wilcoxon signed-rank tests of the predicted direction, with exact $P$ conditional on the observed ranks. $W=R_+$, the sum of ranks of positive differences; $r_{\mathrm{rb}}=(R_+-R_-)/(R_++R_-)$, matched-pairs rank-biserial correlation. In \textbf{A} and \textbf{B} the prediction is positive (large $W$, $r_{\mathrm{rb}}$ near $+1$); in \textbf{C} it is negative (small $W$, $r_{\mathrm{rb}}$ near $-1$). $P_{\mathrm{Holm}}$, Holm-corrected across the tests within each panel: the 3 regions in \textbf{A}; the 4 comparisons (2 monkeys $\times$ front/back object) in \textbf{B}; and, separately for each population, the 2 directional contrasts in \textbf{C}, $d(B,AB)<d(AB,\textit{deleted\_AB})$ (orange) and $d(B,\textit{deleted\_AB})<d(AB,\textit{deleted\_AB})$ (green).}
\label{tab:supp_session_wilcoxon} \\
\toprule
{Contrast} & {$n$} & {Median $\Delta$ [Q1, Q3]} & {$W$} & {$r_{\mathrm{rb}}$} & {$P_{\mathrm{Holm}}$} \\
\midrule
\endfirsthead
\multicolumn{6}{c}{\textbf{\tablename\ \thetable{} -- continued from previous page}} \\
\toprule
{Contrast} & {$n$} & {Median $\Delta$ [Q1, Q3]} & {$W$} & {$r_{\mathrm{rb}}$} & {$P_{\mathrm{Holm}}$} \\
\midrule
\endhead
\midrule
\multicolumn{6}{r}{Continued on next page} \\
\endfoot
\bottomrule
\endlastfoot
\addlinespace
\multicolumn{6}{@{}p{\linewidth}@{}}{\textbf{A. GAT kernel width $\sigma$ (ms): front $-$ back, one-sided (front $>$ back)}} \\*
front $-$ back (V4) & 24 & $42\;[20, 58]$ & 263 & 0.753 & $7.3\times10^{-4}$ \\
front $-$ back (TEO1) & 12 & $6\;[-15, 9]$ & 42 & 0.0769 & $0.43$ \\
front $-$ back (TEO2) & 12 & $29\;[20, 36]$ & 78 & 1.00 & $7.3\times10^{-4}$ \\
\addlinespace
\multicolumn{6}{@{}p{\linewidth}@{}}{\textbf{B. GAT kernel width $\sigma$ (ms): TEO $-$ V4 within monkey, one-sided (TEO $>$ V4)}} \\*
TEO1 $-$ V4 (M1), front & 12 & $-20\;[-54, -1]$ & 21 & -0.462 & $1.0$ \\
TEO1 $-$ V4 (M1), back & 12 & $0\;[-61, 71]$ & 35 & -0.103 & $1.0$ \\
TEO2 $-$ V4 (M2), front & 12 & $47\;[13, 66]$ & 72 & 0.846 & $0.010$ \\
TEO2 $-$ V4 (M2), back & 12 & $49\;[36, 88]$ & 77 & 0.974 & $0.0020$ \\
\addlinespace
\multicolumn{6}{@{}p{\linewidth}@{}}{\textbf{C. RDM whole-object alignment (crossnobis distance): one-sided (orange, green $<$ blue)}} \\*
\addlinespace
\multicolumn{6}{@{}p{\linewidth}@{}}{\textbf{V4 pooled: peak time 150 ms}} \\*
orange $-$ blue & 24 & $-0.145\;[-0.455, 0.0756]$ & 94 & -0.373 & $0.11$ \\
green $-$ blue & 24 & $-0.0841\;[-0.291, 0.146]$ & 120 & -0.200 & $0.20$ \\
\addlinespace
\multicolumn{6}{@{}p{\linewidth}@{}}{\textbf{TEO1: peak time 140 ms}} \\*
orange $-$ blue & 12 & $0.0276\;[-0.174, 0.208]$ & 44 & 0.128 & $0.66$ \\
green $-$ blue & 12 & $-0.527\;[-0.613, -0.352]$ & 0 & -1.00 & $4.9\times10^{-4}$ \\
\addlinespace
\multicolumn{6}{@{}p{\linewidth}@{}}{\textbf{TEO2: peak time 180 ms}} \\*
orange $-$ blue & 12 & $-0.478\;[-0.989, -0.112]$ & 13 & -0.667 & $0.027$ \\
green $-$ blue & 12 & $-0.395\;[-0.691, -0.219]$ & 11 & -0.718 & $0.027$ \\
\addlinespace
\multicolumn{6}{@{}p{\linewidth}@{}}{\textbf{V4 (M1): peak time 150 ms}} \\*
orange $-$ blue & 12 & $-0.346\;[-0.519, 0.0584]$ & 11 & -0.718 & $0.027$ \\
green $-$ blue & 12 & $-0.0841\;[-0.186, 0.0817]$ & 29 & -0.256 & $0.23$ \\
\addlinespace
\multicolumn{6}{@{}p{\linewidth}@{}}{\textbf{V4 (M2): peak time 150 ms}} \\*
orange $-$ blue & 12 & $-0.0332\;[-0.188, 0.166]$ & 36 & -0.0769 & $0.62$ \\
green $-$ blue & 12 & $-0.0335\;[-0.350, 0.186]$ & 32 & -0.179 & $0.62$ \\
\end{longtable}
\end{small}

\clearpage
\sisetup{group-digits=false}
\begin{footnotesize}
\setlength{\tabcolsep}{8pt}
\setlength{\LTleft}{-12mm plus 1fill}
\setlength{\LTright}{-12mm plus 1fill}
\begin{longtable}{@{}l c S[table-format=3] S[table-format=+1.5] c @{}p{3mm}@{} c S[table-format=3] S[table-format=+1.5] c@{}}
\caption{\textbf{Encoding-model comparisons.} Paired two-sided Wilcoxon signed-rank tests across recording sessions (V4, $n=24$; TEO1 and TEO2, $n=12$ each). $P$ values are exact, from the permutation distribution of signs given the observed ranks. $P_{\mathrm{Holm}}$, Holm-corrected across all 45 pairs of the ten models, separately for each region and metric ($R^2_{\mathrm{full}}$, $R^2_{\mathrm{stim}}$). $\Delta R^2$, mean paired difference (first-listed minus second-listed model), with the s.d. of the paired differences in parentheses. $W=\min(R_+,R_-)$, where $R_+$ and $R_-$ are the sums of ranks of positive and negative differences. $r_{\mathrm{rb}}=(R_+-R_-)/(R_++R_-)$, matched-pairs rank-biserial correlation. Positive $\Delta R^2$ and $r_{\mathrm{rb}}$ favor the first-listed model. With $n=12$, the smallest attainable two-sided exact $P$ is $2/2^{12}$, so $P_{\mathrm{Holm}}$ cannot fall below 0.022 in TEO1 and TEO2. The corresponding V4 floor is $5.4\times10^{-6}$.}
\label{tab:supp_encoding_comparisons} \\
\toprule
 & \multicolumn{4}{c}{\textbf{$R^2_{\mathrm{full}}$}} & & \multicolumn{4}{c}{\textbf{$R^2_{\mathrm{stim}}$}} \\
\cmidrule(lr){2-5}\cmidrule(lr){7-10}
{Model comparison} & {$\Delta R^2$ mean (SD)} & {$W$} & {$r_{\mathrm{rb}}$} & {$P_{\mathrm{Holm}}$} & {} & {$\Delta R^2$ mean (SD)} & {$W$} & {$r_{\mathrm{rb}}$} & {$P_{\mathrm{Holm}}$} \\
\midrule
\endfirsthead
\multicolumn{10}{c}{\textbf{\tablename\ \thetable{} -- continued from previous page}} \\
\toprule
 & \multicolumn{4}{c}{\textbf{$R^2_{\mathrm{full}}$}} & & \multicolumn{4}{c}{\textbf{$R^2_{\mathrm{stim}}$}} \\
\cmidrule(lr){2-5}\cmidrule(lr){7-10}
{Model comparison} & {$\Delta R^2$ mean (SD)} & {$W$} & {$r_{\mathrm{rb}}$} & {$P_{\mathrm{Holm}}$} & {} & {$\Delta R^2$ mean (SD)} & {$W$} & {$r_{\mathrm{rb}}$} & {$P_{\mathrm{Holm}}$} \\
\midrule
\endhead
\midrule
\multicolumn{10}{r}{Continued on next page} \\
\endfoot
\bottomrule
\endlastfoot
\addlinespace
\multicolumn{10}{@{}l@{}}{\textbf{A. V4: $n=24$ recording sessions; paired two-sided exact Wilcoxon signed-rank tests}} \\*
\texttt{nO\_t} $-$ \texttt{nO\_tP} & $-0.0129\;(0.00768)$ & 0 & -1.00 & $5.4\times10^{-6}$ &  & $-0.0222\;(0.0130)$ & 1 & -0.993 & $7.4\times10^{-6}$ \\
\texttt{nO\_t} $-$ \texttt{nO\_tPO} & $-0.0155\;(0.0104)$ & 4 & -0.973 & $1.8\times10^{-5}$ &  & $-0.0216\;(0.0156)$ & 6 & -0.960 & $4.3\times10^{-5}$ \\
\texttt{nO\_t} $-$ \texttt{nO\_tPS} & $-0.00838\;(0.0207)$ & 88 & -0.413 & $0.48$ &  & $-0.00339\;(0.0344)$ & 121 & -0.193 & $1.0$ \\
\texttt{nO\_t} $-$ \texttt{nPO\_tP} & $-0.0240\;(0.0123)$ & 0 & -1.00 & $5.4\times10^{-6}$ &  & $-0.0209\;(0.0164)$ & 11 & -0.927 & $1.6\times10^{-4}$ \\
\texttt{nO\_t} $-$ \texttt{nS\_t} & $-0.000690\;(0.0167)$ & 139 & -0.0733 & $0.77$ &  & $-0.00153\;(0.0307)$ & 134 & -0.107 & $1.0$ \\
\texttt{nO\_t} $-$ \texttt{nS\_tS} & $+0.00910\;(0.0215)$ & 94 & +0.373 & $0.48$ &  & $+0.0179\;(0.0394)$ & 89 & +0.407 & $0.67$ \\
\texttt{nO\_t} $-$ \texttt{nP\_tO} & $+0.0332\;(0.0164)$ & 0 & +1.00 & $5.4\times10^{-6}$ &  & $+0.0562\;(0.0224)$ & 0 & +1.00 & $5.4\times10^{-6}$ \\
\texttt{nO\_t} $-$ \texttt{nPO\_tO} & $-0.0164\;(0.0108)$ & 2 & -0.987 & $9.7\times10^{-6}$ &  & $-0.0233\;(0.0161)$ & 4 & -0.973 & $2.3\times10^{-5}$ \\
\texttt{nO\_t} $-$ \texttt{nPS\_tO} & $+0.00672\;(0.0231)$ & 106 & +0.293 & $0.65$ &  & $+0.0263\;(0.0377)$ & 48 & +0.680 & $0.035$ \\
\texttt{nO\_tP} $-$ \texttt{nO\_tPO} & $-0.00251\;(0.00481)$ & 53 & -0.647 & $0.043$ &  & $+0.000587\;(0.00466)$ & 146 & +0.0267 & $1.0$ \\
\texttt{nO\_tP} $-$ \texttt{nO\_tPS} & $+0.00457\;(0.0158)$ & 117 & +0.220 & $0.72$ &  & $+0.0188\;(0.0252)$ & 47 & +0.687 & $0.034$ \\
\texttt{nO\_tP} $-$ \texttt{nPO\_tP} & $-0.0111\;(0.00936)$ & 0 & -1.00 & $5.4\times10^{-6}$ &  & $+0.00128\;(0.00734)$ & 111 & +0.260 & $1.0$ \\
\texttt{nO\_tP} $-$ \texttt{nS\_t} & $+0.0123\;(0.0125)$ & 13 & +0.913 & $1.8\times10^{-4}$ &  & $+0.0206\;(0.0232)$ & 17 & +0.887 & $5.2\times10^{-4}$ \\
\texttt{nO\_tP} $-$ \texttt{nS\_tS} & $+0.0221\;(0.0166)$ & 0 & +1.00 & $5.4\times10^{-6}$ &  & $+0.0401\;(0.0309)$ & 1 & +0.993 & $7.4\times10^{-6}$ \\
\texttt{nO\_tP} $-$ \texttt{nP\_tO} & $+0.0462\;(0.0200)$ & 0 & +1.00 & $5.4\times10^{-6}$ &  & $+0.0784\;(0.0271)$ & 0 & +1.00 & $5.4\times10^{-6}$ \\
\texttt{nO\_tP} $-$ \texttt{nPO\_tO} & $-0.00343\;(0.00522)$ & 42 & -0.720 & $0.016$ &  & $-0.00111\;(0.00497)$ & 100 & -0.333 & $1.0$ \\
\texttt{nO\_tP} $-$ \texttt{nPS\_tO} & $+0.0197\;(0.0189)$ & 11 & +0.927 & $1.2\times10^{-4}$ &  & $+0.0485\;(0.0294)$ & 0 & +1.00 & $5.4\times10^{-6}$ \\
\texttt{nO\_tPO} $-$ \texttt{nO\_tPS} & $+0.00707\;(0.0130)$ & 91 & +0.393 & $0.48$ &  & $+0.0182\;(0.0237)$ & 45 & +0.700 & $0.028$ \\
\texttt{nO\_tPO} $-$ \texttt{nPO\_tP} & $-0.00856\;(0.00843)$ & 4 & -0.973 & $1.8\times10^{-5}$ &  & $+0.000690\;(0.00780)$ & 124 & +0.173 & $1.0$ \\
\texttt{nO\_tPO} $-$ \texttt{nS\_t} & $+0.0148\;(0.0117)$ & 3 & +0.980 & $1.5\times10^{-5}$ &  & $+0.0201\;(0.0226)$ & 18 & +0.880 & $6.0\times10^{-4}$ \\
\texttt{nO\_tPO} $-$ \texttt{nS\_tS} & $+0.0246\;(0.0149)$ & 0 & +1.00 & $5.4\times10^{-6}$ &  & $+0.0395\;(0.0296)$ & 0 & +1.00 & $5.4\times10^{-6}$ \\
\texttt{nO\_tPO} $-$ \texttt{nP\_tO} & $+0.0487\;(0.0238)$ & 0 & +1.00 & $5.4\times10^{-6}$ &  & $+0.0778\;(0.0290)$ & 0 & +1.00 & $5.4\times10^{-6}$ \\
\texttt{nO\_tPO} $-$ \texttt{nPO\_tO} & $-0.000926\;(0.00219)$ & 77 & -0.487 & $0.29$ &  & $-0.00169\;(0.00377)$ & 74 & -0.507 & $0.29$ \\
\texttt{nO\_tPO} $-$ \texttt{nPS\_tO} & $+0.0222\;(0.0165)$ & 0 & +1.00 & $5.4\times10^{-6}$ &  & $+0.0479\;(0.0277)$ & 0 & +1.00 & $5.4\times10^{-6}$ \\
\texttt{nO\_tPS} $-$ \texttt{nPO\_tP} & $-0.0156\;(0.0132)$ & 8 & -0.947 & $6.0\times10^{-5}$ &  & $-0.0175\;(0.0266)$ & 58 & -0.613 & $0.086$ \\
\texttt{nO\_tPS} $-$ \texttt{nS\_t} & $+0.00769\;(0.00962)$ & 37 & +0.753 & $0.0097$ &  & $+0.00185\;(0.0144)$ & 114 & +0.240 & $1.0$ \\
\texttt{nO\_tPS} $-$ \texttt{nS\_tS} & $+0.0175\;(0.00826)$ & 0 & +1.00 & $5.4\times10^{-6}$ &  & $+0.0213\;(0.0135)$ & 2 & +0.987 & $1.0\times10^{-5}$ \\
\texttt{nO\_tPS} $-$ \texttt{nP\_tO} & $+0.0416\;(0.0339)$ & 12 & +0.920 & $1.5\times10^{-4}$ &  & $+0.0596\;(0.0487)$ & 15 & +0.900 & $3.6\times10^{-4}$ \\
\texttt{nO\_tPS} $-$ \texttt{nPO\_tO} & $-0.00800\;(0.0130)$ & 73 & -0.513 & $0.24$ &  & $-0.0199\;(0.0245)$ & 37 & -0.753 & $0.011$ \\
\texttt{nO\_tPS} $-$ \texttt{nPS\_tO} & $+0.0151\;(0.0101)$ & 3 & +0.980 & $1.5\times10^{-5}$ &  & $+0.0297\;(0.0160)$ & 1 & +0.993 & $7.4\times10^{-6}$ \\
\texttt{nPO\_tP} $-$ \texttt{nS\_t} & $+0.0233\;(0.0119)$ & 1 & +0.993 & $6.7\times10^{-6}$ &  & $+0.0194\;(0.0232)$ & 32 & +0.787 & $0.0058$ \\
\texttt{nPO\_tP} $-$ \texttt{nS\_tS} & $+0.0331\;(0.0149)$ & 0 & +1.00 & $5.4\times10^{-6}$ &  & $+0.0388\;(0.0312)$ & 0 & +1.00 & $5.4\times10^{-6}$ \\
\texttt{nPO\_tP} $-$ \texttt{nP\_tO} & $+0.0572\;(0.0244)$ & 0 & +1.00 & $5.4\times10^{-6}$ &  & $+0.0771\;(0.0268)$ & 0 & +1.00 & $5.4\times10^{-6}$ \\
\texttt{nPO\_tP} $-$ \texttt{nPO\_tO} & $+0.00763\;(0.00778)$ & 3 & +0.980 & $1.5\times10^{-5}$ &  & $-0.00238\;(0.00717)$ & 78 & -0.480 & $0.36$ \\
\texttt{nPO\_tP} $-$ \texttt{nPS\_tO} & $+0.0307\;(0.0152)$ & 0 & +1.00 & $5.4\times10^{-6}$ &  & $+0.0472\;(0.0287)$ & 0 & +1.00 & $5.4\times10^{-6}$ \\
\texttt{nS\_t} $-$ \texttt{nS\_tS} & $+0.00979\;(0.00566)$ & 0 & +1.00 & $5.4\times10^{-6}$ &  & $+0.0195\;(0.0108)$ & 0 & +1.00 & $5.4\times10^{-6}$ \\
\texttt{nS\_t} $-$ \texttt{nP\_tO} & $+0.0339\;(0.0282)$ & 14 & +0.907 & $2.1\times10^{-4}$ &  & $+0.0577\;(0.0445)$ & 12 & +0.920 & $1.9\times10^{-4}$ \\
\texttt{nS\_t} $-$ \texttt{nPO\_tO} & $-0.0157\;(0.0111)$ & 2 & -0.987 & $9.7\times10^{-6}$ &  & $-0.0217\;(0.0220)$ & 11 & -0.927 & $1.6\times10^{-4}$ \\
\texttt{nS\_t} $-$ \texttt{nPS\_tO} & $+0.00741\;(0.00858)$ & 37 & +0.753 & $0.0097$ &  & $+0.0278\;(0.0110)$ & 0 & +1.00 & $5.4\times10^{-6}$ \\
\texttt{nS\_tS} $-$ \texttt{nP\_tO} & $+0.0241\;(0.0327)$ & 45 & +0.700 & $0.020$ &  & $+0.0382\;(0.0525)$ & 48 & +0.680 & $0.035$ \\
\texttt{nS\_tS} $-$ \texttt{nPO\_tO} & $-0.0255\;(0.0144)$ & 0 & -1.00 & $5.4\times10^{-6}$ &  & $-0.0412\;(0.0294)$ & 0 & -1.00 & $5.4\times10^{-6}$ \\
\texttt{nS\_tS} $-$ \texttt{nPS\_tO} & $-0.00238\;(0.00545)$ & 86 & -0.427 & $0.48$ &  & $+0.00835\;(0.00878)$ & 28 & +0.813 & $0.0033$ \\
\texttt{nP\_tO} $-$ \texttt{nPO\_tO} & $-0.0496\;(0.0239)$ & 0 & -1.00 & $5.4\times10^{-6}$ &  & $-0.0795\;(0.0289)$ & 0 & -1.00 & $5.4\times10^{-6}$ \\
\texttt{nP\_tO} $-$ \texttt{nPS\_tO} & $-0.0265\;(0.0346)$ & 43 & -0.713 & $0.017$ &  & $-0.0299\;(0.0507)$ & 64 & -0.573 & $0.14$ \\
\texttt{nPO\_tO} $-$ \texttt{nPS\_tO} & $+0.0231\;(0.0158)$ & 0 & +1.00 & $5.4\times10^{-6}$ &  & $+0.0496\;(0.0275)$ & 0 & +1.00 & $5.4\times10^{-6}$ \\
\addlinespace
\multicolumn{10}{@{}l@{}}{\textbf{B. TEO1: $n=12$ recording sessions; paired two-sided exact Wilcoxon signed-rank tests}} \\*
\texttt{nO\_t} $-$ \texttt{nO\_tP} & $-0.0170\;(0.0100)$ & 0 & -1.00 & $0.022$ &  & $-0.0254\;(0.0152)$ & 0 & -1.00 & $0.022$ \\
\texttt{nO\_t} $-$ \texttt{nO\_tPO} & $-0.0206\;(0.0123)$ & 0 & -1.00 & $0.022$ &  & $-0.0273\;(0.0176)$ & 0 & -1.00 & $0.022$ \\
\texttt{nO\_t} $-$ \texttt{nO\_tPS} & $-0.0151\;(0.0196)$ & 12 & -0.692 & $0.48$ &  & $-0.0188\;(0.0288)$ & 15 & -0.615 & $0.90$ \\
\texttt{nO\_t} $-$ \texttt{nPO\_tP} & $-0.0232\;(0.0112)$ & 0 & -1.00 & $0.022$ &  & $-0.0232\;(0.0140)$ & 0 & -1.00 & $0.022$ \\
\texttt{nO\_t} $-$ \texttt{nS\_t} & $-0.00777\;(0.0178)$ & 22 & -0.436 & $1.0$ &  & $-0.0160\;(0.0280)$ & 16 & -0.590 & $0.93$ \\
\texttt{nO\_t} $-$ \texttt{nS\_tS} & $+0.00113\;(0.0224)$ & 39 & +0.00 & $1.0$ &  & $-0.000622\;(0.0341)$ & 38 & -0.0256 & $1.0$ \\
\texttt{nO\_t} $-$ \texttt{nP\_tO} & $+0.0127\;(0.00739)$ & 1 & +0.974 & $0.028$ &  & $+0.0182\;(0.0114)$ & 1 & +0.974 & $0.030$ \\
\texttt{nO\_t} $-$ \texttt{nPO\_tO} & $-0.0218\;(0.0118)$ & 0 & -1.00 & $0.022$ &  & $-0.0286\;(0.0169)$ & 0 & -1.00 & $0.022$ \\
\texttt{nO\_t} $-$ \texttt{nPS\_tO} & $-0.00131\;(0.0250)$ & 37 & -0.0513 & $1.0$ &  & $+0.00527\;(0.0367)$ & 35 & +0.103 & $1.0$ \\
\texttt{nO\_tP} $-$ \texttt{nO\_tPO} & $-0.00353\;(0.00303)$ & 4 & -0.897 & $0.068$ &  & $-0.00189\;(0.00365)$ & 19 & -0.513 & $1.0$ \\
\texttt{nO\_tP} $-$ \texttt{nO\_tPS} & $+0.00193\;(0.0108)$ & 36 & +0.0769 & $1.0$ &  & $+0.00661\;(0.0155)$ & 24 & +0.385 & $1.0$ \\
\texttt{nO\_tP} $-$ \texttt{nPO\_tP} & $-0.00615\;(0.00293)$ & 0 & -1.00 & $0.022$ &  & $+0.00221\;(0.00479)$ & 21 & +0.462 & $1.0$ \\
\texttt{nO\_tP} $-$ \texttt{nS\_t} & $+0.00927\;(0.00957)$ & 6 & +0.846 & $0.12$ &  & $+0.00942\;(0.0149)$ & 13 & +0.667 & $0.68$ \\
\texttt{nO\_tP} $-$ \texttt{nS\_tS} & $+0.0182\;(0.0141)$ & 3 & +0.923 & $0.054$ &  & $+0.0248\;(0.0206)$ & 2 & +0.949 & $0.038$ \\
\texttt{nO\_tP} $-$ \texttt{nP\_tO} & $+0.0297\;(0.0117)$ & 0 & +1.00 & $0.022$ &  & $+0.0436\;(0.0163)$ & 0 & +1.00 & $0.022$ \\
\texttt{nO\_tP} $-$ \texttt{nPO\_tO} & $-0.00472\;(0.00334)$ & 1 & -0.974 & $0.028$ &  & $-0.00319\;(0.00393)$ & 10 & -0.744 & $0.38$ \\
\texttt{nO\_tP} $-$ \texttt{nPS\_tO} & $+0.0157\;(0.0168)$ & 10 & +0.744 & $0.34$ &  & $+0.0307\;(0.0234)$ & 0 & +1.00 & $0.022$ \\
\texttt{nO\_tPO} $-$ \texttt{nO\_tPS} & $+0.00546\;(0.00871)$ & 18 & +0.538 & $0.92$ &  & $+0.00849\;(0.0129)$ & 14 & +0.641 & $0.78$ \\
\texttt{nO\_tPO} $-$ \texttt{nPO\_tP} & $-0.00262\;(0.00454)$ & 17 & -0.564 & $0.92$ &  & $+0.00410\;(0.00665)$ & 15 & +0.615 & $0.90$ \\
\texttt{nO\_tPO} $-$ \texttt{nS\_t} & $+0.0128\;(0.00834)$ & 0 & +1.00 & $0.022$ &  & $+0.0113\;(0.0137)$ & 9 & +0.769 & $0.31$ \\
\texttt{nO\_tPO} $-$ \texttt{nS\_tS} & $+0.0217\;(0.0123)$ & 0 & +1.00 & $0.022$ &  & $+0.0267\;(0.0186)$ & 0 & +1.00 & $0.022$ \\
\texttt{nO\_tPO} $-$ \texttt{nP\_tO} & $+0.0333\;(0.0135)$ & 0 & +1.00 & $0.022$ &  & $+0.0455\;(0.0181)$ & 0 & +1.00 & $0.022$ \\
\texttt{nO\_tPO} $-$ \texttt{nPO\_tO} & $-0.00118\;(0.00248)$ & 21 & -0.462 & $1.0$ &  & $-0.00131\;(0.00345)$ & 23 & -0.410 & $1.0$ \\
\texttt{nO\_tPO} $-$ \texttt{nPS\_tO} & $+0.0193\;(0.0146)$ & 0 & +1.00 & $0.022$ &  & $+0.0326\;(0.0214)$ & 0 & +1.00 & $0.022$ \\
\texttt{nO\_tPS} $-$ \texttt{nPO\_tP} & $-0.00809\;(0.0110)$ & 12 & -0.692 & $0.48$ &  & $-0.00440\;(0.0180)$ & 31 & -0.205 & $1.0$ \\
\texttt{nO\_tPS} $-$ \texttt{nS\_t} & $+0.00734\;(0.00601)$ & 4 & +0.897 & $0.068$ &  & $+0.00281\;(0.00884)$ & 29 & +0.256 & $1.0$ \\
\texttt{nO\_tPS} $-$ \texttt{nS\_tS} & $+0.0162\;(0.00679)$ & 0 & +1.00 & $0.022$ &  & $+0.0182\;(0.00919)$ & 0 & +1.00 & $0.022$ \\
\texttt{nO\_tPS} $-$ \texttt{nP\_tO} & $+0.0278\;(0.0200)$ & 3 & +0.923 & $0.054$ &  & $+0.0370\;(0.0282)$ & 3 & +0.923 & $0.061$ \\
\texttt{nO\_tPS} $-$ \texttt{nPO\_tO} & $-0.00665\;(0.00991)$ & 15 & -0.615 & $0.77$ &  & $-0.00980\;(0.0144)$ & 11 & -0.718 & $0.46$ \\
\texttt{nO\_tPS} $-$ \texttt{nPS\_tO} & $+0.0138\;(0.00910)$ & 0 & +1.00 & $0.022$ &  & $+0.0241\;(0.0139)$ & 0 & +1.00 & $0.022$ \\
\texttt{nPO\_tP} $-$ \texttt{nS\_t} & $+0.0154\;(0.00994)$ & 1 & +0.974 & $0.028$ &  & $+0.00721\;(0.0166)$ & 24 & +0.385 & $1.0$ \\
\texttt{nPO\_tP} $-$ \texttt{nS\_tS} & $+0.0243\;(0.0147)$ & 0 & +1.00 & $0.022$ &  & $+0.0226\;(0.0220)$ & 4 & +0.897 & $0.082$ \\
\texttt{nPO\_tP} $-$ \texttt{nP\_tO} & $+0.0359\;(0.0130)$ & 0 & +1.00 & $0.022$ &  & $+0.0414\;(0.0148)$ & 0 & +1.00 & $0.022$ \\
\texttt{nPO\_tP} $-$ \texttt{nPO\_tO} & $+0.00144\;(0.00451)$ & 24 & +0.385 & $1.0$ &  & $-0.00541\;(0.00473)$ & 4 & -0.897 & $0.082$ \\
\texttt{nPO\_tP} $-$ \texttt{nPS\_tO} & $+0.0219\;(0.0172)$ & 2 & +0.949 & $0.035$ &  & $+0.0285\;(0.0247)$ & 1 & +0.974 & $0.030$ \\
\texttt{nS\_t} $-$ \texttt{nS\_tS} & $+0.00889\;(0.00576)$ & 2 & +0.949 & $0.035$ &  & $+0.0154\;(0.00772)$ & 1 & +0.974 & $0.030$ \\
\texttt{nS\_t} $-$ \texttt{nP\_tO} & $+0.0205\;(0.0180)$ & 5 & +0.872 & $0.088$ &  & $+0.0342\;(0.0273)$ & 5 & +0.872 & $0.11$ \\
\texttt{nS\_t} $-$ \texttt{nPO\_tO} & $-0.0140\;(0.00862)$ & 1 & -0.974 & $0.028$ &  & $-0.0126\;(0.0138)$ & 8 & -0.795 & $0.26$ \\
\texttt{nS\_t} $-$ \texttt{nPS\_tO} & $+0.00646\;(0.00824)$ & 11 & +0.718 & $0.40$ &  & $+0.0213\;(0.0107)$ & 1 & +0.974 & $0.030$ \\
\texttt{nS\_tS} $-$ \texttt{nP\_tO} & $+0.0116\;(0.0218)$ & 20 & +0.487 & $1.0$ &  & $+0.0188\;(0.0327)$ & 18 & +0.538 & $1.0$ \\
\texttt{nS\_tS} $-$ \texttt{nPO\_tO} & $-0.0229\;(0.0128)$ & 0 & -1.00 & $0.022$ &  & $-0.0280\;(0.0190)$ & 1 & -0.974 & $0.030$ \\
\texttt{nS\_tS} $-$ \texttt{nPS\_tO} & $-0.00243\;(0.00468)$ & 17 & -0.564 & $0.92$ &  & $+0.00589\;(0.00686)$ & 8 & +0.795 & $0.26$ \\
\texttt{nP\_tO} $-$ \texttt{nPO\_tO} & $-0.0345\;(0.0133)$ & 0 & -1.00 & $0.022$ &  & $-0.0468\;(0.0178)$ & 0 & -1.00 & $0.022$ \\
\texttt{nP\_tO} $-$ \texttt{nPS\_tO} & $-0.0140\;(0.0247)$ & 16 & -0.590 & $0.85$ &  & $-0.0129\;(0.0353)$ & 22 & -0.436 & $1.0$ \\
\texttt{nPO\_tO} $-$ \texttt{nPS\_tO} & $+0.0204\;(0.0149)$ & 1 & +0.974 & $0.028$ &  & $+0.0339\;(0.0215)$ & 0 & +1.00 & $0.022$ \\
\addlinespace
\multicolumn{10}{@{}l@{}}{\textbf{C. TEO2: $n=12$ recording sessions; paired two-sided exact Wilcoxon signed-rank tests}} \\*
\texttt{nO\_t} $-$ \texttt{nO\_tP} & $-0.0141\;(0.00542)$ & 0 & -1.00 & $0.022$ &  & $-0.0206\;(0.00692)$ & 0 & -1.00 & $0.022$ \\
\texttt{nO\_t} $-$ \texttt{nO\_tPO} & $-0.0160\;(0.00667)$ & 0 & -1.00 & $0.022$ &  & $-0.0202\;(0.00841)$ & 0 & -1.00 & $0.022$ \\
\texttt{nO\_t} $-$ \texttt{nO\_tPS} & $-0.00477\;(0.0130)$ & 19 & -0.513 & $0.39$ &  & $-0.00333\;(0.0211)$ & 31 & -0.205 & $1.0$ \\
\texttt{nO\_t} $-$ \texttt{nPO\_tP} & $-0.0255\;(0.00910)$ & 0 & -1.00 & $0.022$ &  & $-0.0236\;(0.0108)$ & 0 & -1.00 & $0.022$ \\
\texttt{nO\_t} $-$ \texttt{nS\_t} & $+0.0000499\;(0.0117)$ & 37 & -0.0513 & $0.94$ &  & $-0.00612\;(0.0185)$ & 26 & -0.333 & $1.0$ \\
\texttt{nO\_t} $-$ \texttt{nS\_tS} & $+0.0101\;(0.0155)$ & 15 & +0.615 & $0.26$ &  & $+0.00991\;(0.0233)$ & 21 & +0.462 & $1.0$ \\
\texttt{nO\_t} $-$ \texttt{nP\_tO} & $+0.0249\;(0.0147)$ & 0 & +1.00 & $0.022$ &  & $+0.0375\;(0.0226)$ & 0 & +1.00 & $0.022$ \\
\texttt{nO\_t} $-$ \texttt{nPO\_tO} & $-0.0191\;(0.00709)$ & 0 & -1.00 & $0.022$ &  & $-0.0258\;(0.0108)$ & 0 & -1.00 & $0.022$ \\
\texttt{nO\_t} $-$ \texttt{nPS\_tO} & $+0.0111\;(0.0146)$ & 10 & +0.744 & $0.13$ &  & $+0.0200\;(0.0219)$ & 7 & +0.821 & $0.11$ \\
\texttt{nO\_tP} $-$ \texttt{nO\_tPO} & $-0.00188\;(0.00174)$ & 3 & -0.923 & $0.029$ &  & $+0.000368\;(0.00301)$ & 30 & +0.231 & $1.0$ \\
\texttt{nO\_tP} $-$ \texttt{nO\_tPS} & $+0.00934\;(0.0124)$ & 9 & +0.769 & $0.13$ &  & $+0.0173\;(0.0188)$ & 6 & +0.846 & $0.089$ \\
\texttt{nO\_tP} $-$ \texttt{nPO\_tP} & $-0.0114\;(0.00749)$ & 0 & -1.00 & $0.022$ &  & $-0.00301\;(0.00684)$ & 22 & -0.436 & $1.0$ \\
\texttt{nO\_tP} $-$ \texttt{nS\_t} & $+0.0142\;(0.0107)$ & 0 & +1.00 & $0.022$ &  & $+0.0145\;(0.0152)$ & 7 & +0.821 & $0.11$ \\
\texttt{nO\_tP} $-$ \texttt{nS\_tS} & $+0.0242\;(0.0154)$ & 0 & +1.00 & $0.022$ &  & $+0.0305\;(0.0206)$ & 0 & +1.00 & $0.022$ \\
\texttt{nO\_tP} $-$ \texttt{nP\_tO} & $+0.0390\;(0.0135)$ & 0 & +1.00 & $0.022$ &  & $+0.0581\;(0.0203)$ & 0 & +1.00 & $0.022$ \\
\texttt{nO\_tP} $-$ \texttt{nPO\_tO} & $-0.00504\;(0.00405)$ & 1 & -0.974 & $0.022$ &  & $-0.00519\;(0.00739)$ & 14 & -0.641 & $0.37$ \\
\texttt{nO\_tP} $-$ \texttt{nPS\_tO} & $+0.0252\;(0.0145)$ & 0 & +1.00 & $0.022$ &  & $+0.0406\;(0.0187)$ & 0 & +1.00 & $0.022$ \\
\texttt{nO\_tPO} $-$ \texttt{nO\_tPS} & $+0.0112\;(0.0123)$ & 4 & +0.897 & $0.038$ &  & $+0.0169\;(0.0170)$ & 4 & +0.897 & $0.058$ \\
\texttt{nO\_tPO} $-$ \texttt{nPO\_tP} & $-0.00952\;(0.00721)$ & 0 & -1.00 & $0.022$ &  & $-0.00338\;(0.00471)$ & 11 & -0.718 & $0.24$ \\
\texttt{nO\_tPO} $-$ \texttt{nS\_t} & $+0.0160\;(0.0106)$ & 0 & +1.00 & $0.022$ &  & $+0.0141\;(0.0136)$ & 4 & +0.897 & $0.058$ \\
\texttt{nO\_tPO} $-$ \texttt{nS\_tS} & $+0.0261\;(0.0153)$ & 0 & +1.00 & $0.022$ &  & $+0.0302\;(0.0186)$ & 0 & +1.00 & $0.022$ \\
\texttt{nO\_tPO} $-$ \texttt{nP\_tO} & $+0.0409\;(0.0131)$ & 0 & +1.00 & $0.022$ &  & $+0.0578\;(0.0201)$ & 0 & +1.00 & $0.022$ \\
\texttt{nO\_tPO} $-$ \texttt{nPO\_tO} & $-0.00316\;(0.00320)$ & 4 & -0.897 & $0.038$ &  & $-0.00556\;(0.00509)$ & 2 & -0.949 & $0.026$ \\
\texttt{nO\_tPO} $-$ \texttt{nPS\_tO} & $+0.0271\;(0.0146)$ & 0 & +1.00 & $0.022$ &  & $+0.0402\;(0.0166)$ & 0 & +1.00 & $0.022$ \\
\texttt{nO\_tPS} $-$ \texttt{nPO\_tP} & $-0.0207\;(0.0127)$ & 0 & -1.00 & $0.022$ &  & $-0.0203\;(0.0169)$ & 0 & -1.00 & $0.022$ \\
\texttt{nO\_tPS} $-$ \texttt{nS\_t} & $+0.00482\;(0.00651)$ & 12 & +0.692 & $0.17$ &  & $-0.00280\;(0.0123)$ & 29 & -0.256 & $1.0$ \\
\texttt{nO\_tPS} $-$ \texttt{nS\_tS} & $+0.0149\;(0.00736)$ & 0 & +1.00 & $0.022$ &  & $+0.0132\;(0.0114)$ & 4 & +0.897 & $0.058$ \\
\texttt{nO\_tPS} $-$ \texttt{nP\_tO} & $+0.0297\;(0.00854)$ & 0 & +1.00 & $0.022$ &  & $+0.0409\;(0.0153)$ & 0 & +1.00 & $0.022$ \\
\texttt{nO\_tPS} $-$ \texttt{nPO\_tO} & $-0.0144\;(0.0117)$ & 0 & -1.00 & $0.022$ &  & $-0.0225\;(0.0172)$ & 0 & -1.00 & $0.022$ \\
\texttt{nO\_tPS} $-$ \texttt{nPS\_tO} & $+0.0159\;(0.00947)$ & 1 & +0.974 & $0.022$ &  & $+0.0233\;(0.0138)$ & 1 & +0.974 & $0.022$ \\
\texttt{nPO\_tP} $-$ \texttt{nS\_t} & $+0.0255\;(0.0105)$ & 0 & +1.00 & $0.022$ &  & $+0.0175\;(0.0132)$ & 1 & +0.974 & $0.022$ \\
\texttt{nPO\_tP} $-$ \texttt{nS\_tS} & $+0.0356\;(0.0146)$ & 0 & +1.00 & $0.022$ &  & $+0.0335\;(0.0173)$ & 0 & +1.00 & $0.022$ \\
\texttt{nPO\_tP} $-$ \texttt{nP\_tO} & $+0.0504\;(0.0144)$ & 0 & +1.00 & $0.022$ &  & $+0.0612\;(0.0217)$ & 0 & +1.00 & $0.022$ \\
\texttt{nPO\_tP} $-$ \texttt{nPO\_tO} & $+0.00635\;(0.00673)$ & 1 & +0.974 & $0.022$ &  & $-0.00218\;(0.00238)$ & 9 & -0.769 & $0.16$ \\
\texttt{nPO\_tP} $-$ \texttt{nPS\_tO} & $+0.0366\;(0.0131)$ & 0 & +1.00 & $0.022$ &  & $+0.0436\;(0.0160)$ & 0 & +1.00 & $0.022$ \\
\texttt{nS\_t} $-$ \texttt{nS\_tS} & $+0.0101\;(0.00563)$ & 0 & +1.00 & $0.022$ &  & $+0.0160\;(0.00748)$ & 0 & +1.00 & $0.022$ \\
\texttt{nS\_t} $-$ \texttt{nP\_tO} & $+0.0248\;(0.0122)$ & 0 & +1.00 & $0.022$ &  & $+0.0437\;(0.0191)$ & 0 & +1.00 & $0.022$ \\
\texttt{nS\_t} $-$ \texttt{nPO\_tO} & $-0.0192\;(0.00949)$ & 0 & -1.00 & $0.022$ &  & $-0.0197\;(0.0130)$ & 0 & -1.00 & $0.022$ \\
\texttt{nS\_t} $-$ \texttt{nPS\_tO} & $+0.0111\;(0.00573)$ & 0 & +1.00 & $0.022$ &  & $+0.0261\;(0.00747)$ & 0 & +1.00 & $0.022$ \\
\texttt{nS\_tS} $-$ \texttt{nP\_tO} & $+0.0148\;(0.0138)$ & 6 & +0.846 & $0.062$ &  & $+0.0276\;(0.0221)$ & 4 & +0.897 & $0.058$ \\
\texttt{nS\_tS} $-$ \texttt{nPO\_tO} & $-0.0293\;(0.0138)$ & 0 & -1.00 & $0.022$ &  & $-0.0357\;(0.0170)$ & 0 & -1.00 & $0.022$ \\
\texttt{nS\_tS} $-$ \texttt{nPS\_tO} & $+0.00100\;(0.00430)$ & 29 & +0.256 & $0.94$ &  & $+0.0101\;(0.00593)$ & 0 & +1.00 & $0.022$ \\
\texttt{nP\_tO} $-$ \texttt{nPO\_tO} & $-0.0440\;(0.0135)$ & 0 & -1.00 & $0.022$ &  & $-0.0633\;(0.0227)$ & 0 & -1.00 & $0.022$ \\
\texttt{nP\_tO} $-$ \texttt{nPS\_tO} & $-0.0138\;(0.0147)$ & 9 & -0.769 & $0.13$ &  & $-0.0175\;(0.0231)$ & 13 & -0.667 & $0.34$ \\
\texttt{nPO\_tO} $-$ \texttt{nPS\_tO} & $+0.0303\;(0.0132)$ & 0 & +1.00 & $0.022$ &  & $+0.0458\;(0.0152)$ & 0 & +1.00 & $0.022$ \\
\end{longtable}
\end{footnotesize}

\clearpage
\sisetup{group-digits=false}
\begin{small}
\setlength{\tabcolsep}{2pt}
\begin{longtable}{@{}l l S[table-format=+2.2] S[table-format=+1.4] r l S[table-format=+2.2] S[table-format=+1.5] r@{}}
\caption{\textbf{Recurrent-network RSA comparisons.} For each held-out session, the model score is the mean of the V4 and TEO model--neural similarities, Fisher $z$-transformed ($\operatorname{arctanh}$). Scores were compared with paired two-sided $t$-tests across sessions ($n=24$, both monkeys; df $=23$). $P_{\mathrm{Holm}}$, Holm-corrected across all 45 model pairs, separately for Pearson correlation and cosine similarity. $\Delta z$, mean paired difference (first-listed minus second-listed model), with the s.d. of the paired differences in parentheses. $d_z=\overline{\Delta z}/\mathrm{s.d.}(\Delta z)=t/\sqrt{n}$. Positive $t$, $\Delta z$ and $d_z$ favour the first-listed model.}
\label{tab:supp_rsa_comparisons} \\
\toprule
 & \multicolumn{4}{c}{\textbf{Pearson}} & \multicolumn{4}{c}{\textbf{Cosine}} \\
\cmidrule(lr){2-5}\cmidrule(lr){6-9}
{Model comparison} & {$\Delta z$ mean (SD)} & {$t(23)$} & {$d_z$} & {$P_{\mathrm{Holm}}$} & {$\Delta z$ mean (SD)} & {$t(23)$} & {$d_z$} & {$P_{\mathrm{Holm}}$} \\
\midrule
\endfirsthead
\multicolumn{9}{c}{\textbf{\tablename\ \thetable{} -- continued from previous page}} \\
\toprule
 & \multicolumn{4}{c}{\textbf{Pearson}} & \multicolumn{4}{c}{\textbf{Cosine}} \\
\cmidrule(lr){2-5}\cmidrule(lr){6-9}
{Model comparison} & {$\Delta z$ mean (SD)} & {$t(23)$} & {$d_z$} & {$P_{\mathrm{Holm}}$} & {$\Delta z$ mean (SD)} & {$t(23)$} & {$d_z$} & {$P_{\mathrm{Holm}}$} \\
\midrule
\endhead
\midrule
\multicolumn{9}{r}{Continued on next page} \\
\endfoot
\bottomrule
\endlastfoot
\texttt{BL(5)} $-$ \texttt{BL(7)} & $+0.0107\;(0.0141)$ & +3.71 & +0.758 & $0.0092$ & $+0.00432\;(0.00984)$ & +2.15 & +0.439 & $0.21$ \\
\texttt{BL(5)} $-$ \texttt{BL-w(5)} & $+0.0168\;(0.0152)$ & +5.39 & +1.10 & $2.1\times10^{-4}$ & $+0.0122\;(0.00859)$ & +6.96 & +1.42 & $5.1\times10^{-6}$ \\
\texttt{BL(5)} $-$ \texttt{BLT(5)} & $-0.000776\;(0.0191)$ & -0.20 & -0.0405 & $1.0$ & $-0.00348\;(0.0139)$ & -1.23 & -0.251 & $0.93$ \\
\texttt{BL(5)} $-$ \texttt{BT(5)} & $+0.129\;(0.0272)$ & +23.16 & +4.73 & $8.7\times10^{-16}$ & $+0.0697\;(0.0182)$ & +18.75 & +3.83 & $8.4\times10^{-14}$ \\
\texttt{BL(5)} $-$ \texttt{BT(7)} & $+0.0724\;(0.0223)$ & +15.92 & +3.25 & $2.2\times10^{-12}$ & $+0.0392\;(0.0167)$ & +11.51 & +2.35 & $1.4\times10^{-9}$ \\
\texttt{BL(5)} $-$ \texttt{BT-w(5)} & $+0.125\;(0.0359)$ & +17.12 & +3.49 & $5.2\times10^{-13}$ & $+0.0640\;(0.0209)$ & +15.00 & +3.06 & $8.2\times10^{-12}$ \\
\texttt{BL(5)} $-$ \texttt{BR(5)} & $+0.0767\;(0.0292)$ & +12.89 & +2.63 & $1.4\times10^{-10}$ & $+0.0391\;(0.0211)$ & +9.10 & +1.86 & $8.3\times10^{-8}$ \\
\texttt{BL(5)} $-$ \texttt{BR(11)} & $+0.0991\;(0.0311)$ & +15.62 & +3.19 & $3.1\times10^{-12}$ & $+0.0581\;(0.0220)$ & +12.92 & +2.64 & $1.6\times10^{-10}$ \\
\texttt{BL(5)} $-$ \texttt{BR-w(5)} & $+0.0748\;(0.0315)$ & +11.63 & +2.37 & $9.5\times10^{-10}$ & $+0.0384\;(0.0225)$ & +8.37 & +1.71 & $3.5\times10^{-7}$ \\
\texttt{BL(7)} $-$ \texttt{BL-w(5)} & $+0.00608\;(0.0174)$ & +1.71 & +0.349 & $0.61$ & $+0.00788\;(0.0107)$ & +3.62 & +0.739 & $0.013$ \\
\texttt{BL(7)} $-$ \texttt{BLT(5)} & $-0.0115\;(0.0228)$ & -2.46 & -0.502 & $0.15$ & $-0.00780\;(0.0122)$ & -3.12 & -0.637 & $0.038$ \\
\texttt{BL(7)} $-$ \texttt{BT(5)} & $+0.118\;(0.0271)$ & +21.29 & +4.35 & $5.4\times10^{-15}$ & $+0.0654\;(0.0177)$ & +18.05 & +3.68 & $1.9\times10^{-13}$ \\
\texttt{BL(7)} $-$ \texttt{BT(7)} & $+0.0617\;(0.0169)$ & +17.87 & +3.65 & $2.2\times10^{-13}$ & $+0.0349\;(0.0140)$ & +12.25 & +2.50 & $4.4\times10^{-10}$ \\
\texttt{BL(7)} $-$ \texttt{BT-w(5)} & $+0.115\;(0.0311)$ & +18.08 & +3.69 & $1.7\times10^{-13}$ & $+0.0597\;(0.0177)$ & +16.50 & +3.37 & $1.2\times10^{-12}$ \\
\texttt{BL(7)} $-$ \texttt{BR(5)} & $+0.0660\;(0.0255)$ & +12.66 & +2.59 & $1.9\times10^{-10}$ & $+0.0348\;(0.0167)$ & +10.23 & +2.09 & $1.1\times10^{-8}$ \\
\texttt{BL(7)} $-$ \texttt{BR(11)} & $+0.0884\;(0.0262)$ & +16.53 & +3.37 & $1.1\times10^{-12}$ & $+0.0538\;(0.0180)$ & +14.61 & +2.98 & $1.4\times10^{-11}$ \\
\texttt{BL(7)} $-$ \texttt{BR-w(5)} & $+0.0641\;(0.0280)$ & +11.21 & +2.29 & $1.8\times10^{-9}$ & $+0.0341\;(0.0176)$ & +9.50 & +1.94 & $4.0\times10^{-8}$ \\
\texttt{BL-w(5)} $-$ \texttt{BLT(5)} & $-0.0175\;(0.0202)$ & -4.26 & -0.870 & $0.0026$ & $-0.0157\;(0.0146)$ & -5.27 & -1.08 & $2.6\times10^{-4}$ \\
\texttt{BL-w(5)} $-$ \texttt{BT(5)} & $+0.112\;(0.0292)$ & +18.77 & +3.83 & $8.1\times10^{-14}$ & $+0.0575\;(0.0141)$ & +20.04 & +4.09 & $2.1\times10^{-14}$ \\
\texttt{BL-w(5)} $-$ \texttt{BT(7)} & $+0.0556\;(0.0235)$ & +11.59 & +2.36 & $9.8\times10^{-10}$ & $+0.0270\;(0.0126)$ & +10.50 & +2.14 & $7.5\times10^{-9}$ \\
\texttt{BL-w(5)} $-$ \texttt{BT-w(5)} & $+0.109\;(0.0341)$ & +15.61 & +3.19 & $3.1\times10^{-12}$ & $+0.0518\;(0.0166)$ & +15.33 & +3.13 & $5.5\times10^{-12}$ \\
\texttt{BL-w(5)} $-$ \texttt{BR(5)} & $+0.0599\;(0.0263)$ & +11.19 & +2.28 & $1.8\times10^{-9}$ & $+0.0269\;(0.0168)$ & +7.84 & +1.60 & $9.6\times10^{-7}$ \\
\texttt{BL-w(5)} $-$ \texttt{BR(11)} & $+0.0823\;(0.0289)$ & +13.95 & +2.85 & $3.0\times10^{-11}$ & $+0.0459\;(0.0156)$ & +14.41 & +2.94 & $1.8\times10^{-11}$ \\
\texttt{BL-w(5)} $-$ \texttt{BR-w(5)} & $+0.0580\;(0.0284)$ & +10.00 & +2.04 & $1.3\times10^{-8}$ & $+0.0262\;(0.0183)$ & +7.00 & +1.43 & $5.1\times10^{-6}$ \\
\texttt{BLT(5)} $-$ \texttt{BT(5)} & $+0.129\;(0.0309)$ & +20.54 & +4.19 & $1.2\times10^{-14}$ & $+0.0732\;(0.0190)$ & +18.85 & +3.85 & $7.7\times10^{-14}$ \\
\texttt{BLT(5)} $-$ \texttt{BT(7)} & $+0.0731\;(0.0260)$ & +13.78 & +2.81 & $3.8\times10^{-11}$ & $+0.0427\;(0.0176)$ & +11.87 & +2.42 & $7.7\times10^{-10}$ \\
\texttt{BLT(5)} $-$ \texttt{BT-w(5)} & $+0.126\;(0.0335)$ & +18.44 & +3.76 & $1.2\times10^{-13}$ & $+0.0675\;(0.0199)$ & +16.63 & +3.39 & $1.0\times10^{-12}$ \\
\texttt{BLT(5)} $-$ \texttt{BR(5)} & $+0.0775\;(0.0234)$ & +16.25 & +3.32 & $1.5\times10^{-12}$ & $+0.0426\;(0.0154)$ & +13.59 & +2.77 & $5.9\times10^{-11}$ \\
\texttt{BLT(5)} $-$ \texttt{BR(11)} & $+0.0999\;(0.0308)$ & +15.90 & +3.25 & $2.2\times10^{-12}$ & $+0.0616\;(0.0198)$ & +15.22 & +3.11 & $6.2\times10^{-12}$ \\
\texttt{BLT(5)} $-$ \texttt{BR-w(5)} & $+0.0756\;(0.0242)$ & +15.32 & +3.13 & $4.4\times10^{-12}$ & $+0.0419\;(0.0158)$ & +12.99 & +2.65 & $1.4\times10^{-10}$ \\
\texttt{BT(5)} $-$ \texttt{BT(7)} & $-0.0563\;(0.0155)$ & -17.78 & -3.63 & $2.3\times10^{-13}$ & $-0.0305\;(0.00876)$ & -17.06 & -3.48 & $6.2\times10^{-13}$ \\
\texttt{BT(5)} $-$ \texttt{BT-w(5)} & $-0.00336\;(0.0270)$ & -0.61 & -0.124 & $1.0$ & $-0.00570\;(0.0115)$ & -2.42 & -0.495 & $0.17$ \\
\texttt{BT(5)} $-$ \texttt{BR(5)} & $-0.0520\;(0.0251)$ & -10.13 & -2.07 & $1.1\times10^{-8}$ & $-0.0306\;(0.0133)$ & -11.28 & -2.30 & $2.0\times10^{-9}$ \\
\texttt{BT(5)} $-$ \texttt{BR(11)} & $-0.0296\;(0.0232)$ & -6.24 & -1.27 & $3.2\times10^{-5}$ & $-0.0116\;(0.0114)$ & -4.97 & -1.01 & $5.1\times10^{-4}$ \\
\texttt{BT(5)} $-$ \texttt{BR-w(5)} & $-0.0539\;(0.0303)$ & -8.71 & -1.78 & $1.5\times10^{-7}$ & $-0.0313\;(0.0158)$ & -9.73 & -1.99 & $2.7\times10^{-8}$ \\
\texttt{BT(7)} $-$ \texttt{BT-w(5)} & $+0.0529\;(0.0233)$ & +11.13 & +2.27 & $1.9\times10^{-9}$ & $+0.0248\;(0.0118)$ & +10.32 & +2.11 & $9.7\times10^{-9}$ \\
\texttt{BT(7)} $-$ \texttt{BR(5)} & $+0.00435\;(0.0200)$ & +1.07 & +0.217 & $1.0$ & $-0.0000708\;(0.0133)$ & -0.03 & -0.00531 & $1.0$ \\
\texttt{BT(7)} $-$ \texttt{BR(11)} & $+0.0268\;(0.0169)$ & +7.75 & +1.58 & $1.1\times10^{-6}$ & $+0.0189\;(0.0122)$ & +7.63 & +1.56 & $1.4\times10^{-6}$ \\
\texttt{BT(7)} $-$ \texttt{BR-w(5)} & $+0.00244\;(0.0252)$ & +0.47 & +0.0967 & $1.0$ & $-0.000822\;(0.0159)$ & -0.25 & -0.0517 & $1.0$ \\
\texttt{BT-w(5)} $-$ \texttt{BR(5)} & $-0.0486\;(0.0179)$ & -13.33 & -2.72 & $7.1\times10^{-11}$ & $-0.0249\;(0.0102)$ & -11.93 & -2.43 & $7.3\times10^{-10}$ \\
\texttt{BT-w(5)} $-$ \texttt{BR(11)} & $-0.0262\;(0.0243)$ & -5.29 & -1.08 & $2.5\times10^{-4}$ & $-0.00587\;(0.0129)$ & -2.23 & -0.456 & $0.21$ \\
\texttt{BT-w(5)} $-$ \texttt{BR-w(5)} & $-0.0505\;(0.0212)$ & -11.66 & -2.38 & $9.4\times10^{-10}$ & $-0.0256\;(0.0121)$ & -10.37 & -2.12 & $9.1\times10^{-9}$ \\
\texttt{BR(5)} $-$ \texttt{BR(11)} & $+0.0224\;(0.0202)$ & +5.42 & +1.11 & $2.1\times10^{-4}$ & $+0.0190\;(0.0112)$ & +8.29 & +1.69 & $3.9\times10^{-7}$ \\
\texttt{BR(5)} $-$ \texttt{BR-w(5)} & $-0.00191\;(0.00829)$ & -1.13 & -0.230 & $1.0$ & $-0.000751\;(0.00417)$ & -0.88 & -0.180 & $1.0$ \\
\texttt{BR(11)} $-$ \texttt{BR-w(5)} & $-0.0243\;(0.0249)$ & -4.78 & -0.975 & $8.1\times10^{-4}$ & $-0.0198\;(0.0128)$ & -7.55 & -1.54 & $1.6\times10^{-6}$ \\
\end{longtable}
\end{small}

\clearpage

\begin{table}[h]
\caption{Architecture, optimization, and object recognition performance of biologically unrolled recurrent convolutional networks.
\textbf{a,} Kernel sizes, channel widths in order from the first to the sixth convolutional layer, total trainable parameter counts, and initial learning rates.
\textbf{b,} Validation and held-out synthetic-test recognition accuracy for the selected checkpoints. Checkpoints were selected by the highest validation top-5 both-object accuracy. All recognition metrics were evaluated at model timestep 12 (the final timestep). Validation and test sets each contained 20,000 images, with mutually disjoint object exemplars and category combinations: each split used 15 exemplars per category, with 332 validation and 333 test category pairs. Both splits used the same image-generation procedure, without explicitly matching their realized occlusion distributions or overall stimulus difficulty. Top-2 and top-5 accuracy require both ground-truth object categories to appear among the two or five highest-scoring predictions, respectively. Accuracies are percentages reported to three decimal places. BL, lateral recurrence; BT, top-down feedback; BLT, both lateral recurrence and top-down feedback; BR, ramping self-connections. Numbers in parentheses denote kernel size; \texttt{-w} denotes wider variants.
}
\label{tab:supp_recurrent_cnn_architecture_performance}
\centering
\small
\begin{tabular}{lrlrr}
\toprule
\multicolumn{5}{l}{\textbf{a, Architecture and optimization}} \\
\midrule
Model & Kernel & Channel widths
& \shortstack{Trainable\\parameters}
& \shortstack{Initial\\learning rate} \\
\midrule
BL(5)   & 5  & 64,64,96,96,128,128   & 2,712,076 & 0.0002  \\
BL(7)   & 7  & 64,64,96,96,128,128   & 5,297,164 & 0.0002  \\
BL-w(5) & 5  & 64,64,96,96,176,176   & 3,925,900 & 0.00015 \\
BLT(5)  & 5  & 64,64,96,96,128,128   & 4,011,340 & 0.00015 \\
BT(5)   & 5  & 64,64,96,96,128,128   & 2,525,964 & 0.0002  \\
BT(7)   & 7  & 64,64,96,96,128,128   & 4,840,716 & 0.0002  \\
BT-w(5) & 5  & 64,64,96,96,192,192   & 3,910,540 & 0.00015 \\
BR(5)   & 5  & 64,64,96,96,128,128   & 1,219,901 & 0.00015 \\
BR(11)  & 11 & 64,64,96,96,128,128   & 5,858,621 & 0.0002  \\
BR-w(5) & 5  & 96,96,192,192,224,224 & 3,970,269 & 0.0001  \\
\bottomrule
\end{tabular}

\par\medskip

\begin{tabular}{lrrr}
\toprule
\multicolumn{4}{l}{\textbf{b, Recognition performance}} \\
\midrule
Model
& \shortstack{Validation\\top-5 (\%)}
& \shortstack{Test\\top-2 (\%)}
& \shortstack{Test\\top-5 (\%)} \\
\midrule
BL(5)   & 42.480 & 24.700 & 46.540 \\
BL(7)   & 42.085 & 23.750 & 44.340 \\
BL-w(5) & 44.040 & 23.940 & 45.310 \\
BLT(5)  & 43.810 & 23.545 & 45.245 \\
BT(5)   & 41.155 & 20.200 & 42.270 \\
BT(7)   & 40.515 & 19.480 & 41.105 \\
BT-w(5) & 40.520 & 20.030 & 42.060 \\
BR(5)   & 35.845 & 16.150 & 36.605 \\
BR(11)  & 26.720 & 10.025 & 28.365 \\
BR-w(5) & 36.285 & 18.325 & 36.890 \\
\bottomrule
\end{tabular}
\end{table}
\clearpage

\end{document}